\documentclass[aps,prb,twocolumn,10pt,superscriptaddress,showpacs]{revtex4-2}
\usepackage{amsmath,amssymb,graphicx}
\usepackage[colorlinks,linkcolor=blue,citecolor=blue,urlcolor=blue]{hyperref}
\usepackage[italicdiff]{physics}
\begin{document}

\title{Doping-induced quantum critical point and thermodynamics \\
in the doped Hubbard model}

\author{Yihao Xu}
\thanks{These authors contributed equally to this work.}
\affiliation{Department of Modern Physics, University of Science and Technology of China, Hefei, Anhui 230026, China}
\affiliation{Institute of Modern Physics, Northwest University, Xi'an 710127, China}

\author{Mingzhong Lu}
\thanks{These authors contributed equally to this work.}
\affiliation{Department of Modern Physics, University of Science and Technology of China, Hefei, Anhui 230026, China}
\affiliation{Institute of Modern Physics, Northwest University, Xi'an 710127, China}

\author{Yu-Feng Song}
\affiliation{Hefei National Laboratory for Physical Sciences at Microscale and Department of Modern Physics, University of Science and Technology of China, Hefei, Anhui 230026, China}
\affiliation{Institute of Modern Physics, Northwest University, Xi'an 710127, China}

\author{Youjin Deng}
\email{yjdeng@ustc.edu.cn}
\affiliation{Department of Modern Physics, University of Science and Technology of China, Hefei, Anhui 230026, China}
\affiliation{Hefei National Laboratory for Physical Sciences at Microscale and Department of Modern Physics, University of Science and Technology of China, Hefei, Anhui 230026, China}
\affiliation{Hefei National Laboratory, Hefei 230088, China}

\author{Yuan-Yao He}
\email{heyuanyao@nwu.edu.cn}
\affiliation{Institute of Modern Physics, Northwest University, Xi'an 710127, China}
\affiliation{Shaanxi Key Laboratory for Theoretical Physics Frontiers, Xi'an 710127, China}
\affiliation{Fundamental Discipline Research Center for Quantum Science and Technology of Shaanxi Province, Xi'an 710127, China}
\affiliation{Hefei National Laboratory, Hefei 230088, China}

\date{\today}

\begin{abstract}
Thermodynamic properties can serve as sensitive probes for quantum phases and phase transitions in strongly interacting electron systems. In this work, we report a systematic study of the thermal entropy signature for the doping-induced quantum critical point (QCP) in the two- and three-dimensional (2D and 3D) doped Hubbard models, using large-scale auxiliary-field quantum Monte Carlo simulations at finite temperatures. We employ numerically exact determinant quantum Monte Carlo (DQMC) at intermediate to high temperatures and the constrained-path QMC (CPQMC) at low temperatures to control the severe sign problem. Physically, we identify a pronounced entropy maximum versus doping in both 2D and 3D Hubbard models. Its position changes only slightly upon cooling, and via the Maxwell relation, should extrapolate to the QCP at $T=0$. Near the critical doping, we find that the single-particle spectral function develops a local particle-hole symmetry near the Fermi level. From the entropy results, we obtain estimates of the QCP location for the interaction strengths $U/t=3\sim12$ in the 2D model and achieve a thermal entropy landscape at $U/t=6$. The latter reveals a doping-induced adiabatic cooling effect. In addition, we benchmark CPQMC against DQMC for the entropy at intermediate temperatures and provide the doping evolution of the total energy, double occupancy, and spin correlations for the 2D and 3D doped Hubbard models at low temperatures. Our simulations reach system sizes up to $20^2$ and $10^3$ sites for the 2D and 3D cases, respectively, down to the temperature $T/t=0.05$ ($t$ is the hopping amplitude). Our work advances the understanding of doping physics in the Hubbard model and provides quantitative benchmarks for both theoretical studies and ongoing ultracold-atom quantum simulation experiments.
\end{abstract}

\maketitle

\section{Introduction}
\label{sec:Introduction}

The repulsive Hubbard model, initially proposed in the 1960s~\cite{Hubbard1963,Kanamori1963,Gutzwiller1963}, has become a paradigmatic model for interacting electrons in condensed matter physics. Despite its simplicity, extensive studies~\cite{Arovas2022,Qin2022} have shown that it provides a minimal framework to capture essential aspects of high-temperature cuprate superconductors~\cite{Dagotto1994,Lee2006,Fradkin2015}. For instance, the two-dimensional (2D) Hubbard model on a square lattice can host a rich doping- and temperature-dependent phase diagram, with phases (or states) closely connected to those observed in high-$T_c$ cuprates, such as N\'{e}el antiferromagnetism~\cite{Varney2009,LeBlanc2015,Staudt2000,Song2025L,*Song2025B,Sun2025}, stripe density wave orders~\cite{Chang2010,Mingpu2016,Boxiao2017,Huang2017,Huang2018,Yuanyao2018,Wietek2021,Mai2022,Haoxu2022,Simkovic2022,Xiao2023,Gu2026}, $d$-wave superconductivity~\cite{Jiang2019,Qin2020,Xu2024,Zhang2026,Wang2025,Roth2025,Chen2026,Li2026}, pair density wave~\cite{Mai2022,Xu2024PDW,Li2026}, pseudogap behavior~\cite{Wietek2021,Wu2022,Simkovic2024,Tremblay2026}, and strange metal~\cite{Huang2019,Tanaka2026,Ma2026}. At present, how the ground-state properties of the model evolve with doping remains a central focus of research. In particular, the nature of the doping-induced quantum critical point (QCP) separating the stripe-ordered phase from the disordered phase in the pure Hubbard model~\cite{Haoxu2022,Katanin2017,Tahvildar1997,Rampon2025}, and whether the long-range $d$-wave pairing order conclusively exists in the model with next-nearest-neighbor hoppings~\cite{Xu2024,Xu2024PDW,Wang2025,Roth2025,Chen2026,Li2026}, are the most pressing open questions. 

While it is still a formidable challenge to unambiguously determine the ground state of the doped Hubbard model using cutting-edge quantum many-body methods~\cite{Qin2022,Ping2026}, finite-temperature studies can provide valuable insights into the underlying ground-state physics~\cite{Simkovic2022,Xiao2023,Xu2024PDW,Li2026}. Upon heating, quantum phases (or states) and their associated phase transitions or crossovers can leave characteristic thermodynamic signatures~\cite{Mingzhong2026,Macridin2009,Khatami2009,Khatami2011,Sordi2011}, which can be probed through commonly used physical observables. This thermodynamic route serves as an important complement to the conventional order-parameter diagnostics used in ground-state studies. It also builds a natural connection to the ongoing optical lattice experiments with ultracold atoms for the Hubbard model~\cite{Mazurenko2017,Xu2025,Kendrick2025,Bourgund2025,Shao2024,YuXuan2025,Thomas2026,Zhu2026}, which operate at finite temperatures and can directly measure the corresponding observables. A concrete example of such a thermodynamic route is the Slater-Mott crossover in the N\'{e}el-ordered insulating ground state of the half-filled Hubbard model~\cite{Pruschke2003,Borejsza2003,Wang2019,Kim2020}. In our recent work~\cite{Mingzhong2026}, we established a quantitatively controlled and experimentally accessible criterion for this crossover via the sign change of the temperature derivative of double occupancy $D$ near the ground state, namely, the sign of $(\partial D/\partial T)_U$. In the Slater regime, $(\partial D/\partial T)_U>0$ reflects the dominance of charge fluctuations in the system, whereas in the Mott regime, $(\partial D/\partial T)_U<0$ signals that the low-energy physics is governed by spin superexchange. We further corroborated this criterion by the maximum of antiferromagnetic (AFM) correlation length as a function of $U$ at fixed temperature, which marks the onset of spin superexchange physics, and obtained a consistent estimate of the crossover boundary. 

Another more relevant example is the thermal entropy signature of the doping-induced QCP in the pure Hubbard model (without next-nearest-neighbor hoppings). This was first revealed by dynamical cluster approximation calculations for the 2D doped Hubbard model in Refs.~\cite{Macridin2009,Khatami2009,Khatami2011}, which reported a peak in the entropy per site as a function of doping that persists down to $T\to 0$. Through the Maxwell relation, the two sides of the peak should correspond to two phases with distinct thermal properties, thereby indicating a doping-induced quantum phase transition. In Ref.~\cite{Macridin2009}, the authors described this transition as a QCP separating a non-Fermi liquid and a Fermi liquid. Over the past years, subsequent studies~\cite{Mingpu2016,Boxiao2017,Qin2020,Haoxu2022,Simkovic2022,Xiao2023} have provided strong evidence that the ground state of the 2D pure Hubbard model at low doping is very likely a stripe-ordered phase. Accordingly, the doping-induced QCP should correspond to the transition between the stripe-ordered phase in the underdoped regime and the disordered metallic phase in the overdoped regime. An analogous QCP was also reported in the three-dimensional (3D) Hubbard model on a simple cubic lattice using the dynamical vertex approximation~\cite{Katanin2017}, based on the spin susceptibility. Nonetheless, prior studies for the 2D model~\cite{Macridin2009,Khatami2009,Khatami2011} showing the entropy-maximum feature only considered interaction strengths at $U/t\sim 6$, and no analogous study exists for the 3D model. A comprehensive investigation of this behavior in both models is therefore demanded. 

In this work, we present a systematic study of the thermal entropy signature for the doping-induced QCP in the 2D and 3D pure Hubbard models. We apply the finite-temperature auxiliary-field quantum Monte Carlo methods, including the numerically exact determinant quantum Monte Carlo (DQMC) at intermediate to high temperatures and the constrained-path QMC (CPQMC) at low temperatures to control the severe sign problem. We perform calculations for $U/t=4\sim12$ in 2D and $U/t=8$ in 3D, and accordingly locate the entropy maximum, or equivalently the critical doping for the QCP. Near the critical doping, we find that the single-particle spectral function exhibits a pronounced local particle-hole symmetry near the Fermi level. At $U/t=6$ in the 2D model, we further achieve a thermal entropy landscape on the doping-temperature plane, which reveals an intrinsic effect of doping-induced adiabatic cooling. Furthermore, we benchmark CPQMC against DQMC at intermediate temperatures and report low-temperature results for thermodynamics and spin correlations in both the 2D and 3D doped Hubbard models.

The rest of this paper is organized as follows. In Sec.~\ref{sec:ModelMethod}, we first describe the 2D and 3D doped Hubbard model, briefly introduce DQMC and CPQMC methods, and outline the physical quantities involved in this work. In Sec.~\ref{sec:Results}, we present and discuss all the numerical results, related to the thermal entropy signature for the doping-induced QCP, benchmark between DQMC and CPQMC, and low-temperature properties in both models. Finally, in Sec.~\ref{sec:Summary}, we summarize our work, and discuss the implications on future research directions. Appendixes provide supplementary results on the finite-size effects and the benchmark between DQMC and CPQMC.

\section{Model, method, and physical observables}
\label{sec:ModelMethod}

\subsection{The 2D and 3D doped Hubbard models}
\label{sec:Hubbard}

We study the single-band pure Hubbard model on the 2D square lattice and the 3D simple cubic lattice, described by the following Hamiltonian
\begin{equation}\begin{aligned}
\label{eq:Hamiltonian}
\hat{H}
&=\sum_{\mathbf{k}\sigma}\varepsilon_{\mathbf{k}}c_{\mathbf{k}\sigma}^{+}c_{\mathbf{k}\sigma}^{}
+\mu\sum_{\mathbf{i}}(\hat{n}_{\mathbf{i}\uparrow}+\hat{n}_{\mathbf{i}\downarrow}) \\
&\hspace{0.4cm}+U\sum_{\mathbf{i}}\Big(\hat{n}_{\mathbf{i}\uparrow}\hat{n}_{\mathbf{i}\downarrow}
-\frac{\hat{n}_{\mathbf{i}\uparrow}+\hat{n}_{\mathbf{i}\downarrow}}{2}\Big),
\end{aligned}\end{equation}
where $c_{\mathbf{k}\sigma}^{+}$ ($c_{\mathbf{k}\sigma}^{}$) creates (annihilates) a fermion with momentum $\mathbf{k}$ and spin $\sigma$ ($=\uparrow$ or $\downarrow$), and $\hat{n}_{\mathbf{i}\sigma}=c_{\mathbf{i}\sigma}^{+}c_{\mathbf{i}\sigma}^{}$ is the density operator on the lattice site $\mathbf{i}$. Here we only consider the nearest-neighbor hopping $t$, which leads to the kinetic energy dispersion $\varepsilon_{\mathbf{k}}=-2t(\cos k_x+\cos k_y)$ in 2D and $\varepsilon_{\mathbf{k}}=-2t(\cos k_x+\cos k_y+\cos k_z)$ in 3D. The momenta $k_x,k_y$ (and $k_z$) are defined in units of $2\pi/L$ with $L$ as the linear system size. The corresponding noninteracting bandwidths are $W=8t$ and $W=12t$ for the 2D and 3D cases, respectively. The chemical potential term $\mu$ represents a pure doping with $\mu>0$ meaning the hole doping, and $U>0$ stands for the repulsive on-site interaction. We perform all simulations for the supercell containing $N_s=L^d$ lattice sites, with the dimension $d=2$ ($d=3$) for the 2D square (3D simple cubic) lattice. Then the fermion filling is defined as $n=N_e/N_s$, with $N_e=\sum_{\mathbf{i},\sigma}\langle\hat{n}_{\mathbf{i}\sigma}\rangle$ being the total number of fermions, and the hole doping is given by $\delta=1-n$. The system is half-filled (with $n=1$ and $\delta=0$) at $\mu=0$ due to the particle-hole symmetry. We only focus on the hole doping case (with $\mu>0$) in this work, since the electron doping situation is related to it by a particle-hole transformation~\cite{Xu2024}. Throughout this study, we set $t$ as the energy unit.

At half filling, both the 2D and 3D Hubbard models in Eq.~(\ref{eq:Hamiltonian}) host an insulating ground state with N\'{e}el AFM long-range order for arbitrary $U>0$ due to the perfect nesting of the Fermi surface~\cite{LeBlanc2015,Staudt2000}. The 3D model also exhibits a finite-temperature phase transition from the AFM phase to a paramagnetic phase~\cite{Staudt2000,Shao2024,Song2025L,*Song2025B,Sun2025}, while the 2D model remains paramagnetic at any $T>0$ due to the Mermin-Wagner theorem~\cite{Mermin1966}. For both half-filled models, we have previously performed comprehensive studies of the metal-insulator crossover phenomena at finite temperatures~\cite{Song2025L,*Song2025B,Lu2026}, and proposed thermal signatures for the Slater-Mott crossover~\cite{Mingzhong2026} in the N\'{e}el-ordered insulating ground state. These studies have substantially deepened our understanding of the essential physics in the half-filled Hubbard model, especially the interplay between quantum and thermal fluctuations and its influence on the charge, spin, and thermodynamic properties. 

Upon doping, the N\'{e}el-ordered ground state in the half-filled model evolves into an incommensurate stripe-ordered phase~\cite{Mingpu2016,Boxiao2017,Qin2020,Haoxu2022,Simkovic2022,Xiao2023}, with spin stripe wavelength $\lambda_{\rm spin}=2/\delta$ (known as the filled stripe) depending on the hole doping concentration~\cite{Haoxu2022}. In 2D, the corresponding spin-density wave (SDW) vector is given by $\mathbf{Q}_{\rm SDW}=(\pi(1-\delta),\pi)$ or $(\pi,\pi(1-\delta))$~\cite{Boxiao2017,Haoxu2022}. For the 3D case, a similar 3D stripe order emerges upon doping, with the SDW vector reading $\mathbf{Q}_{\rm SDW}=(Q_{\delta},\pi,\pi)$ or $(\pi,Q_{\delta},\pi)$ or $(\pi,\pi,Q_{\delta})$~\cite{Tahvildar1997,Katanin2017,Rampon2025,Lenihan2022}, where the dependence of $Q_{\delta}$ on $\delta$ remains unclear. With further doping, the stripe order is suppressed and eventually destroyed, and gives way to a disordered metallic phase, thereby supporting a doping-induced QCP separating the two phases. Nevertheless, directly locating this QCP in finite-size simulations with conventional order-parameter diagnostics is highly challenging, since the stripe wavelength and the SDW vector $\mathbf{Q}_{\rm spin}$ vary with the doping. Consequently, no single fixed wave vector captures the stripe order across the transition, which prohibits a reliable finite-size scaling analysis for the criticality. In this work, we alternatively probe the QCP through the entropy maximum versus doping, which bypasses the difficulty in order-parameter diagnostics and yields reasonable estimates of the QCP location.

\subsection{The DQMC and CPQMC methods}
\label{sec:Method}

While the 2D and 3D Hubbard models in Eq.~(\ref{eq:Hamiltonian}) are free of the fermion sign problem at half filling owing to the particle-hole symmetry~\cite{Wu2005}, the doped case generally suffers from the sign problem~\cite{Loh1990,Batrouni1990,Batrouni1993,Troyer2005}. We solve the models using two complementary finite-temperature quantum Monte Carlo methods, i.e., DQMC and CPQMC. Both methods apply the Hubbard-Stratonovich (HS) transformation~\cite{Hirsch1983,Assaad1998,Shihao2013,WangDa2014,Xie2025} to decouple the on-site interaction term into free fermions coupled to auxiliary fields, formulate the auxiliary-field configuration weight as a matrix determinant, and calculate the fermionic observables using importance sampling of the configurations. In our simulations, we employ DQMC at intermediate to high temperatures where the sign problem is under control, and switch to CPQMC at low temperatures to control the sign problem.

The DQMC method~\cite{Blankenbecler1981,Hirsch1983,White1989,Scalettar1991,Assaad2008,Chang2015,McDaniel2017,He2019L,Sun2024,Du2025,Song2025L,*Song2025B} is {\it numerically exact}. We apply the standard reweighting technique~\cite{White1989,Assaad2008} to treat the fermion sign problem away from half filling. The resulting sign average $\langle\mathcal{S}\rangle$ decays exponentially with both the inverse temperature and the system size~\cite{Loh1990,Troyer2005}. It also depends strongly on the doping concentration, and the sign problem is typically most severe at intermediate doping~\cite{Iglovikov2015,Song2026}, with its severity linked to the quantum critical behavior~\cite{Mondaini2022}. All implementation details of our DQMC simulations follow Refs.~\cite{Song2025L,*Song2025B,Lu2026,Song2026}, and here we briefly summarize the key ingredients. {\it First}, the symmetric Trotter-Suzuki decomposition is used, which yields an overall error proportional to $(\Delta\tau)^2$ in physical observables (with the discretization of the inverse temperature $\beta=M\Delta\tau$). We adopt $\Delta\tau t=0.02$ for the 2D model and $\Delta\tau t=0.04$ for the 3D model, and have verified that the residual Trotter error is smaller than the statistical uncertainty. {\it Second}, we use the HS transformation with two-component auxiliary fields~\cite{Hirsch1983} into the spin-$\hat{s}^z$ channel, in both DQMC and CPQMC simulations. {\it Third}, the fast Fourier transform~\cite{He2026,Houmin2026} and the delayed update~\cite{McDaniel2017,Sun2024,Du2025} are implemented to accelerate the simulations in both DQMC and CPQMC, and the $\tau$-line global update~\cite{Scalettar1991} is incorporated in DQMC to improve the sampling efficiency. 

The finite-temperature CPQMC method~\cite{Zhang1999,He2019B} applies the constrained-path approximation~\cite{Shiwei1995,Shiwei1997,Shiwei2019Review} to control the sign problem, at the expense of introducing a systematic bias. The constraint is implemented through a gauge condition on the sign (or phase) of the configuration (also termed path) according to its projected contribution to the partition function. When the gauge condition is exact, the constraint becomes exact as well~\cite{Shiwei2019Review}. In practical simulations, the gauge condition is implemented approximately through a trial density matrix associated with a trial Hamiltonian $\hat{H}_{T}$. For the Hubbard model~(\ref{eq:Hamiltonian}), $\hat{H}_{T}$ is typically chosen as the effective Hamiltonian obtained from Hartree-Fock (HF) calculations. Our previous benchmark study~\cite{He2019B} demonstrated that $\hat{H}_{T}$ from a restricted HF can produce quite accurate results for various static observables, with its low-temperature results smoothly connecting to those from ground-state CPQMC calculations~\cite{Shiwei1995,Shiwei1997,Shiwei2019Review}. Over the past few years, the finite-temperature CPQMC method has been applied to several important frontier problems, including the temperature dependence of stripe orders~\cite{Xiao2023} and quantitative benchmark for optical lattice experiment~\cite{Xu2025} in the 2D doped Hubbard model, the exotic pairing in a spin-imbalanced attractive Hubbard model~\cite{Feng2026,Hartke2025}, and the uniform electron gas with long-range Coulomb interactions~\cite{Joonho2021}. In this work, we adopt the restricted HF type of trial Hamiltonian reading $\hat{H}_T=\sum_{\mathbf{k}\sigma}\varepsilon_{\mathbf{k}}c_{\mathbf{k}\sigma}^+c_{\mathbf{k}\sigma}^{}+\mu_T\sum_{\mathbf{i}}(\hat{n}_{\mathbf{i}\uparrow}+\hat{n}_{\mathbf{i}\downarrow})$, where $\mu_T$ is the adjustable trial chemical potential. For the doped Hubbard model, $\mu_T$ is tuned self-consistently for fixed-$\mu$ (fixed-$n$) simulations until the filling of $\hat{H}_T$ agrees with the CPQMC average $\langle n_{\mathrm{CP}}\rangle$ (the desired filling $n_{\rm fix}$) within the statistical uncertainty. All other implementation details of CPQMC, including the population control, numerical stabilization, and measurements of observables can be found in Refs.~\cite{Shiwei2019Review,He2019B}.

To reduce the finite-size effects, we apply the twist-averaged boundary conditions (TABC)~\cite{Lin2001,Qin2016,Xu2024,Houmin2026} in all DQMC simulations (except for the results in Fig.~\ref{fig:Fig09DouOcc2D}). We instead use periodic boundary conditions (PBC) in CPQMC simulations, due to the relatively heavier computational cost. In TABC simulations, we generate $N_{\Theta}$ sets of twist angles, $\boldsymbol{\Theta}=(\Theta_x,\Theta_y)$ in 2D and $(\Theta_x,\Theta_y,\Theta_z)$ in 3D, from a quasirandom sequence~\cite{Qin2016}, carry out an independent simulation for each set, and average the resulting observables. To maintain the translational symmetry of the supercell, we distribute the twist phase $\Theta_{\alpha}$ (with $-\pi\le\Theta_{\alpha}<\pi$) uniformly over all the bonds along the $\alpha$ direction ($\alpha=x,y$ in 2D and $\alpha=x,y,z$ in 3D), i.e., we alter the hopping $t$ to $te^{i\Theta_{\alpha}/L}$~\cite{Houmin2026}, and use the same twist angles for both spin species. This TABC average can be viewed as a sampling of $\mathbf{k}$ points in the Brillouin zone, which can be much more densely than that in PBC simulations, thus bringing the results considerably closer to the thermodynamic limit at the same $L$~\cite{Lin2001,Qin2016}. We find that $N_{\Theta}\sim30$ is sufficient to achieve well-converged results for involved calculations in the present study. 

\subsection{Physical observables}
\label{sec:PhyObs}

In this subsection, we outline the physical observables computed in our DQMC and CPQMC simulations, including thermodynamic, magnetic, and dynamical observables, which are used to locate the entropy maximum at finite doping and to characterize the evolution of the physical properties with doping and temperature.

For the thermodynamic properties, we measure the double occupancy $D=N_s^{-1}\sum_{\mathbf{i}}\langle\hat{n}_{\mathbf{i}\uparrow}\hat{n}_{\mathbf{i}\downarrow}\rangle$, with $\langle\cdot\rangle$ meaning the grand canonical ensemble average. We also calculate the total energy density $e=\langle\hat{H}\rangle/N_s=e_k+Uh_I+\mu n$, where $e_k=N_s^{-1}\sum_{\mathbf{k}\sigma}\varepsilon_{\mathbf{k}}\langle\hat{n}_{\mathbf{k}\sigma}\rangle$ with $\hat{n}_{\mathbf{k}\sigma}=c_{\mathbf{k}\sigma}^{+}c_{\mathbf{k}\sigma}^{}$ is the kinetic energy density, and $Uh_I$ the interaction energy density with $h_I=N_s^{-1}\sum_{\mathbf{i}}\langle\hat{n}_{\mathbf{i}\uparrow}\hat{n}_{\mathbf{i}\downarrow}-(\hat{n}_{\mathbf{i}\uparrow}+\hat{n}_{\mathbf{i}\downarrow})/2\rangle$ (also expressed as $h_I=D-n/2$). Based on the results of $D$ and $e$, we can compute the thermal entropy $S$ following the schemes developed in our previous work~\cite{Song2026}. Specifically, we can evaluate the thermal entropy as functions of temperature ($T$), interaction strength ($U$), and chemical potential ($\mu$). In this work, we focus on the entropy density (per site) as $\boldsymbol{s}=S/N_s$ (in units of $k_B$), and mainly concern $\boldsymbol{s}$ versus $T$ at half filling for fixed $U$ and $\boldsymbol{s}$ versus $\mu$ at fixed $U$ and $T$. For the former, we compute $\boldsymbol{s}(T)$ using the following formula~\cite{Song2025B,Song2026}
\begin{equation}\begin{aligned}
\label{eq:EntropyT}
\boldsymbol{s}(T) = \ln{4} + \frac{e(T)}{T} - \int_{T}^{T_0} \frac{e(T')}{T^{'2}} \dd T' - \int_{0}^{\beta_0} e(\beta') \dd \beta'.
\end{aligned}\end{equation}
where $\ln 4$ is the entropy density at $T=\infty$, and $T_0 = 1/\beta_0>T$ denotes an intermediate temperature. This hybrid formula separates the integration into a low-$T$ part over $T$ and a high-$T$ part over $\beta$, with an intermediate $T_0$ introduced to evaluate the integral more accurately. Note that Eq.~(\ref{eq:EntropyT}) can be directly applied to the doped case within fixed-$\mu$ calculations. For fixed-$n$ simulations, two modifications must be made~\cite{Song2026}: (i) the entropy density at $T=\infty$ reads $\boldsymbol{s}(\infty)=\ln 4 - n\ln n - (2-n)\ln(2-n)$; (ii) the total energy density $e$ must be replaced by $e_{\rm in}=e_k+Uh_I$. For the second case, we evaluate $\boldsymbol{s}(\mu)$ at fixed $U$ and $T$ using the following formula~\cite{Song2026}
\begin{equation}\begin{aligned}
\label{eq:EntropyMu}
\boldsymbol{s}(\mu)=\boldsymbol{s}(\mu_0)+\frac{1}{T}\Big[e(\mu)-e(\mu_0)-\int_{\mu_0}^{\mu}n(\mu^{\prime})\dd\mu^{\prime}\Big],
\end{aligned}\end{equation}
with $\mu_0$ as the chemical potential of a reference point and $\boldsymbol{s}(\mu_0)$ being its entropy density. 
This formula only needs the filling $n(\mu)$ along the integration path and energies at the two endpoints (i.e., $\mu$ and $\mu_0$), and is thus convenient for computing the entropy across doping. Since the filling $n$ and doping concentration $\delta=1-n$ are monotonic functions of $\mu$, we can readily obtain the entropy as a function of doping $\delta$, i.e., $\boldsymbol{s}(\delta) = \boldsymbol{s}(\mu(\delta))$. Theoretically, $\boldsymbol{s}(\mu)$ or $\boldsymbol{s}(\delta)$ can also be computed using Eq.~(\ref{eq:EntropyT}) along a fixed-$\mu$ or fixed-$n$ path on the temperature axis, an approach that was indeed applied in Refs.~\cite{Macridin2009,Khatami2009,Khatami2011}. However, this approach is rather inefficient and more computationally demanding, since for every $\mu$ or $\delta$ one needs to perform a full temperature integration to obtain the entropy. By contrast, using Eq.~(\ref{eq:EntropyMu}), we only need to perform the simulations at a group of $\mu$ values at fixed $T$ and $U$, and map out the entire curve of $\boldsymbol{s}(\mu)$ or $\boldsymbol{s}(\delta)$. In our calculations, we typically choose the half filling point with $\mu_0=0$ as the reference point, and accordingly plot the results of $\boldsymbol{s}(\delta)-\boldsymbol{s}(0)$ as $\boldsymbol{s}(\mu_0)$ only contributes an additive constant to $\boldsymbol{s}(\delta)$. The half-filled result $\boldsymbol{s}(0)$ can be computed independently using Eq.~(\ref{eq:EntropyT}) or another scheme involving an integral of $D$ over $U$~\cite{Song2025B,Song2026}. We have already presented extensive data of $\boldsymbol{s}(0)$ in both the 2D and 3D half-filled Hubbard models in our previous studies~\cite{Song2025L,*Song2025B,Lu2026,Song2025CPL}. Details on the efficient numerical evaluation of the integrals in Eqs.~(\ref{eq:EntropyT}) and~(\ref{eq:EntropyMu}), as well as the uncertainty estimation, can be found in Refs.~\cite{Song2025B,Song2026}.

The variation of the entropy $\boldsymbol{s}(\mu)$ with the chemical potential $\mu$ is connected to that of the filling $n(T)$ with temperature $T$ through the Maxwell relation~\cite{Song2026}
\begin{equation}\begin{aligned}
\label{eq:Maxwell}
\Big(\frac{\partial\boldsymbol{s}}{\partial\mu}\Big)_{U,T}=-\Big(\frac{\partial n}{\partial T}\Big)_{U,\mu},
\end{aligned}\end{equation}
where the minus sign on the right-hand side results from our $+\mu n$ convention for the chemical potential term in the Hamiltonian~(\ref{eq:Hamiltonian}). Consequently, an extremum of $\boldsymbol{s}(\mu)$ coincides with a stationary point of $n(T)$ at the same $U$, $T$, and $\mu$. This relation provides an independent criterion for locating the entropy maximum using the condition $(\partial n/\partial T)_{U,\mu}=0$, as examined in Sec.~\ref{sec:EntropyMax}.

For the magnetic properties, we measure the short-range spin correlations~\cite{Song2025B}
\begin{equation}\begin{aligned}
\label{eq:SpinCorr}
C^X=\frac{1}{3z_X}\sum_{\mathbf{r}\in X}\sum_{\alpha}C_{\alpha\alpha}(\mathbf{r}),
\end{aligned}\end{equation}
where $X=\mathrm{NN}$ (for nearest-neighbor sites) or $\mathrm{NNN}$ (for next-nearest-neighbor sites), and $\mathbf{r}$ runs over the $z_X$ displacement vectors connecting a site to all its neighbors of type $X$. Here $C_{\alpha\alpha}(\mathbf{r})=N_s^{-1}\sum_{\mathbf{i}}\langle\hat{s}_{\mathbf{i}}^{\alpha}\hat{s}_{\mathbf{i}+\mathbf{r}}^{\alpha}\rangle$ is the equal-time spin-spin correlation function, with $\hat{s}_{\mathbf{i}}^{\alpha}$ ($\alpha=x,y,z$) as the $\alpha$-component of the spin operator on site $\mathbf{i}$, for instance, $\hat{s}_{\mathbf{i}}^z=(\hat{n}_{\mathbf{i}\uparrow}-\hat{n}_{\mathbf{i}\downarrow})/2$. We have $z_{\mathrm{NN}}=z_{\mathrm{NNN}}=4$ for the 2D square lattice, and $z_{\mathrm{NN}}=6$ and $z_{\mathrm{NNN}}=12$ for the 3D simple cubic lattice. The prefactor $1/3$ in Eq.~(\ref{eq:SpinCorr}) stands for the average over the three spin components.

For the dynamical observables, we focus on the local single-particle spectrum $A_{\mathrm{loc}}(\omega)$, which is obtained from the imaginary-time single-particle Green's function computed using
\begin{equation}\begin{aligned}
\label{eq:LocalGreen}
G_{\mathrm{loc}}(\tau)=\frac{1}{2N_s}\sum_{\mathbf{i},\sigma}
\big\langle c_{\mathbf{i}\sigma}^{}(\tau)c_{\mathbf{i}\sigma}^{+}(0)\big\rangle.
\end{aligned}\end{equation}
Here the prefactor $1/(2N_s)$ averages $G_{\mathrm{loc}}(\tau)$ over all the $2N_s$ single-particle orbitals (sites and spins), and $A_{\mathrm{loc}}(\omega)$ is normalized as $\int_{-\infty}^{+\infty}A_{\mathrm{loc}}(\omega)\dd\omega=1$, with $\omega$ measured from the chemical potential. Specifically, we implement the stochastic analytic continuation (SAC) method~\cite{Sandvik2016,Shao2023} to compute $A_{\mathrm{loc}}(\omega)$, which numerically inverts the relation $G_{\mathrm{loc}}(\tau)=\int_{-\infty}^{+\infty}A_{\mathrm{loc}}(\omega)e^{-\tau\omega}/(1+e^{-\beta\omega})\dd\omega$.

\section{Numerical results}
\label{sec:Results}

In this section, we present and discuss our numerical results that are organized in three parts. In Sec.~\ref{sec:EntropyMax}, we show the entropy maxima obtained from DQMC in both 2D and 3D, together with the associated emergent local particle-hole symmetry. In Sec.~\ref{sec:LowTEntropy}, we extend the entropy calculations of the 2D model at $U/t=6$ to lower temperatures using CPQMC. Then in Sec.~\ref{sec:LocalObs}, we examine the doping evolution of the thermodynamics and spin correlations at low temperatures.

\subsection{Entropy maximum and emergent local particle-hole symmetry}
\label{sec:EntropyMax}

In this subsection, we focus on the doping dependence of the thermal entropy density $\boldsymbol{s}$ at fixed $U$ and $T$, elucidate its connection to the doping-induced QCP via the Maxwell relation, and illustrate the emergent local particle-hole symmetry around the critical doping in the fermion spectrum.

\begin{figure}[t]
\centering
\includegraphics[width=1.00\linewidth]{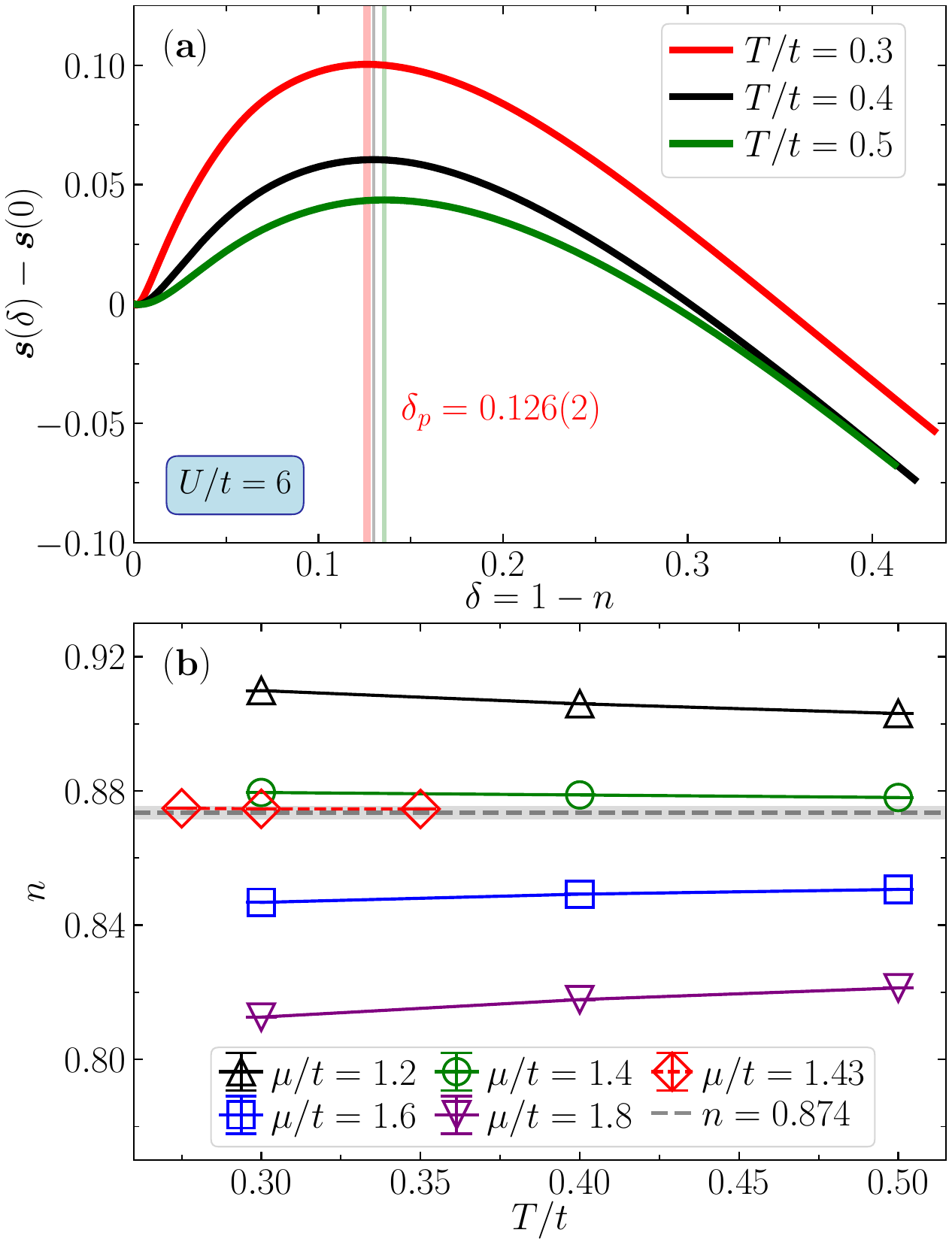}
\caption{
DQMC results for the 2D doped Hubbard model at $U/t=6$. Panel (a) plots the entropy difference $\boldsymbol{s}(\delta)-\boldsymbol{s}(0)$ as a function of hole doping $\delta=1-n$ at $T/t=0.3$, $0.4$, and $0.5$, computed via Eq.~(\ref{eq:EntropyMu}), with the half-filled values $\boldsymbol{s}(0)=0.3923(3)$, $0.5166(1)$, and $0.6005(1)$, respectively. The error bars are indicated by the line widths. The vertical shading bands, in the same colors as the corresponding curves, mark the fitted peak positions for the three temperatures, at $\delta_p=0.126(2)$, $0.130(1)$, and $0.136(2)$. Panel (b) shows the fermion filling $n$ as a function of $T/t$ at $\mu/t=1.2$, $1.4$, $1.43$, $1.6$, and $1.8$. The horizontal dashed line marks the peak filling $n_p=0.874$ determined from the $T/t=0.3$ curve in (a), with the gray shading indicating its uncertainty. These results are from $L=12$ system under TABC.
}
\label{fig:Fig01Entropy2D}
\end{figure}

In Fig.~\ref{fig:Fig01Entropy2D}(a), we present the DQMC results of the entropy difference $\boldsymbol{s}(\delta)-\boldsymbol{s}(0)$, computed via Eq.~(\ref{eq:EntropyMu}) with $\mu_0=0$, as a function of hole doping $\delta=1-n$ for the 2D Hubbard model at $U/t=6$ and $T/t=0.3$, $0.4$, and $0.5$, from the $L=12$ system. At all three temperatures, $\boldsymbol{s}$ first increases with $\delta$, reaches a maximum at $\delta_p=0.126(2)$, $0.130(1)$, and $0.136(2)$, respectively, and then decreases at larger $\delta$. Upon cooling, the maximum moves slightly toward half filling, approaches $\delta\sim1/8$, and becomes more pronounced. Combined with the half-filled values $\boldsymbol{s}(0)=0.3923(3)$, $0.5166(1)$, and $0.6005(1)$ at $T/t=0.3$, $0.4$, and $0.5$, respectively, these results show that $\boldsymbol{s}(\delta)$ decreases upon cooling at all fillings, even around $\delta_p$. The more pronounced maximum upon cooling thus reflects a slower entropy decrease around $\delta_p$ than at half filling.

The nonmonotonic doping dependence can be understood from the comparison with the high-temperature limit at fixed filling. At $T/t=\infty$, the entropy density at a fixed $n=1-\delta$ is given by $\boldsymbol{s}_n(\infty)=\ln 4-(1-\delta)\ln(1-\delta)-(1+\delta)\ln(1+\delta)$~\cite{Song2026}, and its doping derivative is $\partial\boldsymbol{s}_n(\infty)/\partial\delta=\ln[(1-\delta)/(1+\delta)]<0$ for $0<\delta<1$. Hence the entropy at $T=\infty$ is largest at half filling and decreases with hole doping. The initial increase in Fig.~\ref{fig:Fig01Entropy2D}(a) is opposite to this trend, and can be attributed to the suppression of both charge and spin fluctuations near half filling at lower temperatures. In the charge channel, the on-site repulsion suppresses the double occupancy and freezes the local charge fluctuations at half filling, while doping introduces mobile holes that restore part of the charge entropy. In the spin channel, the AFM spin correlations among the local moments further quench the spin entropy near half filling, and a finite density of holes weakens these correlations, leaving a larger entropy at the same temperature. In the opposite dilute limit $\delta\to1$ ($n\to0$), the entropy density vanishes together with the density of thermally active degrees of freedom. Since $\boldsymbol{s}$ first increases with doping from half filling and eventually decreases to zero, it necessarily passes through a maximum at intermediate doping. Since the initial increase stems from the interaction-driven entropy suppression near half filling, such a maximum is expected to be a generic feature of the doped Hubbard model at intermediate to strong interactions~\cite{Lenihan2021}.

Combining the Maxwell relation in Eq.~(\ref{eq:Maxwell}) with the charge compressibility $\kappa=-(\partial n/\partial\mu)_{U,T}$ (where the minus sign accounts for the $+\mu n$ convention), we obtain
\begin{equation}\begin{aligned}
\label{eq:DensityResp}
\hspace{-0.193cm}
\Big(\frac{\partial n}{\partial T}\Big)_{U,\mu}
=\kappa\Big(\frac{\partial\mu}{\partial T}\Big)_{U,n}
=\kappa\Big(\frac{\partial\boldsymbol{s}}{\partial n}\Big)_{U,T}
= -\kappa\Big(\frac{\partial\boldsymbol{s}}{\partial\delta}\Big)_{U,T}.
\end{aligned}\end{equation}
Since $\kappa$ is positive, $(\partial n/\partial T)_{U,\mu}$ has opposite sign to that of the entropy slope $(\partial\boldsymbol{s}/\partial\delta)_{U,T}$, which can be directly read off from the entropy curves in Fig.~\ref{fig:Fig01Entropy2D}(a). Thus, an entropy maximum at $n_p=1-\delta_p$, where $(\partial\boldsymbol{s}/\partial\delta)_{U,T}=0$, divides the hole doping into two regimes with opposite signs of $(\partial n/\partial T)_{U,\mu}$ as
\begin{equation}\begin{aligned}
\label{eq:PeakRespSign}
\Big(\frac{\partial n}{\partial T}\Big)_{U,\mu}
\begin{cases}
<0,& 1>n>n_p,\\
=0,& n=n_p,\\
>0,& n_p>n>0.
\end{cases}
\end{aligned}\end{equation}
This means that on the left side of the entropy peak, $n(T)$ decreases with increasing $T$, whereas on the right side, $n(T)$ increases with increasing $T$. Such a distinctive behavior indicates different quantum phases on the two sides of the entropy maximum. Specifically, the behavior $(\partial n/\partial T)_{U,\mu}<0$ is consistent with the pseudogap state~\cite{Khatami2011}, which was shown to evolve into the $T=0$ stripe-ordered phase as $T/t$ decreases in the 2D doped Hubbard model~\cite{Simkovic2024}. By comparison, the opposite behavior, $(\partial n/\partial T)_{U,\mu}>0$, aligns with a more conventional Fermi-liquid-like state. Therefore, upon cooling, the peak filling of $\boldsymbol{s}(\delta)$ should approach the critical filling at the doping-induced QCP. Under this scenario, the entropy maximum at finite temperatures serves as a reasonable estimate of the QCP location.

In Fig.~\ref{fig:Fig01Entropy2D}(b), we plot the DQMC results of $n$ versus $T/t$ at several fixed $\mu/t$ for the same $L=12$ system. With increasing $T/t$ from $0.3$ to $0.5$, $n$ decreases at $\mu/t=1.2$ and $1.4$ with $n>n_p$, whereas it increases at $\mu/t=1.6$ and $1.8$ with $n<n_p$, in agreement with Eq.~(\ref{eq:PeakRespSign}). Moreover, the $\mu/t=1.43$ results, lying between these two groups, remain nearly temperature independent and match $n_p=0.874(2)$ from the $T/t=0.3$ entropy maximum, directly confirming $(\partial n/\partial T)_{U,\mu}=0$ at $n=n_p$. The small residual variation away from $T/t=0.3$ conforms with the weak temperature dependence of $n_p$.

Besides the maximum at $n_p$, the entropy also has an extremum at half filling, which originates from the particle-hole symmetry. This symmetry pins the filling to $n=1$ at $\mu=0$ for any $U$ and $T$, so that $(\partial n/\partial T)_{U,\mu}=0$ and thus $(\partial\boldsymbol{s}/\partial n)_{U,T}=0$ at half filling according to Eq.~(\ref{eq:DensityResp}). This extremum also follows directly from the particle-hole transformation, which maps $\mu$ to $-\mu$ and $n$ to $2-n$ at fixed $U$, and thus renders $\boldsymbol{s}(n)$ symmetric about $n=1$ at fixed $U$ and $T$. Combined with this symmetry, the initial increase of $\boldsymbol{s}$ with $\delta$ in Fig.~\ref{fig:Fig01Entropy2D}(a) shows that this extremum is a local minimum in $\boldsymbol{s}(\delta)$ for $U/t=6$.

\begin{figure}[t]
\centering
\includegraphics[width=1.00\linewidth]{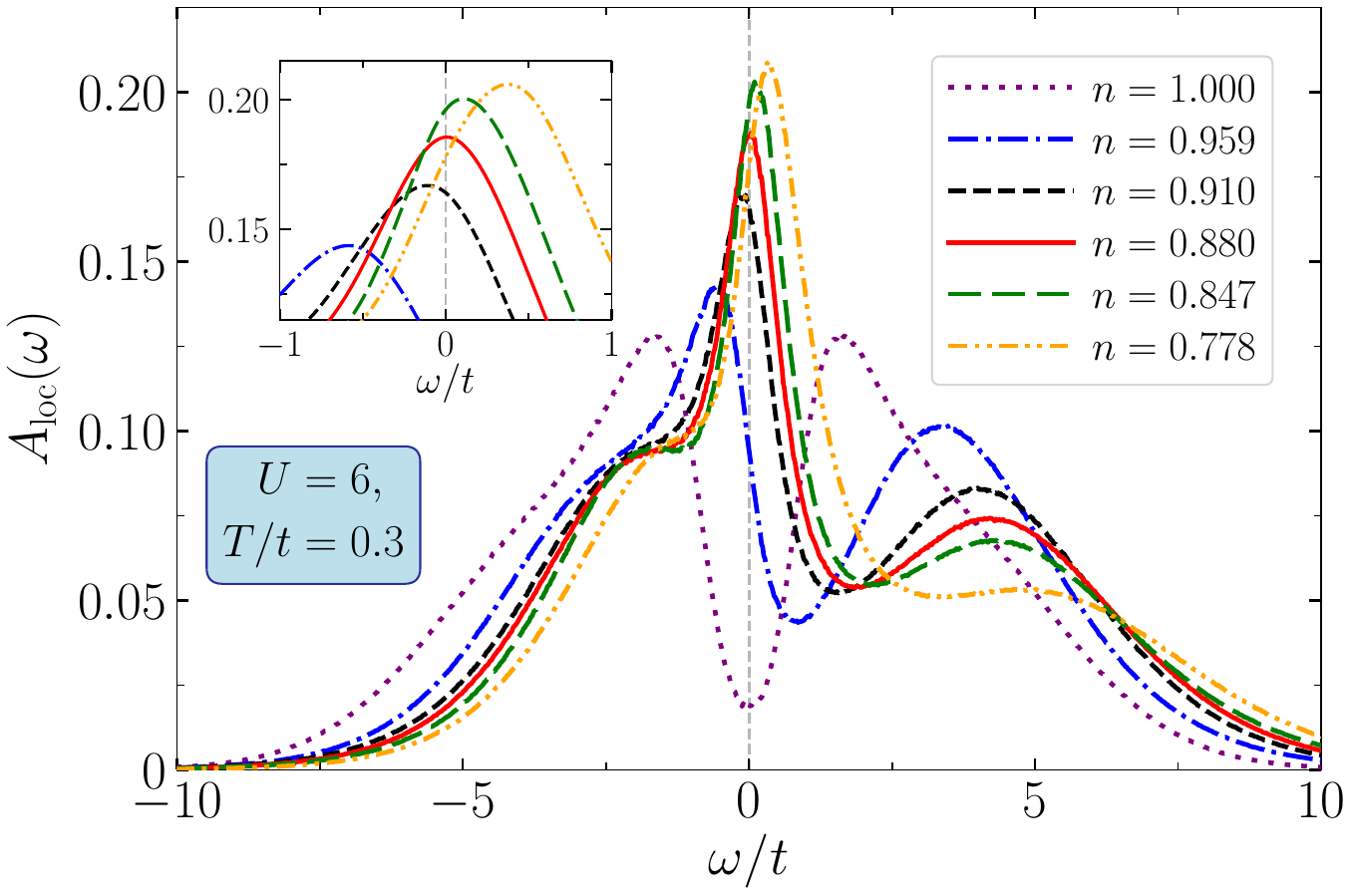}
\caption{
Local single-particle spectrum $A_{\mathrm{loc}}(\omega)$ as a function of $\omega/t$ for the 2D Hubbard model at $U/t=6$ and $T/t=0.3$, at fermion fillings $n=1.000$ (half filling), $0.959$, $0.910$, $0.880$, $0.847$, and $0.778$. The red solid curve plots the spectrum at $n=0.880$ ($\mu/t=1.4$), fairly close to the entropy-peak filling at this temperature. The inset enlarges the low-frequency region, and the gray vertical dashed lines mark $\omega=0$. These DQMC results are from $L=12$ system under TABC.
}
\label{fig:Fig02Aloc2D}
\end{figure}

In Fig.~\ref{fig:Fig02Aloc2D}, we present the local spectrum $A_{\mathrm{loc}}(\omega)$ of the 2D model at $U/t=6$ and $T/t=0.3$ for six fillings from $n=1$ to $0.778$, obtained from DQMC for $L=12$ via SAC. At half filling, $A_{\mathrm{loc}}(\omega)$ is symmetric about $\omega=0$, with two shoulders and a pronounced dip at $\omega=0$, corresponding to the bad metal regime identified in Ref.~\cite{Lu2026}. These shoulders evolve into the upper and lower Hubbard bands~\cite{Hubbard1963} toward the strong interaction limit. Upon hole doping, the spectral weight around $\omega=0$ recovers rapidly, and a low-frequency peak emerges. Meanwhile, the shoulder on the positive-frequency side gradually moves toward higher frequencies and loses height. As shown in the inset, with decreasing $n$, the low-frequency peak shifts from negative to positive frequencies, and its height gradually increases. In particular, at $n=0.880$ ($\mu/t=1.4$), fairly close to $n_p=0.874(2)$, the low-frequency peak is approximately symmetric about $\omega=0$, signaling the emergent local particle-hole symmetry near the entropy maximum. We find similar results of $A_{\mathrm{loc}}(\omega)$ at other temperatures near the entropy peak filling. 

\begin{figure}[t]
\centering
\includegraphics[width=1.00\linewidth]{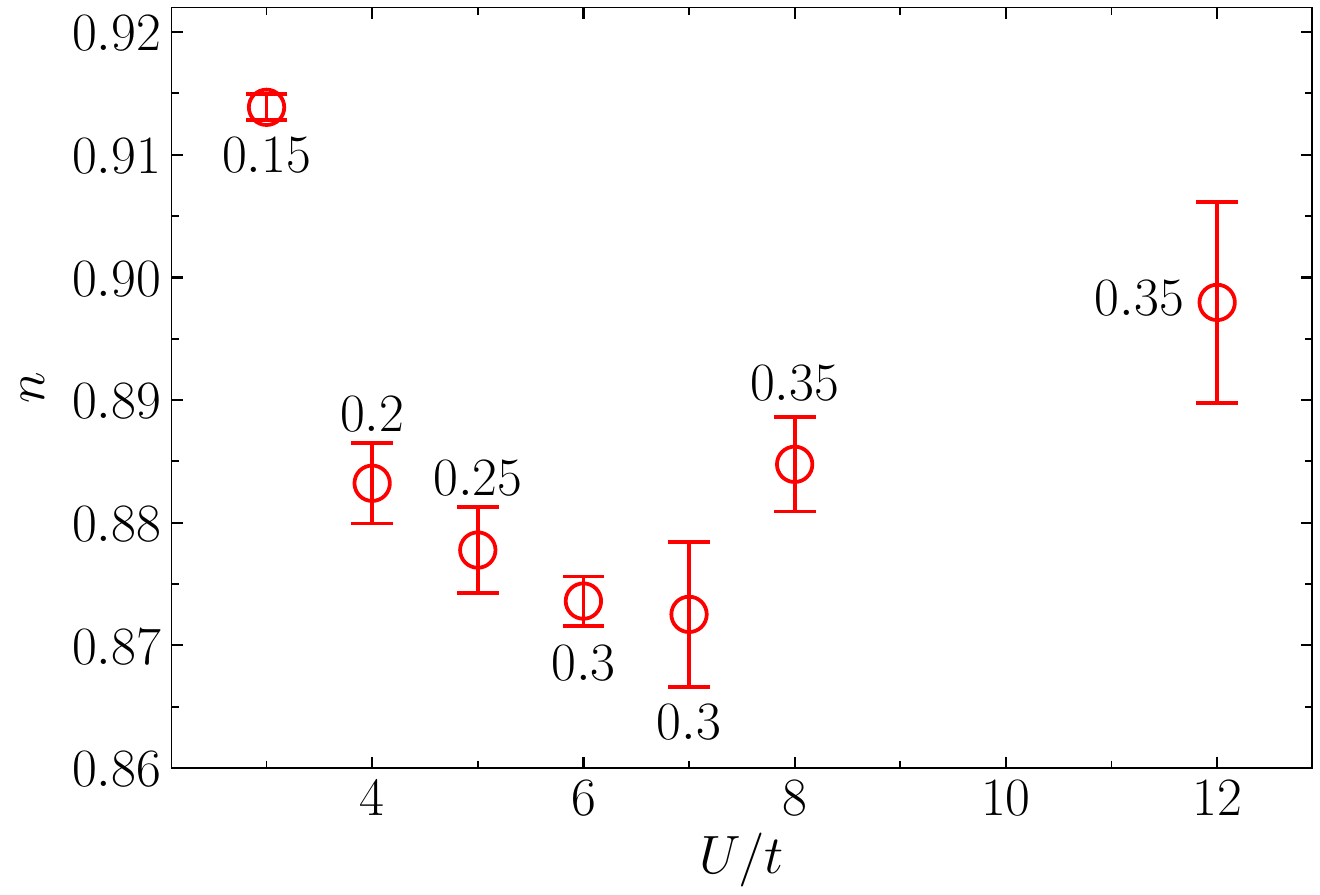}
\caption{
Entropy-peak filling $n_p$ versus $U/t$ for the 2D Hubbard model from DQMC. For each $U/t$, $n_p$ is extracted from the entropy maximum at the lowest temperature accessible in DQMC simulations, with the value of $T/t$ labeled next to each symbol. These results are from $L=12$ system for $3\le U/t\le8$ and $L=6$ for $U/t=12$, under TABC. The finite-size effects are relatively small in the large-$U$ regime.
}
\label{fig:Fig03PeakVsU}
\end{figure}

In Fig.~\ref{fig:Fig03PeakVsU}, we present the entropy-peak filling $n_p$ as a function of $U/t$ for the 2D Hubbard model. For each $U/t$ value, $n_p$ is extracted from the entropy maximum at the lowest temperature accessible in our DQMC simulations, ranging from $T/t=0.15$ at $U/t=3$ to $0.35$ at $U/t=8$ and $12$. These results are from $L=12$ for $3\le U/t\le8$ and $L=6$ for $U/t=12$, considering that the finite-size effects are relatively small in the large-$U$ regime. With increasing $U/t$, $n_p$ initially decreases from $0.914(1)$ at $U/t=3$, reaches a minimum around $U/t=6$--$7$ with $0.874(2)$ and $0.873(6)$, respectively, and then increases to $0.885(4)$ at $U/t=8$ and $0.898(8)$ at $U/t=12$. The largest peak doping thus appears at $U/t=6\sim8$. Moreover, our results at $U/t=4$ and $6$ are close to those obtained at the same temperatures in Ref.~\cite{Song2026}, which found no entropy peak at $U/t=2$ and $T/t=0.2$.

The $n_p$ results in Fig.~\ref{fig:Fig03PeakVsU} are obtained at finite temperatures, and thus do not directly give the QCP location, which strictly occurs at $T=0$. Upon cooling, $n_p$ varies only weakly, decreasing for $U/t\lesssim5$ (not shown) and increasing for $U/t\gtrsim5$, as shown for $U/t=6$ in Fig.~\ref{fig:Fig01Entropy2D}(a). Given this weak temperature dependence, the nonmonotonic behavior of $n_p$ is not expected to be removed at lower temperatures. Notably, the reversal of this temperature dependence around $U/t\simeq5$ is close to the Slater-Mott crossover in the half-filled 2D Hubbard model~\cite{Mingzhong2026}, located at $U/t\simeq5.3$--$6.0$ for $0.14\lesssim T/t\lesssim0.22$ and extrapolated to $U/t=4.0(2)$ at $T=0$. The temperature evolution of the entropy maximum may thus be governed by distinct mechanisms for $U/t\lesssim5$ and $U/t\gtrsim5$, associated with the Slater and Mott regimes at half filling, respectively.

The entropy maximum is present at all interaction strengths over $3\le U/t\le12$ in Fig.~\ref{fig:Fig03PeakVsU}, and so is the sign change of $(\partial n/\partial T)_{U,\mu}$ across it according to Eq.~(\ref{eq:PeakRespSign}). Together with its absence at $U/t=2$~\cite{Song2026}, this suggests that the entropy maximum is a generic feature of the 2D doped Hubbard model in the intermediate to strong interaction regime. However, in the existing ground-state phase diagrams, the stripe or SDW order extends to larger hole doping with increasing $U/t$, i.e., the critical filling decreases monotonically with $U/t$~\cite{Xu2011,Haoxu2022}. The nonmonotonic $n_p(U)$ in Fig.~\ref{fig:Fig03PeakVsU} thus appears inconsistent with these phase diagrams. This discrepancy may be attributed to the approximations or symmetry-breaking fields used in the previous calculations. The unrestricted Hartree-Fock calculations~\cite{Xu2011} neglect quantum fluctuations, while the ground-state constrained-path auxiliary-field quantum Monte Carlo calculations~\cite{Haoxu2022} apply staggered pinning fields at the boundaries of the simulated system.

\begin{figure*}[t]
\centering
\includegraphics[width=1.00\linewidth]{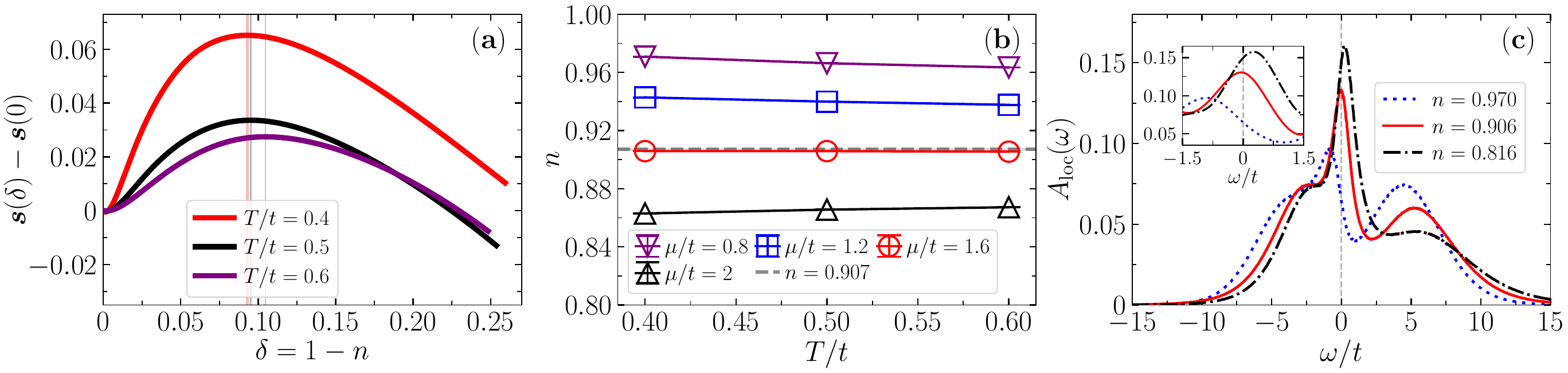}
\caption{
DQMC results for the 3D doped Hubbard model at $U/t=8$. Panel (a) plots the entropy difference $\boldsymbol{s}(\delta)-\boldsymbol{s}(0)$ as a function of hole doping $\delta=1-n$ at $T/t=0.4$, $0.5$, and $0.6$, with the half-filled values $\boldsymbol{s}(0)=0.4807(4)$, $0.5790(2)$, and $0.6364(1)$, respectively. The error bars are indicated by the line widths. The vertical shading bands, in the same colors as the corresponding curves, mark the fitted peak positions for the three temperatures, at $\delta_p=0.093(1)$, $0.095(1)$, and $0.105(1)$. Panel (b) shows the fermion filling $n$ as a function of $T/t$ at $\mu/t=0.8$, $1.2$, $1.6$, and $2.0$. The horizontal dashed line and gray shading mark the entropy-peak filling $n_p=0.907(1)$ determined from the $T/t=0.4$ curve in (a). Panel (c) shows the local single-particle spectrum $A_{\mathrm{loc}}(\omega)$ at $T/t=0.4$ for $n=0.970$, $0.906$, and $0.816$. The inset enlarges the low-frequency region, and the gray vertical dashed lines mark $\omega=0$. The red solid line plots the $A_{\mathrm{loc}}(\omega)$ at $n=0.906$ (with $\mu/t=1.6$), close to the entropy-peak filling at $T/t=0.4$. These results are obtained under TABC, with $L=6$ used in (a) and (b) and $L=8$ in (c). The peak position in (a) is consistent between $L=6$ and $L=8$ (see Fig.~\ref{fig:FigB1} in Appendix~\ref{sec:FiniteSize3D}).
}
\label{fig:Fig04Entropy3D}
\end{figure*}

Physically, the nonmonotonic dependence of $n_p$ on $U/t$ can be understood from the evolution of the AFM background with $U/t$. The stripe order relies on this background, which sustains the AFM domains, stiffens the antiphase domain walls between them, and binds the holes to these walls. As $U/t$ increases from weak to intermediate interactions, the on-site repulsion suppresses the double occupancy and thus enhances the local moments and the AFM correlations. This may allow the stripe order to persist to larger hole doping, and $n_p$ thus initially decreases. At strong interactions, the AFM correlations are instead set by the exchange coupling $J=4t^2/U$, which decreases with increasing $U/t$ and vanishes as $U/t\to\infty$, while the kinetic energy of the holes remains of order $t$. At a fixed nonzero doping, the mobile holes thus more easily destroy the AFM background, and the critical filling does not necessarily continue to decrease with $U/t$. This nonmonotonic evolution of the AFM background is also reflected in the N\'eel temperature of the half-filled 3D Hubbard model, which first increases and then decreases with $U/t$ and reaches its maximum around $U/t\simeq8$~\cite{Song2025B}. The pinning fields applied in Ref.~\cite{Haoxu2022} stabilize the AFM background against the hole motion. This may result in the increase of the critical filling to larger $U/t$ in those calculations.

We then turn to the 3D doped Hubbard model. In Fig.~\ref{fig:Fig04Entropy3D}, we present the DQMC results for $U/t=8$, analogous to those for the 2D model in Figs.~\ref{fig:Fig01Entropy2D} and~\ref{fig:Fig02Aloc2D}. In Fig.~\ref{fig:Fig04Entropy3D}(a), we plot the entropy difference $\boldsymbol{s}(\delta)-\boldsymbol{s}(0)$ versus $\delta$ at $T/t=0.4$, $0.5$, and $0.6$ for $L=6$. Resembling the 2D case, it exhibits a maximum at $\delta_p=0.093(1)$, $0.095(1)$, and $0.105(1)$ at the three temperatures, respectively. Upon cooling, the maximum moves toward smaller $\delta$ and becomes more pronounced. The shift of the peak mainly occurs from $T/t=0.6$ to $0.5$, whereas from $T/t=0.5$ to $0.4$ the peak position remains almost unchanged and the maximum sharpens considerably. Combined with the half-filled values $\boldsymbol{s}(0)=0.4807(4)$, $0.5790(2)$, and $0.6364(1)$ at $T/t=0.4$, $0.5$, and $0.6$, respectively, these results show that the entropy at the maximum also decreases upon cooling, only more slowly than at half filling. Although the entropy difference near half filling is not yet fully converged with system size, the peak position is verified to show negligible finite-size effects, with $\delta_p=0.094(2)$ for $L=8$ at $T/t=0.4$ (see Appendix~\ref{sec:FiniteSize3D}). Similarly, the $L=6$ results of $n(T)$ in Fig.~\ref{fig:Fig04Entropy3D}(b) show that $n$ decreases with increasing $T/t$ at $\mu/t=0.8$ and $1.2$, while it increases at $\mu/t=2.0$. The $\mu/t=1.6$ results, lying between these two groups, remain nearly temperature independent, matching $n_p=0.907(1)$ from the $T/t=0.4$ entropy maximum [horizontal band in Fig.~\ref{fig:Fig04Entropy3D}(b)], in accordance with Eq.~(\ref{eq:PeakRespSign}). In Fig.~\ref{fig:Fig04Entropy3D}(c), the spectra $A_{\mathrm{loc}}(\omega)$ for $L=8$ at $T/t=0.4$ follow the same evolution as in 2D. As shown in the inset, the low-frequency peak shifts from negative to positive frequencies as $n$ decreases from $0.970$ to $0.816$, and it becomes approximately symmetric about $\omega=0$ at $n=0.906$ ($\mu/t=1.6$), close to $n_p$. Hence, the correspondence among the entropy maximum, sign change of $(\partial n/\partial T)_{U,\mu}$, and emergent local particle-hole symmetry found in 2D also holds in 3D at $U/t=8$.

\subsection{Low-temperature entropy}
\label{sec:LowTEntropy}

In this subsection, we employ CPQMC to compute the thermal entropy of the 2D Hubbard model at $U/t=6$ at temperatures below those accessible to DQMC. We first benchmark the CPQMC results against DQMC at $T/t=0.3$, and then combine the results from the two methods to construct the entropy landscape of the model in the $\delta$-$T$ plane.

\begin{figure}[t]
\centering
\includegraphics[width=0.927\linewidth]{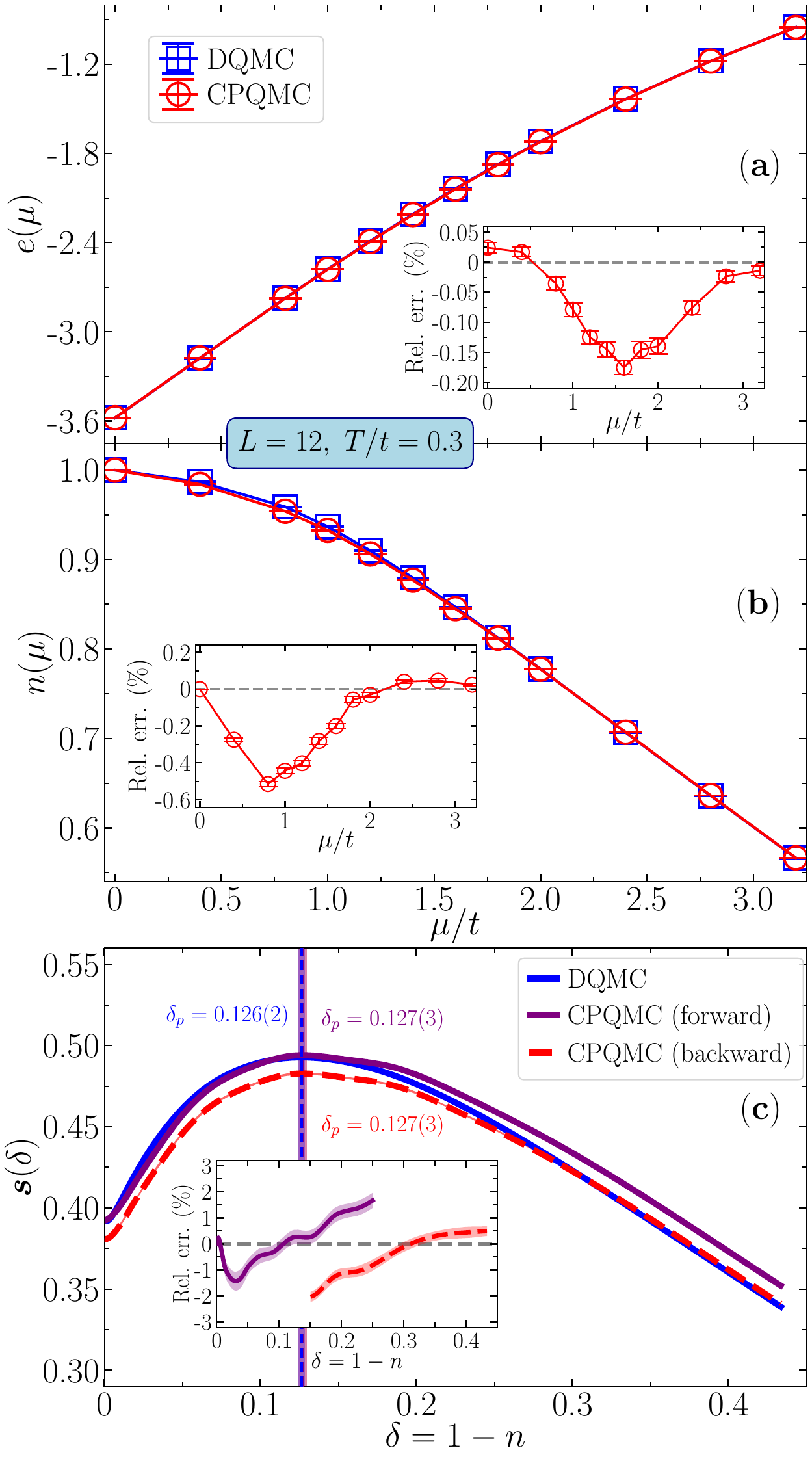}
\caption{
Benchmark between CPQMC and DQMC results for the 2D doped Hubbard model at $U/t=6$ and $T/t=0.3$, with $L=12$ under PBC for CPQMC and TABC for DQMC. Panels (a) and (b) plot the energy density $e(\mu)$ and fermion filling $n(\mu)$ as functions of $\mu$, respectively, and they share the same legends. The insets illustrate the relative errors of the CPQMC results compared to DQMC. Panel (c) shows the entropy density $\boldsymbol{s}$ as a function of $\delta=1-n$, computed via Eq.~(\ref{eq:EntropyMu}). The CPQMC results labeled ``forward'' (purple solid line) and ``backward'' (red dashed line) are obtained by integrating from $\mu_0=0$ (and $\delta=0$) toward larger doping and from $\mu/t=3.2$ (and $\delta\simeq0.43$) toward half filling, respectively. The blue solid line plots the DQMC result. The error bars are indicated by the line widths. The vertical dashed lines mark the fitted peak positions, with their uncertainties indicated by the shading bands. The inset in (c) plots the relative errors of the two sets of CPQMC results compared to DQMC.
}
\label{fig:Fig05Benchmark2D}
\end{figure}

In Figs.~\ref{fig:Fig05Benchmark2D}(a) and~\ref{fig:Fig05Benchmark2D}(b), we present the energy density $e/t$ and the fermion filling $n$ as functions of $\mu/t$ from CPQMC and DQMC at $T/t=0.3$ for $L=12$, with the relative errors of the CPQMC results compared to DQMC shown in the insets. The CPQMC results closely follow the DQMC ones, with the maximum relative deviations below $0.2\%$ for $e/t$ and $\sim$$0.5\%$ for $n$. The largest deviation in $e/t$ appears close to the entropy peak doping, whereas that in $n$ appears at smaller $\mu/t$. More specifically, the $n(\mu)$ curve can be roughly divided into three segments: it first stays nearly flat close to half filling, then bends over $0.4\lesssim\mu/t\lesssim1.2$, where the deviation in $n$ is relatively large, and eventually becomes almost linear at larger $\mu/t$. In the last segment, the system at large doping behaves as a Fermi liquid, which is already well captured by the RHF trial Hamiltonian, so that the CPQMC and DQMC results agree very well.

\begin{figure}[t]
\centering
\includegraphics[width=0.98\linewidth]{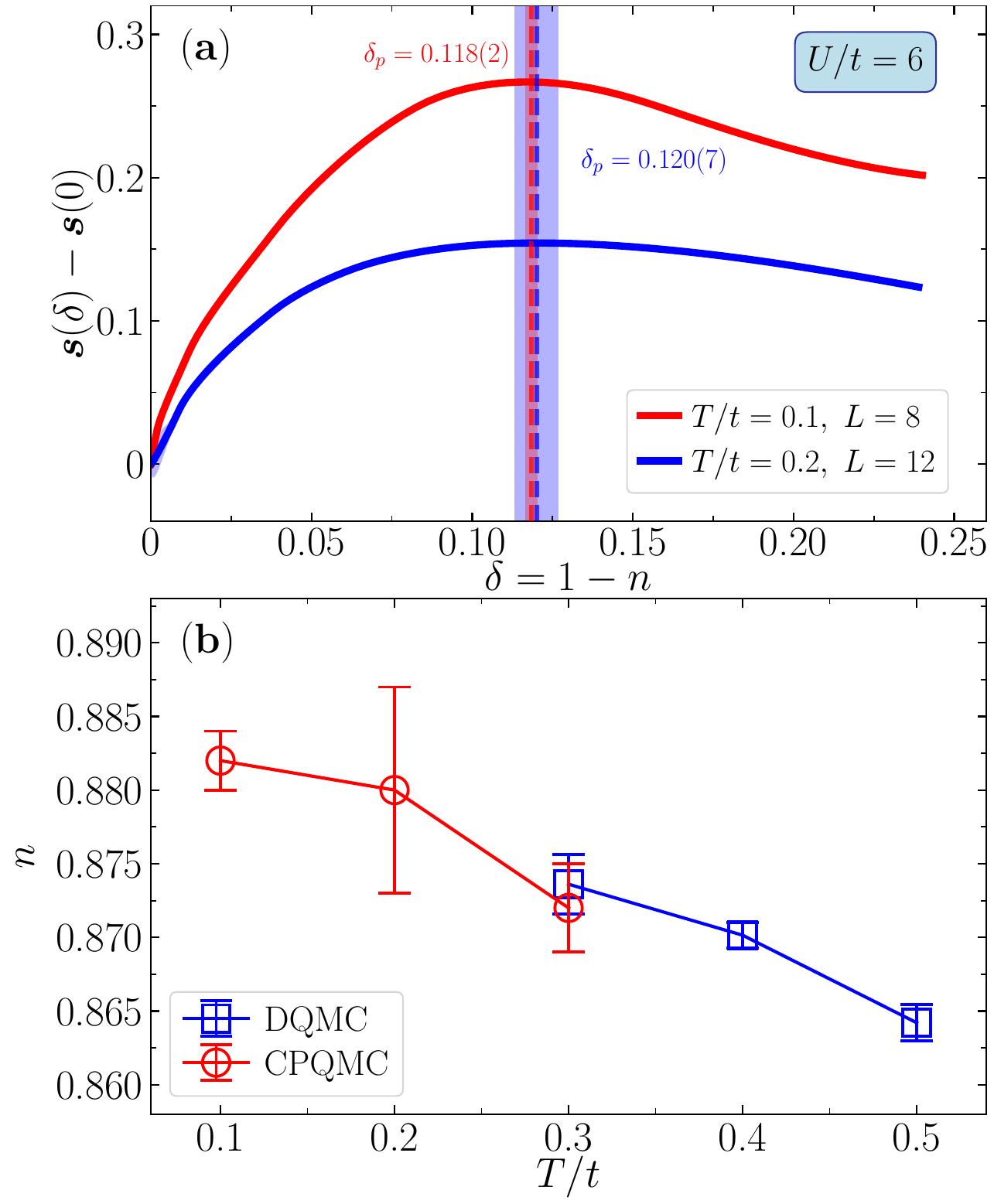}
\caption{
Temperature dependence of the entropy maximum for the 2D doped Hubbard model at $U/t=6$. Panel (a) plots CPQMC results of the entropy difference $\boldsymbol{s}(\delta)-\boldsymbol{s}(0)$ as a function of $\delta=1-n$ at $T/t=0.1$ and $0.2$, with $L=8$ and $12$, respectively. The error bars are indicated by the line widths. The dashed vertical lines and shading bands in the corresponding colors mark the fitted peak positions and their error bars, yielding $\delta_p=0.118(2)$ and $0.120(7)$, respectively. Panel (b) shows the combined results of the entropy-peak filling $n_p$ versus $T/t$ from CPQMC and DQMC. The two methods agree within the error bars at $T/t=0.3$. 
}
\label{fig:Fig06CPQMCentropy}
\end{figure}

\begin{figure}[t]
\centering
\includegraphics[width=1.00\linewidth]{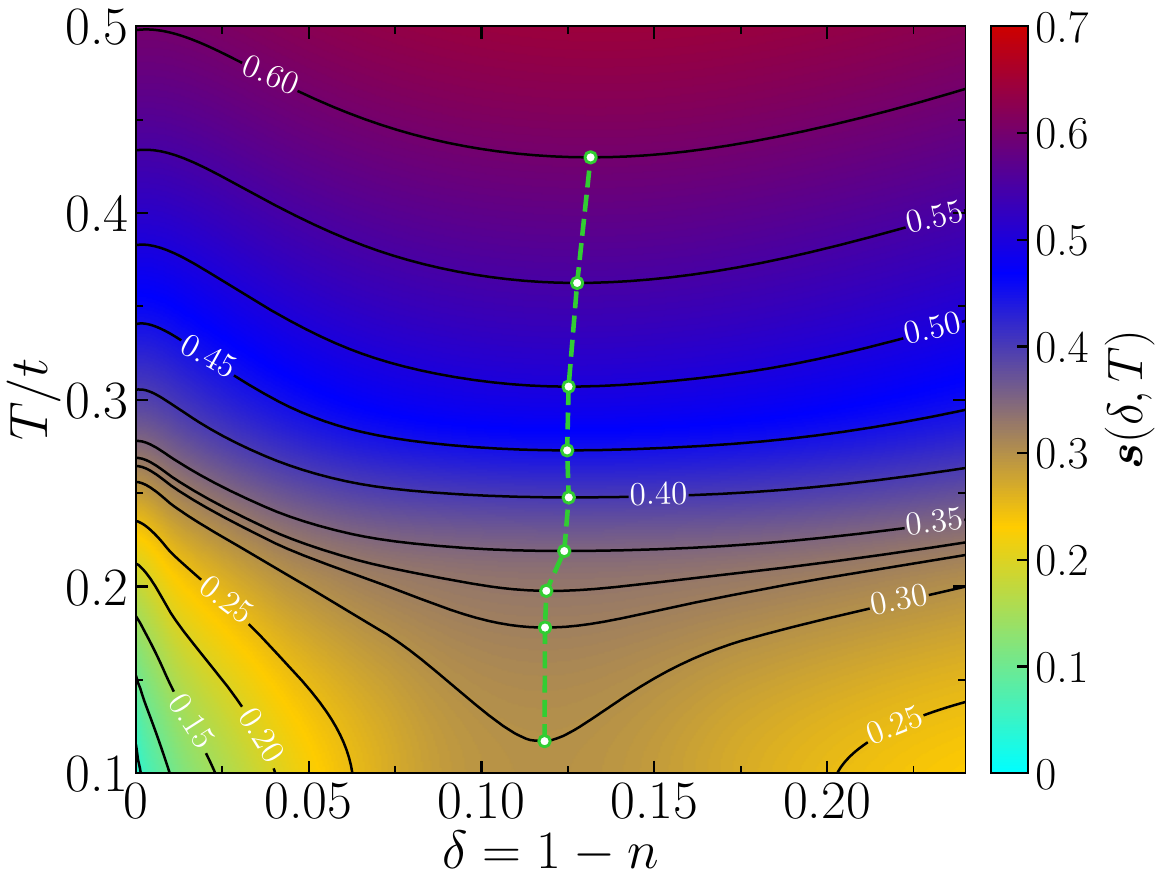}
\caption{
Entropy landscape $\boldsymbol{s}(\delta,T)$ of the 2D Hubbard model at $U/t=6$ on the $\delta$-$T$ plane, obtained by interpolating the entropy curves $\boldsymbol{s}(\delta)$ within $0.1\le T/t\le0.5$. The curves at $T/t=0.1$ and $0.2$ are from CPQMC, and those at higher temperatures are from DQMC. The $T/t=0.1$ curve away from half filling is from $L=8$, and all the other results are from $L=12$, with PBC for CPQMC and TABC for DQMC. Black solid lines are the isentropic curves spaced by $0.05$ with the $\boldsymbol{s}$ values marked on the lines, together with two additional unlabeled ones at $\boldsymbol{s}=0.32$ and $0.33$. Green circles, connected by the green dashed line, mark the local minimum on each isentropic curve (also the peak positions of the entropy $\boldsymbol{s}(\delta)$).
}
\label{fig:Fig07EntropyMap}
\end{figure}

In Fig.~\ref{fig:Fig05Benchmark2D}(c), we present the entropy $\boldsymbol{s}$ as a function of $\delta$ from DQMC and CPQMC at the same $T/t$ and $L$. The CPQMC entropy is obtained by integrating Eq.~(\ref{eq:EntropyMu}) in two directions, i.e., forward from half filling $\mu_0=0$ (with $\delta=0$) toward larger doping and backward from $\mu_0/t=3.2$ (with $\delta\simeq0.43$) toward half filling. For the latter, the reference entropy $\boldsymbol{s}(\mu_0)$ is directly obtained from the temperature derivative of the grand potential, $\boldsymbol{s}=-(\partial\Omega/\partial T)_{U,\mu}$, computed by CPQMC~\cite{LuToBePublished}. Differentiating Eq.~(\ref{eq:EntropyMu}) at fixed $T$ and $U$ gives
\begin{equation}\begin{aligned}
\label{eq:PeakEnergySlope}
T\Big(\frac{\partial\boldsymbol{s}}{\partial\mu}\Big)_{U,T}
=\Big(\frac{\partial e}{\partial\mu}\Big)_{U,T}-n.
\end{aligned}\end{equation}
Hence, the peak position of $\boldsymbol{s}$, determined by the condition $(\partial e/\partial\mu)_{U,T}=n$, depends only on the accuracy of $e/t$ and $n$ at the peak, whereas the value of $\boldsymbol{s}$ at the peak depends on the errors accumulated along the integration path. Both CPQMC curves reproduce the peak at $\delta_p=0.127(3)$, in agreement with the DQMC value $\delta_p=0.126(2)$. Since CPQMC underestimates $e/t$ and $n$ over most of the path, the errors accumulated in Eq.~(\ref{eq:EntropyMu}) lead to an overestimated entropy in the forward integration and an underestimated one in the backward integration, as shown in the inset of Fig.~\ref{fig:Fig05Benchmark2D}(c). The true entropy around the peak thus lies between the two CPQMC results, as confirmed by our DQMC result.

In Fig.~\ref{fig:Fig06CPQMCentropy}(a), we plot the entropy difference $\boldsymbol{s}(\delta)-\boldsymbol{s}(0)$ versus $\delta$ at $T/t=0.1$ and $0.2$, obtained from CPQMC with $L=8$ and $12$, respectively. A well-resolved maximum persists at both temperatures, with $\delta_p=0.118(2)$ at $T/t=0.1$ and $0.120(7)$ at $T/t=0.2$. These two peak positions agree within the uncertainties, while the central values suggest a slight shift toward higher filling upon cooling, consistent with the motion of the temperature minima of the isentropic curves in Fig.~\ref{fig:Fig07EntropyMap}.

In Fig.~\ref{fig:Fig06CPQMCentropy}(b), we collect $n_p$ versus $T/t$ from CPQMC for $0.1\le T/t\le0.3$ and from DQMC for $0.3\le T/t\le0.5$, both with $L=12$ at $T/t=0.3$. Over $0.1\le T/t\le0.5$, $n_p$ only increases slightly upon cooling. At $T/t=0.3$, the CPQMC and DQMC values of $n_p$ agree within the uncertainties, indicating that the combined effect of the constrained-path bias and the different boundary conditions (PBC versus TABC) on $n_p$ is small for $L=12$ at the intermediate interaction $U/t=6$. These combined results suggest that the entropy maximum almost converges at $n\sim 0.880$ upon cooling, which can be taken as a reasonable estimate for the location of the doping-induced QCP for $U/t=6$.

By combining the entropy data at high and low temperatures, we construct the entropy landscape on the $\delta$-$T$ plane. In Fig.~\ref{fig:Fig07EntropyMap}, we show $\boldsymbol{s}(\delta,T)$ with $T\ge0.1$ for $U/t=6$, interpolated via the $\boldsymbol{s}(\delta)$ results from CPQMC at $T/t=0.1$ and $0.2$ and from DQMC at higher temperatures up to $T/t=0.5$, together with the isentropic curves and the temperature minimum on each of them (green circles). Along an isentropic curve $T(\delta)$ with fixed $\boldsymbol{s}$, we have
\begin{equation}\begin{aligned}
\label{eq:IsentSlope}
\Big(\frac{\partial T}{\partial\delta}\Big)_{U,\boldsymbol{s}}
=-\frac{(\partial\boldsymbol{s}/\partial\delta)_{U,T}}{(\partial\boldsymbol{s}/\partial T)_{U,\delta}}.
\end{aligned}\end{equation}
Since the entropy always decreases monotonically upon cooling, i.e., $(\partial\boldsymbol{s}/\partial T)_{U,\delta}>0$, the sign of the isentropic slope is opposite to that of $(\partial\boldsymbol{s}/\partial\delta)_{U,T}$. The entropy at fixed $T$ increases with $\delta$ for $\delta<\delta_p$ and decreases for $\delta>\delta_p$, so that the temperature along an isentrope decreases for $\delta<\delta_p$, increases for $\delta>\delta_p$, and reaches its minimum at $\delta_p$, where $(\partial\boldsymbol{s}/\partial\delta)_{U,T}=0$. Correspondingly, the contour minima in Fig.~\ref{fig:Fig07EntropyMap} lie within a narrow doping interval $\delta\simeq0.12$--$0.13$ ($n\simeq0.88$) over $0.12\lesssim T/t\lesssim0.43$. This behavior traces the locus of entropy accumulation expected near a doping-induced QCP at $U/t=6$. Quantitatively, in the present interpolated map, the isentrope at $\boldsymbol{s}=0.33$ reaches its minimum temperature $T/t\simeq0.20$ at $\delta\simeq0.12$, while that at $\boldsymbol{s}=0.30$ reaches $T/t\simeq0.12$. The entropy map thus also provides the entropy density required to reach a target temperature by adiabatically tuning the doping toward $\delta_p$. Therefore, this map clearly reveals an intrinsic doping-induced adiabatic cooling in the system, which resembles the interaction-induced adiabatic cooling in the half-filled Hubbard model~\cite{Song2025CPL,Lu2026}.

\subsection{Doping evolution of local thermodynamic and spin observables}
\label{sec:LocalObs}

In this subsection, we examine the doping evolution of thermodynamics, including the energy density and double occupancy, and the short-range spin correlations, in both 2D and 3D doped Hubbard models at low temperatures, and check whether they carry any signature of the entropy maximum.

\begin{figure}[t]
\centering
\includegraphics[width=1.00\linewidth]{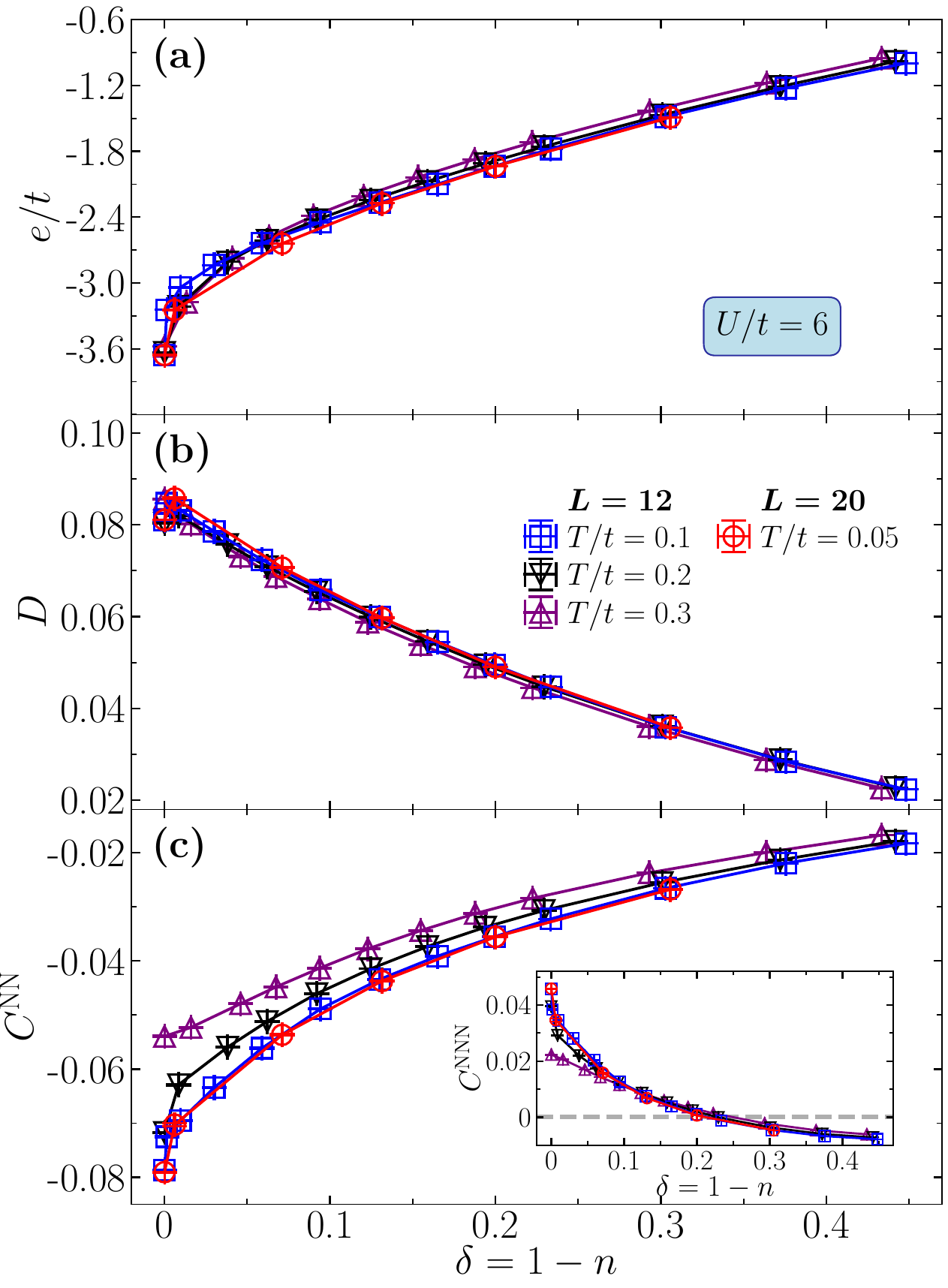}
\caption{
Low-temperature thermodynamics and spin-spin correlations of the 2D doped Hubbard model at $U/t=6$. Panels (a), (b), and (c) plot the energy density $e/t$, double occupancy $D$, and NN spin-spin correlation $C^{\mathrm{NN}}$, as functions of $\delta=1-n$ at $T/t=0.05$, $0.1$, $0.2$, and $0.3$. The inset in (c) plots the NNN spin-spin correlation $C^{\mathrm{NNN}}$. All panels share the same legends. Results at $T/t=0.3$ are from DQMC with $L=12$ under TABC. For the remaining temperatures, the doped results with $\delta>0$ are from CPQMC under PBC, with $L=20$ used for $T/t=0.05$ and $L=12$ for $T/t=0.1,0.2$, while the half-filled results at $\delta=0$ are from DQMC. The error bars include the uncertainties of both $\delta$ and the plotted observable.
}
\label{fig:Fig08Local2D}
\end{figure}

In Fig.~\ref{fig:Fig08Local2D}, we present results of $e/t$, $D$, and the nearest-neighbor spin correlation $C^{\mathrm{NN}}$ [see Eq.~(\ref{eq:SpinCorr})] as functions of $\delta$ for the 2D model at $U/t=6$ in panels (a)--(c), respectively, with the next-nearest-neighbor correlation $C^{\mathrm{NNN}}$ shown in the inset of panel (c). The doped results at $T/t=0.05$, $0.1$, and $0.2$ are obtained from CPQMC, with $L=20$ at $T/t=0.05$ and $L=12$ at the other two temperatures, whereas the half-filled results at all temperatures and the doped results at $T/t=0.3$ are obtained from DQMC with $L=12$. As shown in Fig.~\ref{fig:Fig08Local2D}(a), $e/t$ increases monotonically with $\delta$ and depends only weakly on temperature. This monotonic increase can be understood from Eq.~(\ref{eq:PeakEnergySlope}), which gives $(\partial e/\partial\mu)_{U,T}=n+T(\partial\boldsymbol{s}/\partial\mu)_{U,T}$. The term $T(\partial\boldsymbol{s}/\partial\mu)_{U,T}$ vanishes at the entropy maximum and remains much smaller than $n$ away from it, so that $(\partial e/\partial\mu)_{U,T}\simeq n>0$. Combined with $(\partial\delta/\partial\mu)_{U,T}=\kappa>0$, this yields $(\partial e/\partial\delta)_{U,T}=(\partial e/\partial\mu)_{U,T}/\kappa>0$. Moreover, the rapid rise of $e/t$ near half filling reflects the small $\kappa$ in this region, where $n(\mu)$ is nearly flat [see Fig.~\ref{fig:Fig05Benchmark2D}(b)].

\begin{figure}[t]
\centering
\includegraphics[width=1.00\linewidth]{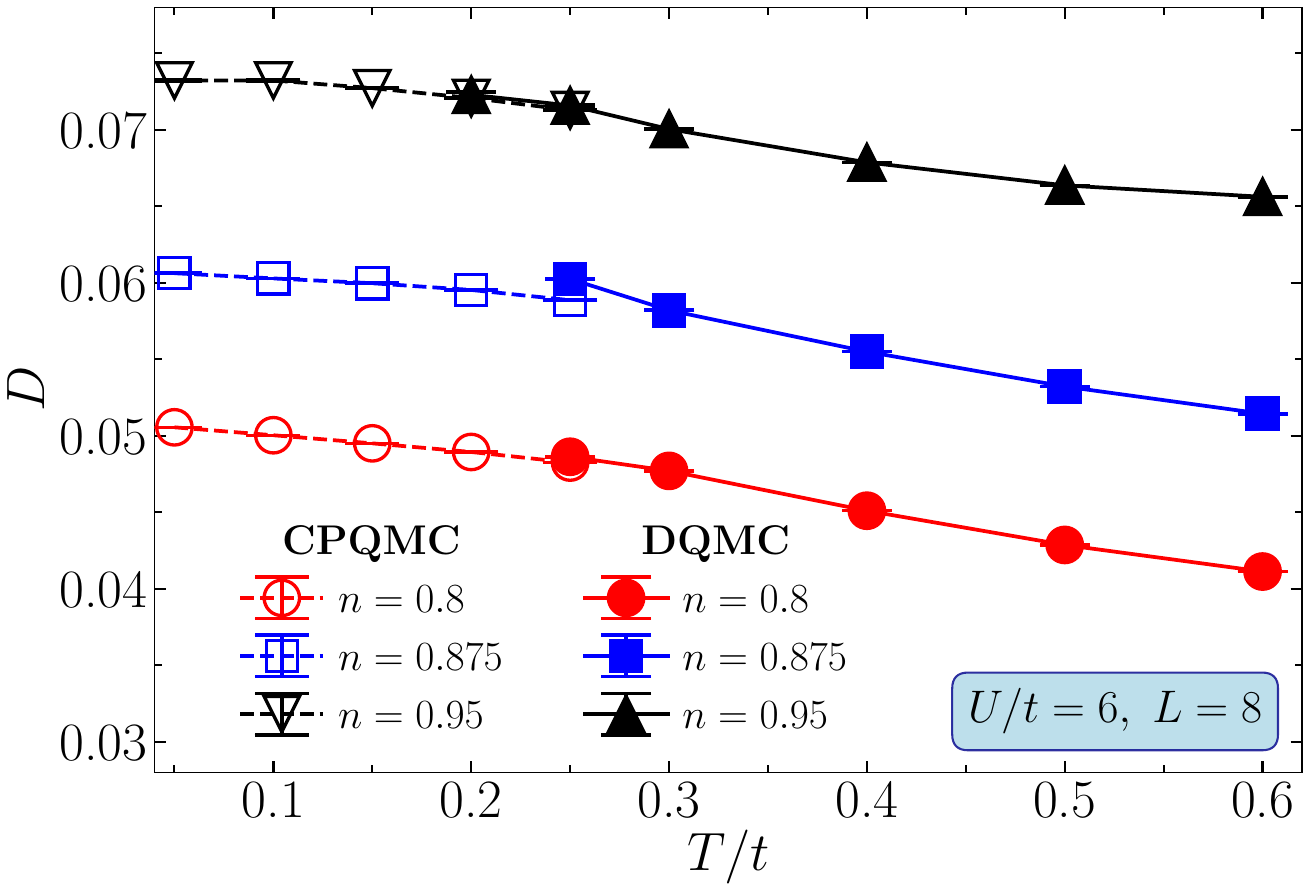}
\caption{
Combined results of double occupancy $D$ as a function of $T/t$ at fixed fermion fillings $n=0.8$, $0.875$, and $0.95$ for the 2D Hubbard model at $U/t=6$. Filled symbols connected by solid lines are DQMC results for $T/t\ge0.25$ (and also $T/t=0.2$ at $n=0.95$), while open symbols connected by dashed lines show the CPQMC results for $T/t\le0.25$. These results are from $L=8$ system under PBC for both methods.
}
\label{fig:Fig09DouOcc2D}
\end{figure}

As shown in Fig.~\ref{fig:Fig08Local2D}(b), $D$ decreases with $\delta$, and the curves at different temperatures nearly coincide. Since $D$ measures the probability that a site is doubly occupied, this decrease mainly follows the reduction of the fermion filling and is further enhanced by electronic correlations. At a fixed $\delta$, $D$ slightly increases upon cooling. On the larger-doping side of the entropy maximum, which corresponds to the Fermi-liquid regime (see Sec.~\ref{sec:EntropyMax}), this increase is consistent with the enhancement of $D$ by the growing Fermi-liquid coherence upon cooling, as found in the Fermi-liquid regime of the half-filled model~\cite{Lu2026}. The weak nonmonotonicity close to half filling at $T/t\le0.2$ appears only between the half-filled DQMC point and the doped CPQMC points, and can thus be attributed to the different methods and boundary conditions. This interpretation is supported by the $T/t=0.3$ results obtained entirely from DQMC, in which $D$ decreases monotonically with $\delta$. We have also examined the finite-size effects at $T/t=0.05$ by comparing the CPQMC results for $L=12$ and $20$ (see Appendix~\ref{sec:FiniteSizeT005}). The relative differences reach $\sim$$0.2\%$ in $e$, $\sim$$2\%$ in $n$, and $\sim$$4\%$ in $D$, with the largest ones in $n$ and $D$ occurring on the low-doping side of the entropy maximum.

As shown in Fig.~\ref{fig:Fig08Local2D}(c), the AFM spin correlations near half filling, characterized by the negative $C^{\mathrm{NN}}$ and the positive $C^{\mathrm{NNN}}$ in the inset, weaken with increasing doping, since the doped holes reduce the density of local moments and their motion disrupts the AFM spin alignment of neighboring spins. At fixed doping, both correlations strengthen upon cooling, as the thermal fluctuations are suppressed relative to the spin exchange $J=4t^2/U$. This temperature dependence becomes weaker at larger doping, where the correlations are mainly limited by the hole motion and thermal fluctuations play a minor role. Very close to half filling, $|C^{\mathrm{NN}}|$ and $C^{\mathrm{NNN}}$ increase sharply upon cooling from $T/t=0.3$ to $0.2$ and then nearly saturate at lower temperatures. This sharp growth takes place across the crossover temperature $T_{\mathrm{D}}/t=0.215(4)$ of the half-filled model at $U/t=6$, which is identified from the minimum of $D(T)$. Below $T_{\mathrm{D}}$, the low-temperature physics is dominated by the spin superexchange~\cite{Mingzhong2026}. Accordingly, the half-filled $D$ in Fig.~\ref{fig:Fig08Local2D}(b) shows its minimum at $T/t\simeq0.2$. At half filling, this sharp growth is accompanied by the rapid entropy reduction, consistent with the quenching of the spin entropy discussed in Sec.~\ref{sec:EntropyMax}. A small hole doping rapidly suppresses it. At larger doping, $C^{\mathrm{NNN}}$ changes sign at $\delta=0.2\sim0.25$, with the zero crossing shifting slightly toward smaller doping upon cooling, whereas $C^{\mathrm{NN}}$ approaches zero without changing sign. In the noninteracting limit, all intersite spin correlations are nonpositive due to Pauli exclusion. The sign change of $C^{\mathrm{NNN}}$ from positive to negative thus indicates a crossover of the AFM spin correlation to a short-range feature, which conforms with the Fermi-liquid regime on the larger-doping side of the entropy maximum.

\begin{figure}[t]
\centering
\includegraphics[width=1.00\linewidth]{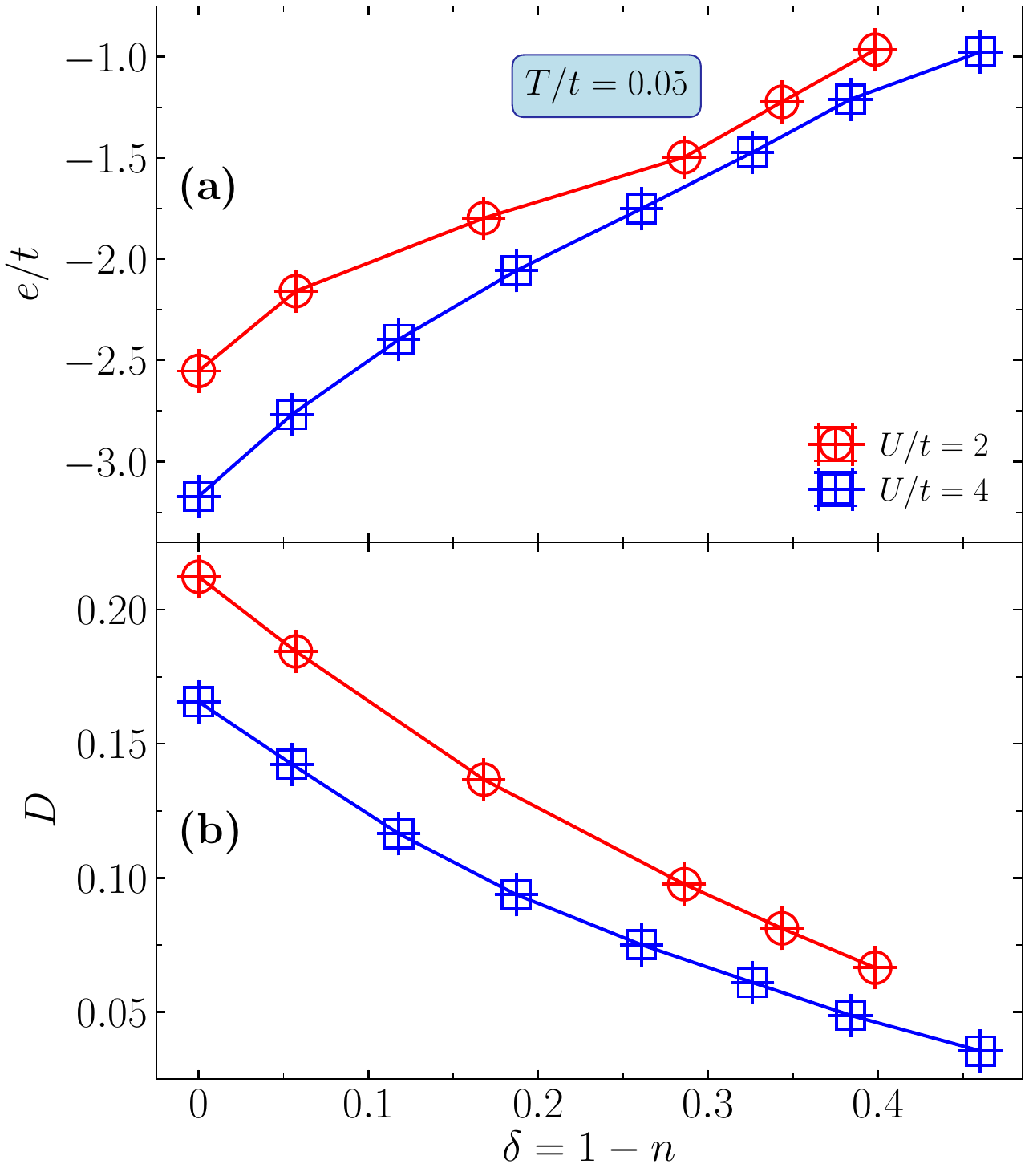}
\caption{
Thermodynamics of the 3D doped Hubbard model with $U/t=2$ and $4$ at $T/t=0.05$. Panels (a) and (b) plot the energy density $e/t$ and double occupancy $D$ as functions of doping $\delta=1-n$. These results are from CPQMC with $L=10$ under PBC. The error bars include the uncertainties of both $\delta$ and the plotted observable.
}
\label{fig:Fig10Local3D}
\end{figure}

To further examine the temperature dependence of $D$ at fixed filling, we plot $D$ versus $T/t$ at $n=0.8$, $0.875$, and $0.95$ for the 2D model at $U/t=6$ in Fig.~\ref{fig:Fig09DouOcc2D}. These results are from $L=8$ under PBC, obtained from DQMC for $T/t\ge0.25$ and from CPQMC for $T/t\le0.25$. At all three fillings, $D$ increases upon cooling, and at fixed temperature it increases as $n$ approaches half filling. The two methods can be directly compared at $T/t=0.25$, where the CPQMC results are slightly lower than the DQMC ones, reflecting the constrained-path bias of CPQMC. The difference between the two methods is the largest at $n=0.875$, close to the entropy-peak filling $n_p=0.874(2)$, and smaller at $n=0.8$ and $0.95$. Since the constrained-path approximation introduces a larger bias where the sign problem is more severe, the filling dependence of this difference follows that of the sign problem, which is most severe near $n_p$~\cite{Iglovikov2015,Song2026,Mondaini2022} (see Sec.~\ref{sec:Method}).

\begin{figure}[tbp]
\centering
\includegraphics[width=1.00\linewidth]{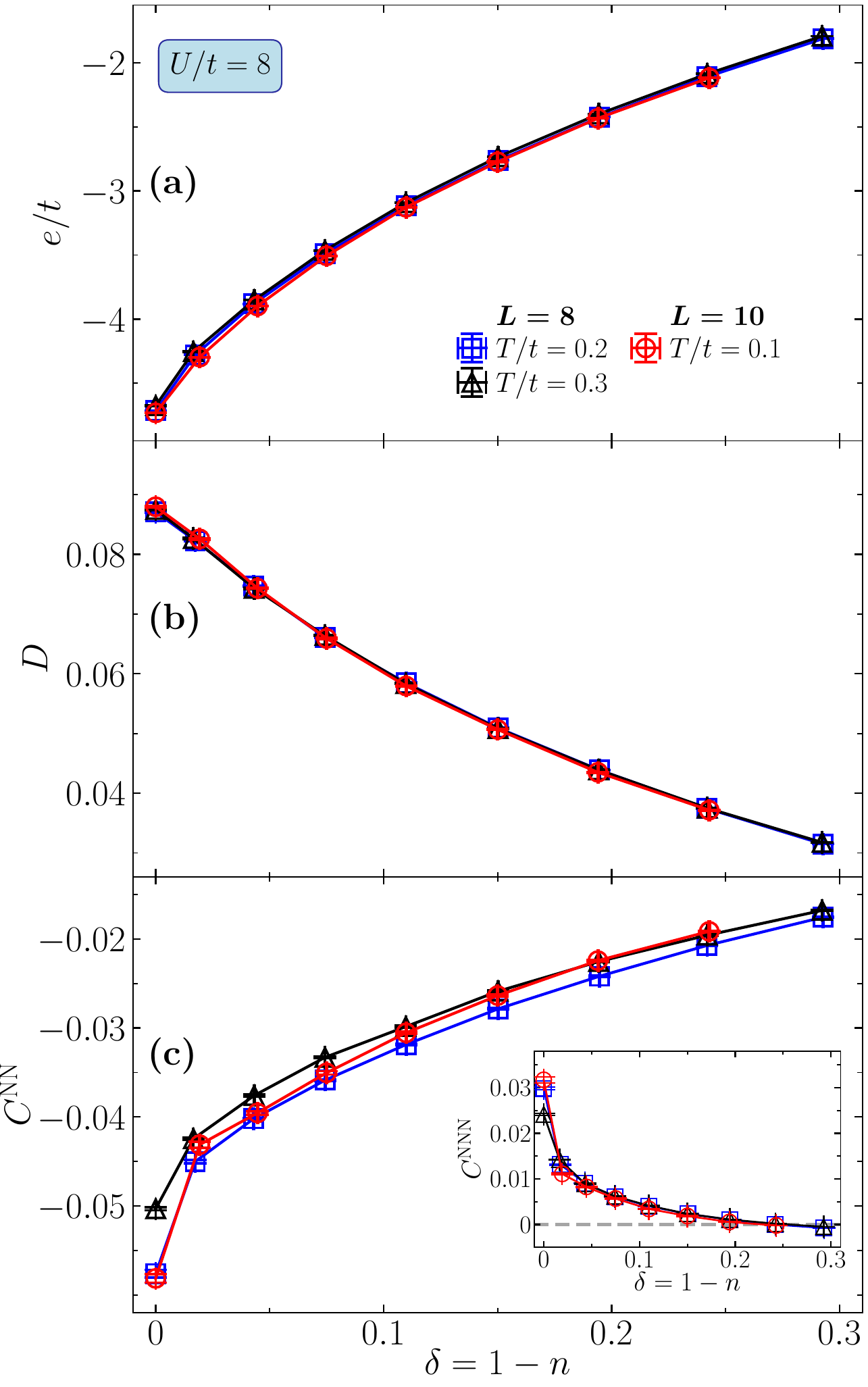}
\caption{
Low-temperature thermodynamics and spin-spin correlations of the 3D doped Hubbard model at $U/t=8$. Panels (a), (b), and (c) plot the energy density $e/t$, double occupancy $D$, and NN spin-spin correlation $C^{\mathrm{NN}}$, as functions of doping $\delta=1-n$ at $T/t=0.1$, $0.2$, and $0.3$. The inset in (c) plots the NNN spin-spin correlation $C^{\mathrm{NNN}}$. All panels share the same legends. These results are from CPQMC under PBC, with $L=10$ used for $T/t=0.1$ and $L=8$ for $T/t=0.2$ and $0.3$. The error bars include the uncertainties of both $\delta$ and the plotted observable.
}
\label{fig:Fig11Local3DU8}
\end{figure}

The increase of $D$ upon cooling can be understood from both formal and physical aspects. Formally, since the Helmholtz free-energy density $f$ satisfies $(\partial f/\partial U)_{T,n}=h_I=D-n/2$, the corresponding Maxwell relation gives
\begin{equation}\begin{aligned}
\label{eq:EntropyDouOcc}
\Big(\frac{\partial\boldsymbol{s}}{\partial U}\Big)_{T,n}
=-\Big(\frac{\partial D}{\partial T}\Big)_{U,n}.
\end{aligned}\end{equation}
Hence, the increase of $D$ upon cooling in Fig.~\ref{fig:Fig09DouOcc2D}, i.e., $(\partial D/\partial T)_{U,n}<0$, corresponds to $(\partial\boldsymbol{s}/\partial U)_{T,n}>0$. As $D$ is linked to the $U$ derivative of the entropy, its temperature dependence carries no direct information on $(\partial\boldsymbol{s}/\partial n)_{U,T}$ and does not reveal the entropy maximum, where $(\partial\boldsymbol{s}/\partial n)_{U,T}=0$. Physically, the enhancement of $D$ upon cooling involves the two mechanisms identified for the half-filled model~\cite{Lu2026}. Close to half filling, as at $n=0.95$, it can be attributed to the virtual charge fluctuations associated with the spin superexchange physics, which become more effective upon cooling as the AFM spin correlations strengthen [see $C^{\mathrm{NN}}$ in Fig.~\ref{fig:Fig08Local2D}(c)]. On the larger-doping side of the entropy maximum, as at $n=0.8$, it instead reflects the growing Fermi-liquid coherence upon cooling, as discussed for Fig.~\ref{fig:Fig08Local2D}(b).

For the 3D model, we first present in Fig.~\ref{fig:Fig10Local3D} the results of $e/t$ and $D$ as functions of $\delta$ for $U/t=2$ and $4$ at $T/t=0.05$ in panels (a) and (b), respectively, obtained from CPQMC with $L=10$. For both interaction strengths, $e/t$ increases and $D$ decreases monotonically with doping, with $D$ further suppressed at $U/t=4$, and neither shows any visible anomaly.

In Fig.~\ref{fig:Fig11Local3DU8}, we further present $e/t$, $D$, and $C^{\mathrm{NN}}$ as functions of $\delta$ for the 3D model at $U/t=8$ in panels (a)--(c), respectively, with $C^{\mathrm{NNN}}$ shown in the inset of panel (c). These CPQMC results are obtained at $T/t=0.2$ and $0.3$ with $L=8$ and at $T/t=0.1$ with $L=10$. These temperatures lie below those of the DQMC entropy results ($T/t\ge0.4$) in Sec.~\ref{sec:EntropyMax}, and also below the N\'eel temperature $T_{\mathrm{N}}/t=0.334(2)$ of the half-filled model at $U/t=8$~\cite{Song2025B}. Accordingly, the system at half filling resides in the N\'{e}el-ordered phase. Similar to the 2D case, $e/t$ increases and $D$ decreases smoothly with doping. At fixed doping, $D$ is nearly independent of temperature over $0.1\le T/t\le0.3$. Upon cooling from $T/t=0.3$ to $0.2$ at the same size $L=8$, $|C^{\mathrm{NN}}|$ increases at all fillings, most prominently at half filling. There, $|C^{\mathrm{NN}}|$ and $C^{\mathrm{NNN}}$ increase sharply and then nearly saturate at $T/t=0.1$, reflecting the development of the N\'{e}el AFM order below $T_{\mathrm{N}}$. A small hole doping $\delta\simeq0.02$ already strongly suppresses both correlations, particularly $C^{\mathrm{NNN}}$, and greatly weakens their temperature dependence. Away from half filling, the $T/t=0.1$ results for $L=10$ lie between or close to those at $T/t=0.2$ and $0.3$ for $L=8$, which may be partly attributed to finite-size effects. With further doping, $C^{\mathrm{NN}}$ weakens gradually, while $C^{\mathrm{NNN}}$ approaches zero at $\delta=0.2\sim 0.25$, as in 2D.

At higher temperatures, the DQMC results for $L=8$ at fixed $n=0.8$, $0.9$, and $0.95$ for the 3D model at $U/t=8$ show that $D$ increases upon cooling below $T/t\simeq0.8$--$1.0$ (see Appendix~\ref{sec:DoubleOccupancy3D}), similar to the 2D results in Fig.~\ref{fig:Fig09DouOcc2D}. This enhancement of $D$ upon cooling can be attributed to the virtual charge fluctuations associated with the spin superexchange, as in the half-filled 3D model at strong interactions~\cite{Song2025B}, and it levels off at lower temperatures, as shown by the nearly temperature-independent $D$ in Fig.~\ref{fig:Fig11Local3DU8}(b). Moreover, the benchmark of the 3D CPQMC results against DQMC at $U/t=8$, $L=6$, and $T/t=0.4$ (see Appendix~\ref{sec:MethodComparison3D}) shows relative deviations of $\sim$$1\%$ in $e/t$ and $n$. 

Taken together, in both 2D and 3D, the short-range AFM spin correlations are the strongest near half filling and weaken with doping, and all the thermodynamic observables and spin correlations evolve smoothly across the entropy maximum without any visible signature of it. 

\section{Summary and discussion}
\label{sec:Summary}

In summary, we have investigated the thermal entropy of the doped Hubbard model on the 2D square and 3D simple cubic lattices, using the numerically exact DQMC method complemented by CPQMC at lower temperatures. With doping, the entropy exhibits a maximum at finite doping over $3\le U/t\le12$ in 2D, which is expected to be a generic feature of the model at intermediate to strong interactions. Through the Maxwell relation, this entropy maximum separates two regimes in which the filling at fixed $\mu$ varies oppositely with temperature, as directly confirmed by our DQMC results. Close to the entropy-peak filling $n_p$, the local single-particle spectrum develops an approximately particle-hole-symmetric low-frequency peak, signaling an emergent local particle-hole symmetry. The regimes $n_p<n<1$ and $n<n_p$ can be qualitatively associated with the stripe-ordered phase and the disordered metallic phase at the ground state, respectively, and $n_p$ is expected to evolve into the critical filling of a doping-induced QCP as $T/t$ approaches zero. The correspondence among the entropy maximum, the sign change of $(\partial n/\partial T)_{U,\mu}$, and the emergent local particle-hole symmetry also holds in the 3D model at $U/t=8$, where the accessible temperatures lie above the N\'eel transition.

In 2D, we further find a nonmonotonic dependence of $n_p$ on $U/t$, with the largest peak doping around $U/t=6$--$7$. This behavior deviates from the monotonic decrease of the critical filling with $U/t$ in previous ground-state phase diagrams obtained with approximations or pinning fields. The nonmonotonic $n_p(U)$ can be understood from the evolution of the antiferromagnetic background with $U/t$, which is strengthened by the local-moment formation at weak to intermediate interactions and weakened by the decreasing exchange coupling at strong interactions. Extending the calculations down to $T/t=0.1$, we find that the entropy maximum persists and evolves toward $n\simeq0.88$ at $U/t=6$, thereby providing a reasonable estimate for the QCP location that might be useful for investigating the quantum critical properties. The resulting isentropic landscape for $U/t=6$ further reveals an intrinsic doping-induced adiabatic cooling in the system. In addition, we have presented the low-temperature thermodynamics and spin correlations versus doping for both the 2D and 3D Hubbard models, which can serve as important benchmarks for future theoretical and experimental studies.

\begin{acknowledgments}
This work was supported by the National Natural Science Foundation of China (Grants No. 12647102, No. 12674308, and No. 12275263), the Quantum Science and Technology-National Science and Technology Major Project (Grant No. 2021ZD0301900), the Natural Science Foundation of Fujian province of China (Grant No. 2023J02032), and the Youth Innovation Team of Shaanxi Universities.
\end{acknowledgments}

\section*{Data Availability}
The data that support the findings of this article are not publicly available. The data are available from the authors upon reasonable request.

\appendix

\section{Supplementary results for the two-dimensional Hubbard model}
\label{sec:AppendixA}

\subsection{Finite-size effects at \texorpdfstring{$T/t=0.1$}{}}
\label{sec:FiniteSizeT010}

\begin{figure}[t]
\centering
\includegraphics[width=1.00\linewidth]{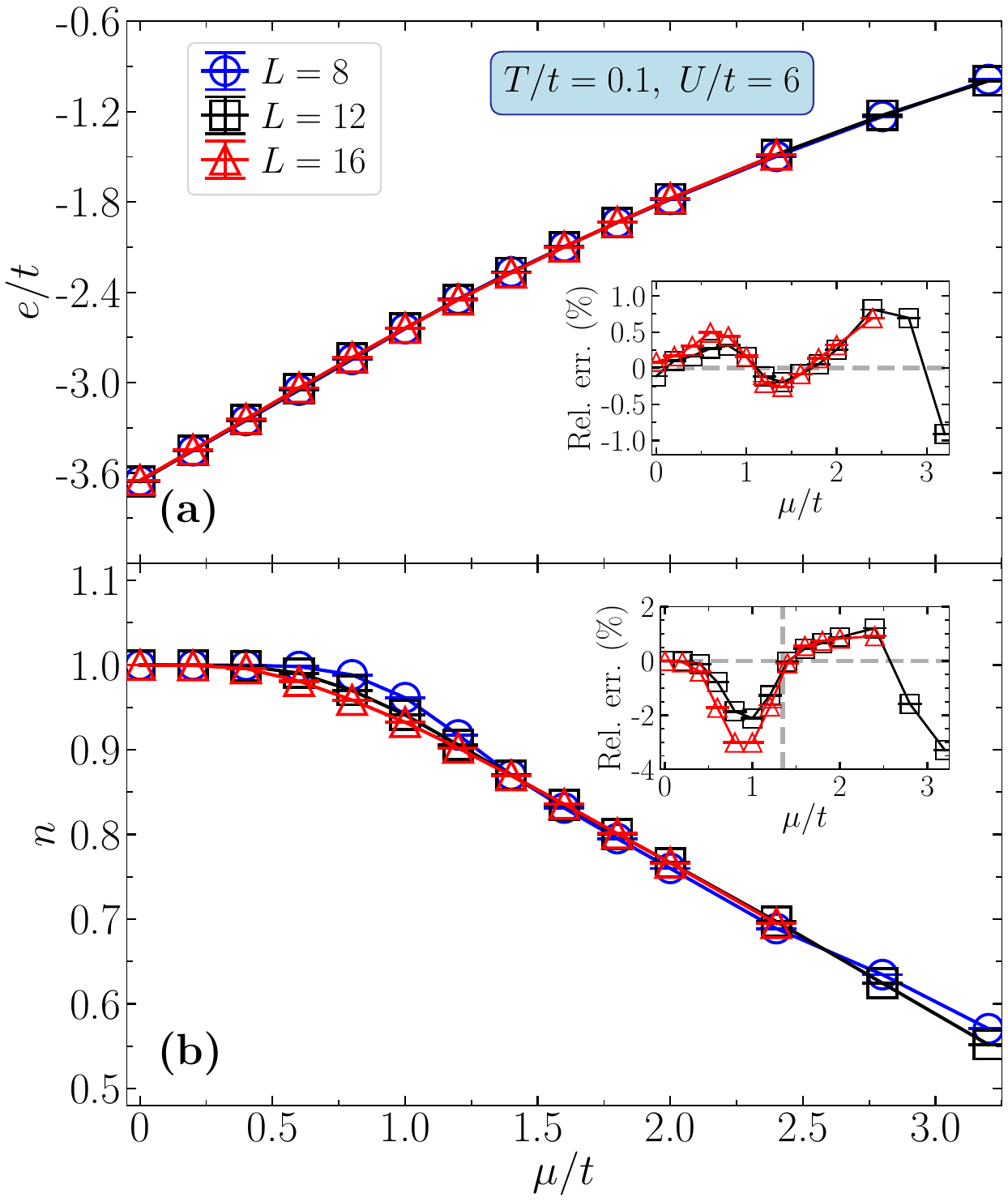}
\caption{Comparison of the $L=8$, $12$, and $16$ CPQMC results under PBC for (a) the energy density $e/t$ and (b) the fermion filling $n$ as a function of $\mu/t$, for the 2D Hubbard model at $U/t=6$ and $T/t=0.1$. The $L=16$ data extend to $\mu/t=2.4$, while the $L=8$ and $12$ data extend to $\mu/t=3.2$. The insets plot the relative deviations of the $L=12$ (black squares) and $L=16$ (red triangles) results from the $L=8$ ones, with the gray horizontal dashed lines marking zero. The vertical dashed line in the inset of (b) marks the entropy peak at $\mu_p/t=1.350(8)$.}
\label{fig:FigA1}
\end{figure}

We now assess finite-size effects in the CPQMC results for the 2D Hubbard model at $U/t=6$. In Fig.~\ref{fig:FigA1}, we compare the energy density and filling for $L=8$, $12$, and $16$ at $T/t=0.1$, with the insets showing the relative differences $100(O_L-O_8)/|O_8|$ for $O=e$ and $n$. The energy density exhibits weak size dependence over the entire chemical-potential range, with relative differences within $\sim$$1\%$. The filling instead shows a pronounced size dependence below the entropy peak. Its relative difference is negative for $0.4\lesssim\mu/t\lesssim1.3$, reaching about $-2\%$ for $L=12$ and $-3\%$ for $L=16$ around $\mu/t\simeq0.8$--$1.0$. It then changes sign and nearly vanishes in the vicinity of the entropy peak $\mu_p/t=1.350(8)$ [vertical dashed line in the inset of Fig.~\ref{fig:FigA1}(b)], and remains within $\sim$$1\%$ for $1.4\le\mu/t\le2.4$. The larger deviations of the $L=12$ results at $\mu/t\ge2.8$ lie far from the peak.

Regarding the impact on the entropy peak, its position is determined by the local condition $(\partial e/\partial\mu)_{U,T}=n$ from Eq.~(\ref{eq:PeakEnergySlope}), with $e=\langle\hat{H}\rangle/N_s$ including the chemical-potential term. The energy density is weakly size dependent throughout, and the finite-size correction to the filling nearly vanishes around $\mu_p$. This near-vanishing correction is related to the approximate low-energy particle-hole symmetry of the local spectrum near the entropy peak, as discussed in Appendix~\ref{sec:SpectralOrigin}. As a result, the peak filling $n_p$ obtained from the $L=8$ calculation in Fig.~\ref{fig:FigA1} is only weakly affected by the finite system size. The available data do not, however, exclude a small residual shift in the thermodynamic limit.

\begin{figure}[t]
\centering
\includegraphics[width=1.00\linewidth]{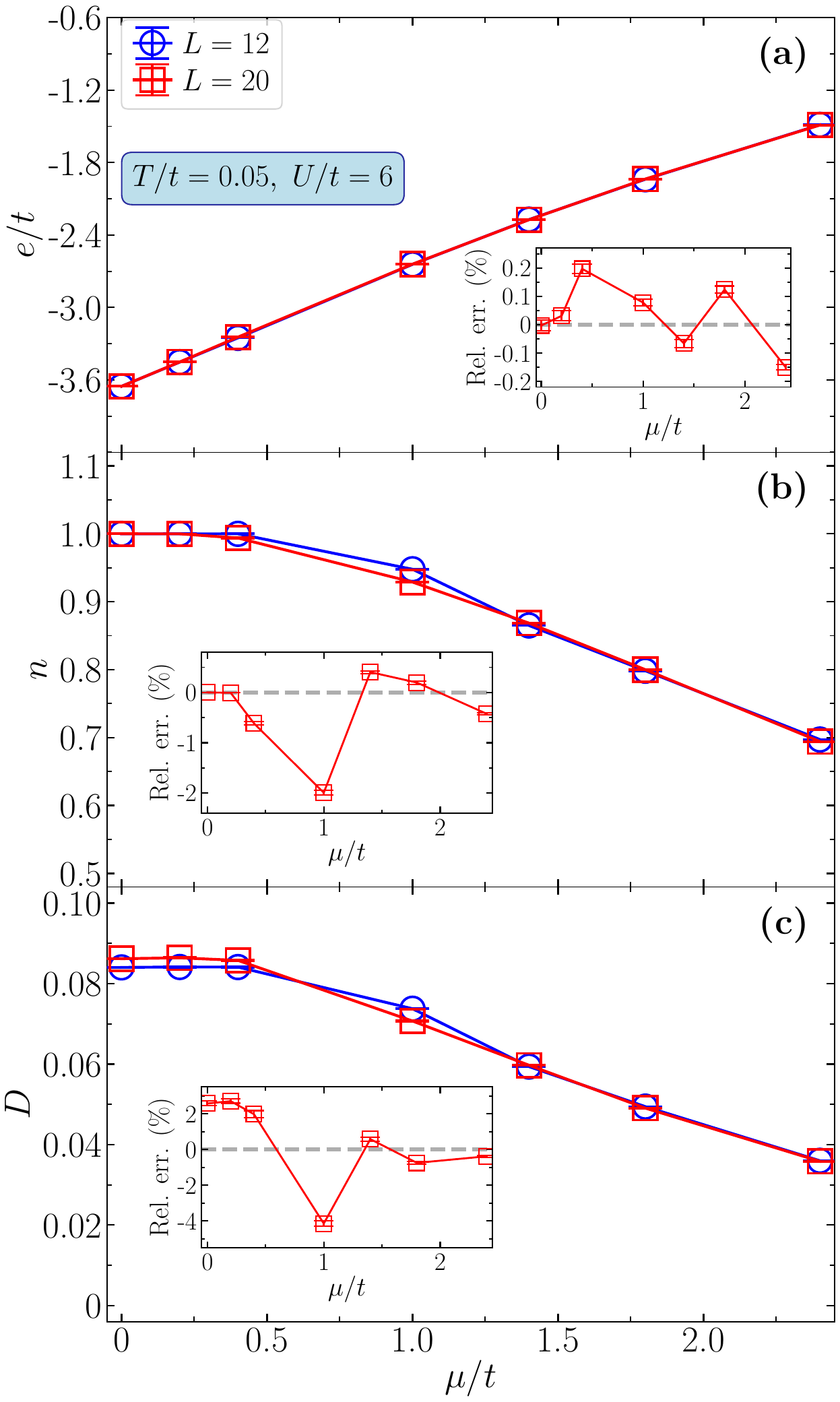}
\caption{Comparison of the $L=12$ (blue circles) and $L=20$ (red squares) CPQMC results under PBC for (a) the energy density $e/t$, (b) the fermion filling $n$, and (c) the double occupancy $D$ as a function of $\mu/t$, for the 2D Hubbard model at $U/t=6$ and $T/t=0.05$. The insets plot the relative deviations of the $L=20$ results from the $L=12$ ones, with the gray dashed lines marking zero.}
\label{fig:FigA2}
\end{figure}

\subsection{Finite-size effects at \texorpdfstring{$T/t=0.05$}{}}
\label{sec:FiniteSizeT005}

\begin{figure}[t]
\centering
\includegraphics[width=1.00\linewidth]{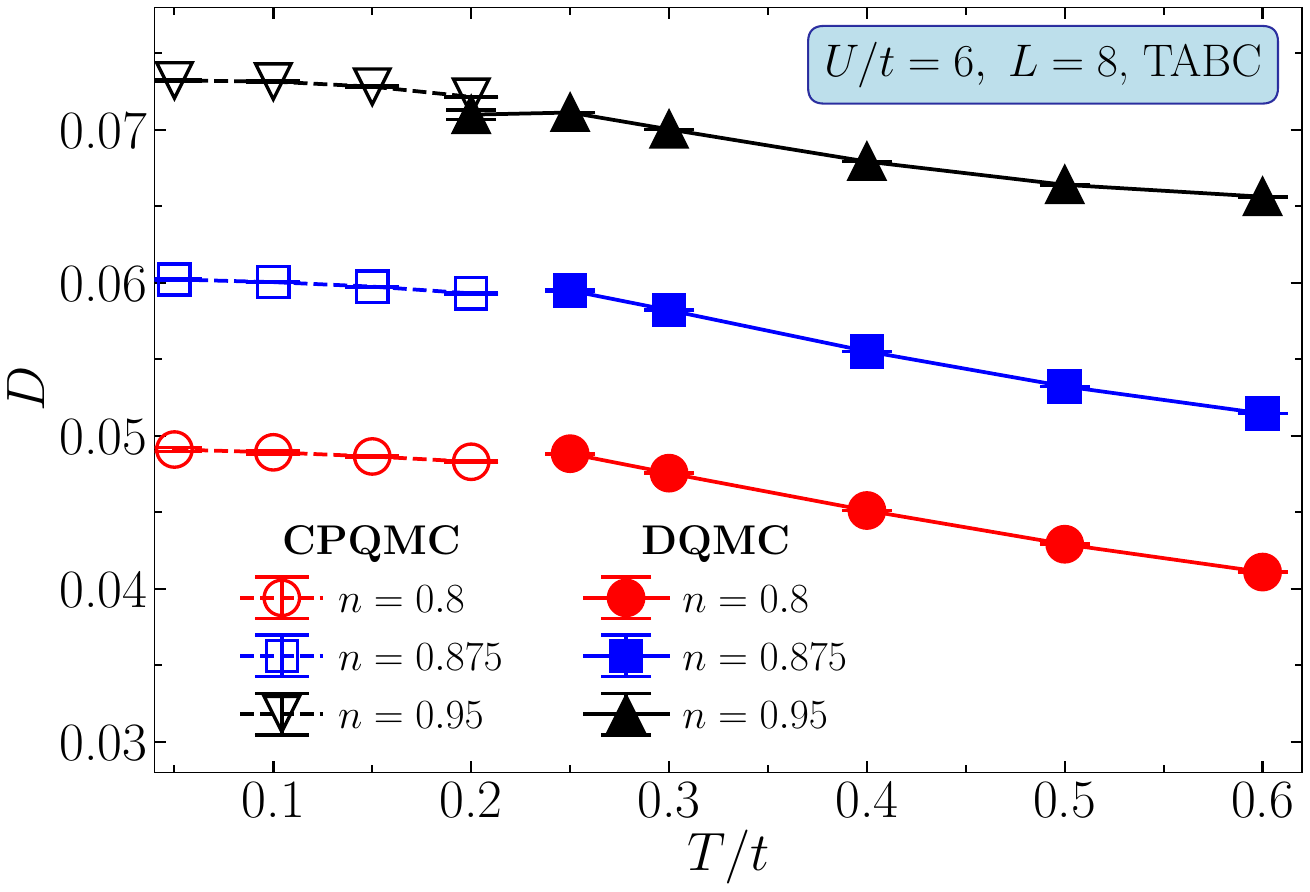}
\caption{Double occupancy $D$ as a function of $T/t$ at fixed fermion fillings $n=0.8$ (red circles), $0.875$ (blue squares), and $0.95$ (black triangles) for the 2D Hubbard model at $U/t=6$. Filled symbols connected by solid lines show the DQMC results for $T/t\ge0.25$ (and $T/t=0.2$ at $n=0.95$), while open symbols connected by dashed lines show the CPQMC results for $T/t\le0.2$. These results are from $L=8$ system under TABC for both methods, averaged over $16$ sets of twist angles.}
\label{fig:FigA3}
\end{figure}

At the still lower temperature $T/t=0.05$, we compare the CPQMC results of $e$, $n$, and $D$ for $L=12$ and $20$ in Fig.~\ref{fig:FigA2}, with the insets showing $100(O_{20}-O_{12})/|O_{12}|$. The energy density exhibits small finite-size corrections, within $\sim$$0.2\%$, throughout the displayed chemical-potential range. The filling and double occupancy show their largest relative deviations, about $-2\%$ and $-4\%$, respectively, at $\mu/t=1.0$, on the low-$\mu$ side of the expected entropy peak. The double occupancy also differs by about $2.5\%$ near half filling. The entropy peak at $T/t=0.05$ is not computed directly. Based on the peak positions at higher temperatures, we roughly estimate it to lie close to $\mu_p/t\simeq1.35$ found at $T/t=0.1$. Around this chemical potential, the finite-size corrections to both $n$ and $D$ are comparatively small, suggesting that the peak location is also only weakly affected by the finite system size. Given the coarse chemical-potential grid and the estimated peak position, this observation should be regarded as qualitative. Moreover, finite-size errors can accumulate along the chemical-potential integration, so the entropy itself may still deviate from the thermodynamic limit even when the peak position is size insensitive. Besides quantifying the finite-size corrections, the results in Fig.~\ref{fig:FigA2} may also serve as benchmarks for experiments and for other numerical approaches to the doped Hubbard model.

\subsection{Spectral interpretation of the weak finite-size correction in the filling at the entropy peak}
\label{sec:SpectralOrigin}

The suppression of the finite-size correction in the filling near the entropy maximum, noted in Appendices~\ref{sec:FiniteSizeT010} and~\ref{sec:FiniteSizeT005}, can be understood from the local single-particle spectral function. We denote by $A_{\mathrm{loc}}^{(L)}(\omega)$ the local (momentum-averaged) spectral function per spin for the linear system size $L$, normalized as $\int_{-\infty}^{+\infty}A_{\mathrm{loc}}^{(L)}(\omega)\dd\omega=1$, with the frequency $\omega$ measured from the chemical potential, following the convention in Sec.~\ref{sec:PhyObs}. The total filling is then $n_L=2\int_{-\infty}^{+\infty}A_{\mathrm{loc}}^{(L)}(\omega)f(\omega)\dd\omega$ with $f(\omega)=1/(e^{\beta\omega}+1)$.

\begin{figure}[t]
\centering
\includegraphics[width=1.00\linewidth]{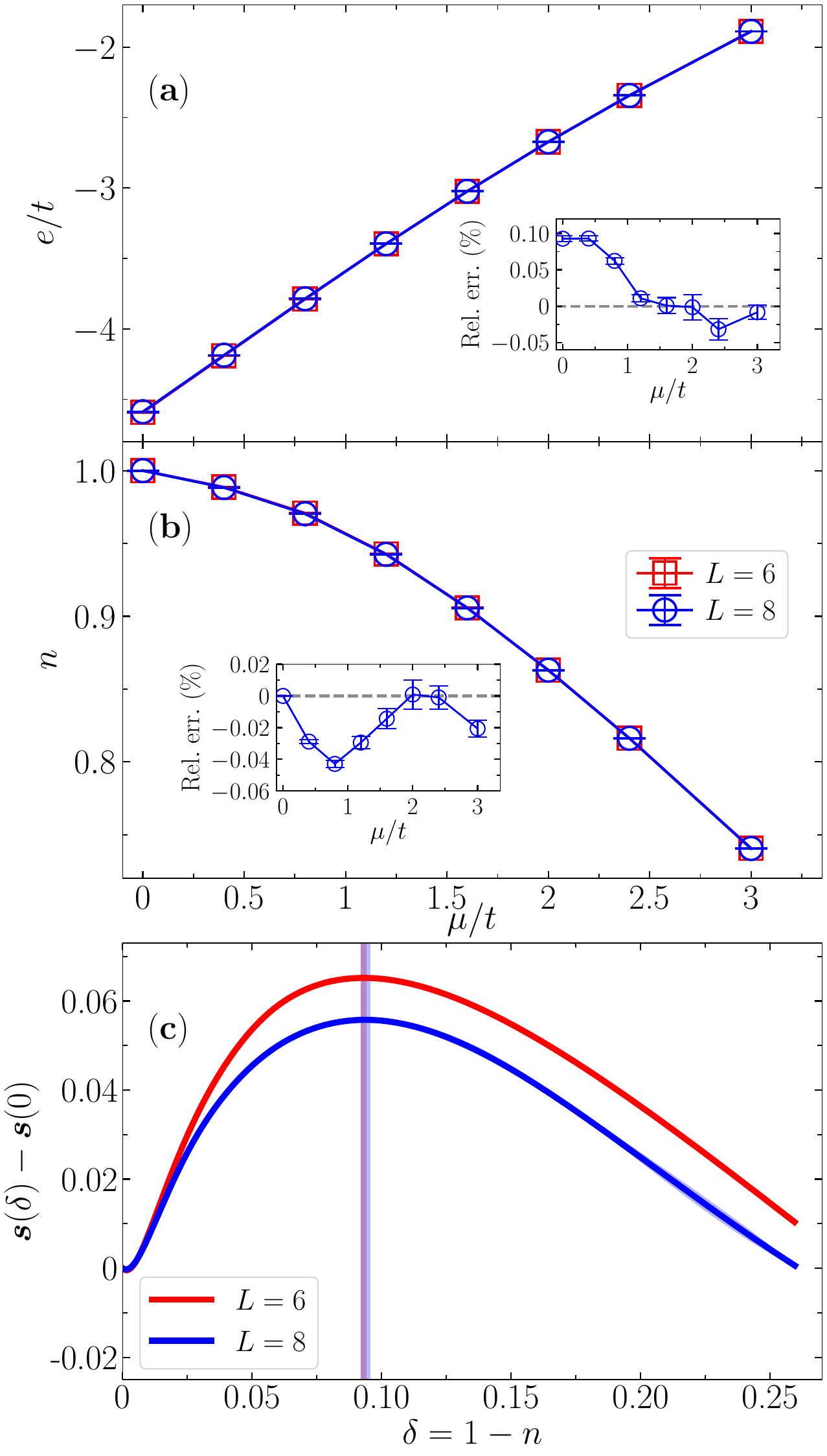}
\caption{Comparison of the $L=6$ and $L=8$ DQMC results for the 3D Hubbard model at $U/t=8$ and $T/t=0.4$ under TABC. (a) Energy density $e/t$ and (b) fermion filling $n$ as a function of $\mu/t$. The insets plot the relative deviations of the $L=8$ results from the $L=6$ ones, with the gray dashed lines marking zero. (c) entropy difference $\boldsymbol{s}(\delta)-\boldsymbol{s}(0)$ versus $\delta=1-n$ for $L=6$ (red) and $L=8$ (blue). The shading bands indicate the entropy errors and the error bars of the fitted peak positions, estimated via bootstrapping. The peak positions, $\delta_p=0.093(1)$ for $L=6$ and $0.094(2)$ for $L=8$, are consistent within the error bars, although the entropy difference is smaller for $L=8$.}
\label{fig:FigB1}
\end{figure}

\begin{figure}[h]
\centering
\includegraphics[width=1.00\linewidth]{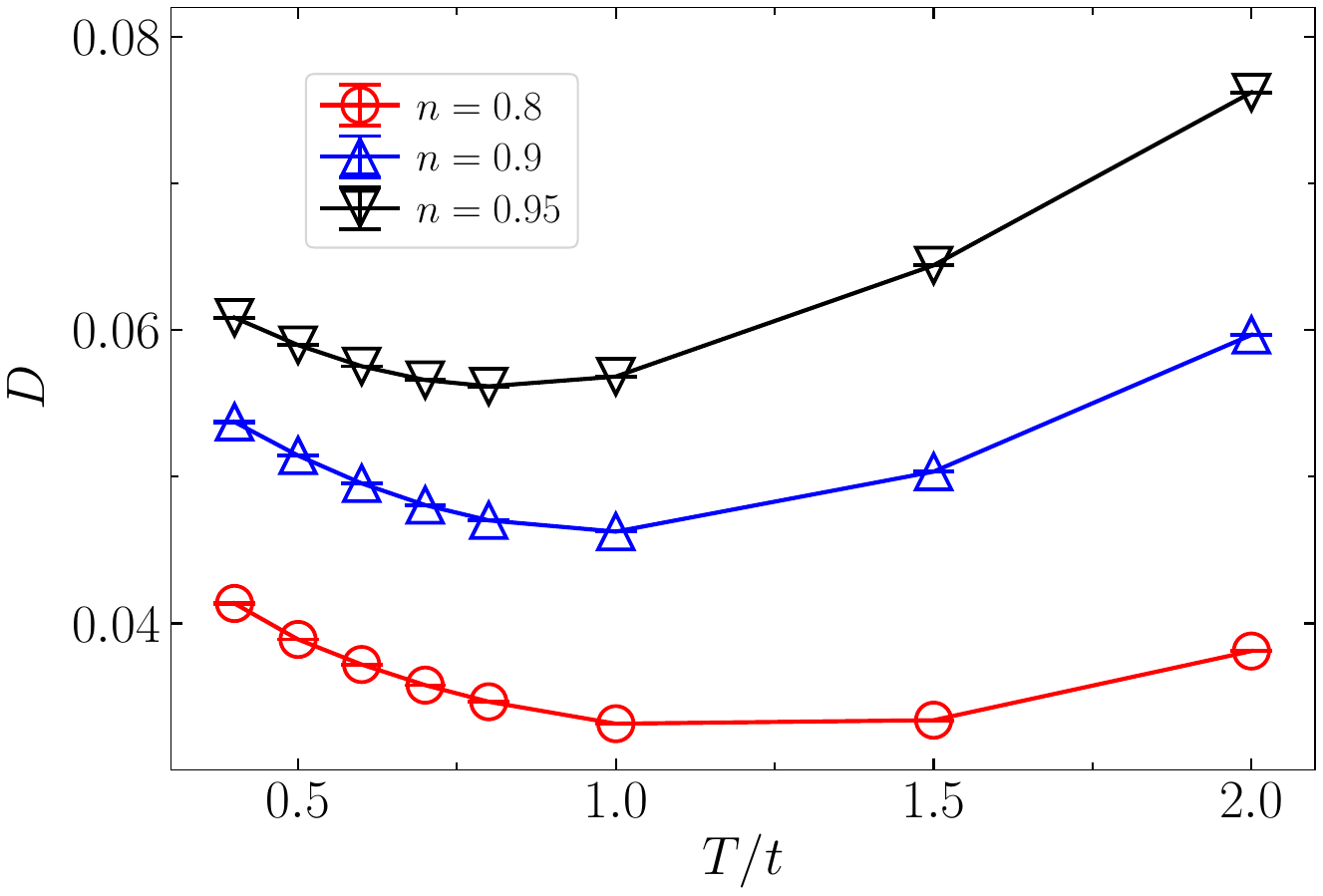}
\caption{Double occupancy $D$ as a function of $T/t$ at fixed fermion fillings $n=0.8$, $0.9$, and $0.95$ for the 3D Hubbard model at $U/t=8$. These results are from DQMC with $L=8$ under TABC.}
\label{fig:FigB2}
\end{figure}

At half filling, the exact particle-hole symmetry of the Hubbard model on the bipartite square lattice enforces $A_{\mathrm{loc}}^{(L)}(\omega)=A_{\mathrm{loc}}^{(L)}(-\omega)$. Using $f(\omega)+f(-\omega)=1$, we obtain
\begin{equation}\begin{aligned}
\label{eq:HalfFill}
n_L &= 2\int_0^{+\infty}A_{\mathrm{loc}}^{(L)}(\omega)\big[f(\omega)+f(-\omega)\big]\dd\omega \\
&= 2\int_0^{+\infty}A_{\mathrm{loc}}^{(L)}(\omega)\dd\omega = 1,
\end{aligned}\end{equation}
which holds rigorously for any finite square lattice. The finite-size correction to the filling thus vanishes identically at half filling.

For the doped case, we compare two sizes $L_1$ and $L_2$ at the same $T$ and $\mu$. Writing $f(\omega)=[1-\tanh(\beta\omega/2)]/2$, the filling per spin becomes
\begin{equation}\begin{aligned}
\label{eq:FillTanh}
n_{L,\sigma}=\frac{1}{2}-\frac{1}{2}\int_{-\infty}^{+\infty}A_{\mathrm{loc}}^{(L)}(\omega)\tanh\Big(\frac{\beta\omega}{2}\Big)\dd\omega.
\end{aligned}\end{equation}
Defining $\Delta A(\omega)=A_{\mathrm{loc}}^{(L_2)}(\omega)-A_{\mathrm{loc}}^{(L_1)}(\omega)$, the difference in the total filling, $\Delta n=n_{L_2}-n_{L_1}=2(n_{L_2,\sigma}-n_{L_1,\sigma})$, reads
\begin{equation}\begin{aligned}
\label{eq:DelN}
\Delta n&=-\int_{-\infty}^{+\infty}\Delta A(\omega)\tanh\Big(\frac{\beta\omega}{2}\Big)\dd\omega \\
&=-\int_0^{+\infty}\big[\Delta A(\omega)-\Delta A(-\omega)\big]\tanh\Big(\frac{\beta\omega}{2}\Big)\dd\omega.
\end{aligned}\end{equation}
Equation~(\ref{eq:DelN}) shows that only the odd-frequency component of $\Delta A(\omega)$ contributes to $\Delta n$, while the even part cancels exactly.

The numerical results in Fig.~\ref{fig:Fig02Aloc2D} show that the local spectrum near the entropy peak exhibits an approximate particle-hole symmetry at low energies. We assume that this approximate symmetry holds for both sizes within a window $|\omega|<\Lambda$,
\begin{equation}\begin{aligned}
\label{eq:ApproxSym}
A_{\mathrm{loc}}^{(L_i)}(\omega)\simeq A_{\mathrm{loc}}^{(L_i)}(-\omega),\qquad i=1,2.
\end{aligned}\end{equation}
Using $|\tanh(x)|\le 1$, the filling difference satisfies
\begin{equation}\begin{aligned}
\label{eq:Bound}
|\Delta n|\le\int_0^\Lambda\big|\Delta A(\omega)-\Delta A(-\omega)\big|\dd\omega+\int_{|\omega|>\Lambda}|\Delta A(\omega)|\dd\omega.
\end{aligned}\end{equation}
The first term is suppressed by the approximate low-energy particle-hole symmetry near the entropy peak. The second term involves only the high-energy spectral weight, which is expected to converge rapidly with system size, since the finite-size effects mainly stem from the discrete momenta near the Fermi level, whereas the high-energy Hubbard bands are governed by local processes. These two effects together provide a qualitative explanation for the nearly vanishing finite-size correction in the filling near the entropy peak observed in Figs.~\ref{fig:FigA1} and~\ref{fig:FigA2}.

\begin{figure}[tbp]
\centering
\includegraphics[width=1.00\linewidth]{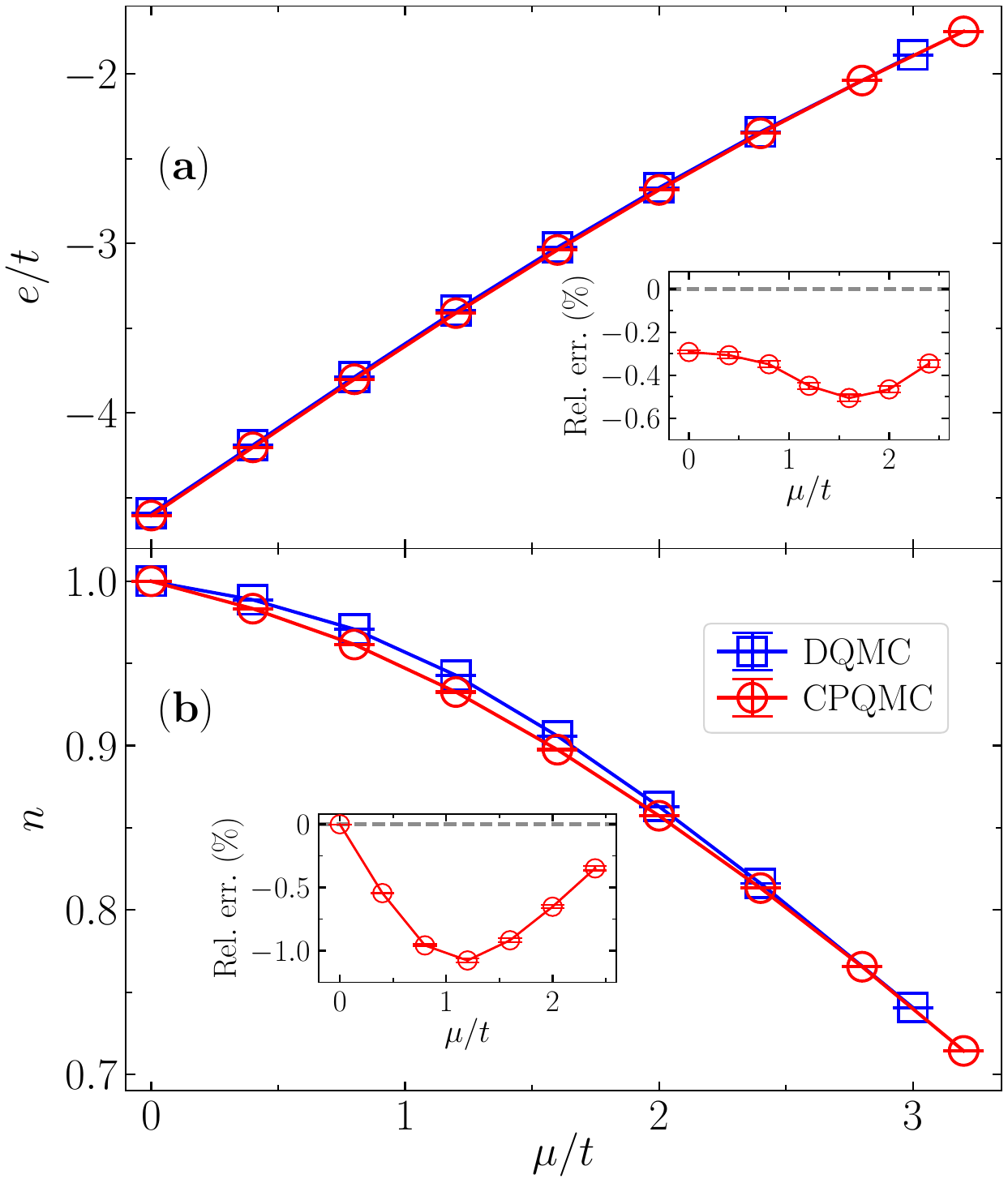}
\caption{Comparison between CPQMC and DQMC results for the 3D Hubbard model at $U/t=8$ and $T/t=0.4$, with $L=6$ under PBC for CPQMC and TABC for DQMC. (a) Energy density $e/t$ and (b) fermion filling $n$ versus $\mu/t$. The insets plot the relative deviations of the CPQMC results from the DQMC ones over the shared range $0\le\mu/t\le2.4$, with the gray dashed lines marking zero.}
\label{fig:FigB3}
\end{figure}

\subsection{Double occupancy under twist-averaged boundary conditions}
\label{sec:DoubleOccupancyTABC}

The double occupancy in Fig.~\ref{fig:Fig09DouOcc2D} is obtained with PBC for both DQMC and CPQMC. Since TABC substantially suppresses the single-particle finite-size effect (see Sec.~\ref{sec:Method}), we recompute $D$ versus $T/t$ at the same fixed fillings for the 2D model at $U/t=6$ with $L=8$ under TABC, using both methods, and present the results in Fig.~\ref{fig:FigA3}. Compared with the PBC results in Fig.~\ref{fig:Fig09DouOcc2D}, the DQMC results under TABC agree within $0.3\%$ for $T/t\ge0.3$, while the differences grow at lower temperatures, reaching $1.8(5)\%$ at $T/t=0.2$ and $n=0.95$. The CPQMC results for $0.05\le T/t\le0.2$ differ from the PBC ones by up to about $3\%$. These TABC results, with reduced single-particle finite-size effects, can serve as benchmarks for future numerical studies and optical lattice experiments.

\section{Supplementary results for the three-dimensional Hubbard model}
\label{sec:AppendixB}
\setcounter{figure}{0}
\renewcommand{\thefigure}{B\arabic{figure}}
\renewcommand{\theHfigure}{B\arabic{figure}}

\subsection{Finite-size effects in the entropy}
\label{sec:FiniteSize3D}

The entropy maximum of the 3D Hubbard model in Fig.~\ref{fig:Fig04Entropy3D}(a) is obtained from DQMC with $L=6$. To assess the associated finite-size effects, we compare the DQMC results of the energy density, filling, and entropy for $L=6$ and $8$ at $U/t=8$ and $T/t=0.4$ in Fig.~\ref{fig:FigB1}. As shown in the insets of Figs.~\ref{fig:FigB1}(a) and~\ref{fig:FigB1}(b), the relative finite-size differences in the energy and filling are of order $10^{-3}$ and $10^{-4}$, respectively. These corrections, though individually small, accumulate along the integration path and lead to a discernible difference in the entropy between the two sizes [see Fig.~\ref{fig:FigB1}(c)].

Despite this difference, the fitted peak positions are $\delta_p=0.093(1)$ for $L=6$ and $0.094(2)$ for $L=8$, which agree within their bootstrap uncertainties. The filling $n_p$ reported in Fig.~\ref{fig:Fig04Entropy3D} is therefore only weakly affected by the use of $L=6$ data, even though the entropy retains a detectable size dependence.

\subsection{Temperature dependence of the double occupancy}
\label{sec:DoubleOccupancy3D}

In Fig.~\ref{fig:FigB2}, we present the DQMC results of the double occupancy $D$ versus $T/t$ within $0.4\le T/t\le2.0$ at fixed $n=0.8$, $0.9$, and $0.95$, for the 3D model at $U/t=8$ with $L=8$ under TABC. All three curves are nonmonotonic, with a broad minimum around $T/t\simeq0.8$--$1.0$. Below the minimum, $D$ decreases with increasing $T/t$, resembling the 2D results in Fig.~\ref{fig:Fig09DouOcc2D}. At higher temperatures, thermally activated charge fluctuations become increasingly important, and $D$ rises with temperature. At fixed temperature, $D$ increases as $n$ approaches half filling.

\subsection{Comparison between CPQMC and DQMC}
\label{sec:MethodComparison3D}

We finally benchmark the CPQMC results against DQMC for the 3D model at $U/t=8$, $L=6$, and $T/t=0.4$, with PBC for CPQMC and TABC for DQMC. In Fig.~\ref{fig:FigB3}, we compare the energy density and filling from the two methods, with the relative deviations of CPQMC from DQMC shown in the insets. The CPQMC results follow the overall DQMC trends and lie systematically below them, except for the filling at half filling, where both methods give $n=1$. The relative deviations range from about $-0.3\%$ to $-0.5\%$ in $e$ and from about $-0.3\%$ to $-1.1\%$ in $n$, with the largest deviation in $n$ around $\mu/t\simeq1.2$. These deviations are larger than those in the corresponding 2D comparison at $T/t=0.3$ in Fig.~\ref{fig:Fig05Benchmark2D}. Because of these sizable deviations in $e$ and $n$, the entropy obtained from the CPQMC data differs noticeably from the DQMC result (not shown), and it is not suitable for a quantitative determination of the entropy peak.

\bibliography{DopedHubbardQCP}

@article{Hubbard1963,
author = {Hubbard, J.  and Flowers, Brian Hilton },
title = {{Electron correlations in narrow energy bands}},
journal = {Proc. R. Soc. Lond. Ser. A},
volume = {276},
number = {1365},
pages = {238-257},
year = {1963},
doi = {10.1098/rspa.1963.0204},
URL = {https://royalsocietypublishing.org/doi/abs/10.1098/rspa.1963.0204}
}

@ARTICLE{Kanamori1963,
author = {Kanamori, J.},
title = {{Electron Correlation and Ferromagnetism of Transition Metals}},
journal = {Prog. Theor. Phys},
year = {1963},
month = {sep},
volume = {30},
number = {3},
pages = {275-289},
doi = {10.1143/PTP.30.275},
url = {https://ui.adsabs.harvard.edu/abs/1963PThPh..30..275K},
}

@article{Gutzwiller1963,
title = {{Effect of Correlation on the Ferromagnetism of Transition Metals}},
author = {Gutzwiller, Martin C.},
  journal = {Phys. Rev. Lett.},
  volume = {10},
  issue = {5},
  pages = {159--162},
  numpages = {0},
  year = {1963},
  month = {Mar},
  publisher = {American Physical Society},
  doi = {10.1103/PhysRevLett.10.159},
  url = {https://link.aps.org/doi/10.1103/PhysRevLett.10.159}
}

@article{Arovas2022,
  author = {Arovas, Daniel P. and Berg, Erez and Kivelson, Steven A. and Raghu, Srinivas},
  title = {{The Hubbard Model}},
  journal = {Annu. Rev. Condens. Matter Phys.},
  volume = {13},
  pages = {239--274},
  year = {2022},
  doi = {10.1146/annurev-conmatphys-031620-102024}
}

@article{Qin2022,
  author = {Qin, Mingpu and Sch{\"a}fer, Thomas and Andergassen, Sabine and Corboz, Philippe and Gull, Emanuel},
  title = {{The Hubbard Model: A Computational Perspective}},
  journal = {Annu. Rev. Condens. Matter Phys.},
  volume = {13},
  pages = {275--302},
  year = {2022},
  doi = {10.1146/annurev-conmatphys-090921-033948}
}

@article{Dagotto1994,
  title = {{Correlated electrons in high-temperature superconductors}},
  author = {Dagotto, Elbio},
  journal = {Rev. Mod. Phys.},
  volume = {66},
  issue = {3},
  pages = {763--840},
  numpages = {0},
  year = {1994},
  month = {Jul},
  publisher = {American Physical Society},
  doi = {10.1103/RevModPhys.66.763},
  url = {https://link.aps.org/doi/10.1103/RevModPhys.66.763}
}

@article{Lee2006,
  title = {{Doping a Mott insulator: Physics of high-temperature superconductivity}},
  author = {Lee, Patrick A. and Nagaosa, Naoto and Wen, Xiao-Gang},
  journal = {Rev. Mod. Phys.},
  volume = {78},
  issue = {1},
  pages = {17--85},
  numpages = {0},
  year = {2006},
  month = {Jan},
  publisher = {American Physical Society},
  doi = {10.1103/RevModPhys.78.17},
  url = {https://link.aps.org/doi/10.1103/RevModPhys.78.17}
}

@article{Fradkin2015,
  title = {{Colloquium: Theory of intertwined orders in high temperature superconductors}},
  author = {Fradkin, Eduardo and Kivelson, Steven A. and Tranquada, John M.},
  journal = {Rev. Mod. Phys.},
  volume = {87},
  issue = {2},
  pages = {457--482},
  numpages = {26},
  year = {2015},
  month = {May},
  publisher = {American Physical Society},
  doi = {10.1103/RevModPhys.87.457},
  url = {https://link.aps.org/doi/10.1103/RevModPhys.87.457}
}

@article{Varney2009,
  title = {{Quantum Monte Carlo study of the two-dimensional fermion Hubbard model}},
  author = {Varney, C. N. and Lee, C.-R. and Bai, Z. J. and Chiesa, S. and Jarrell, M. and Scalettar, R. T.},
  journal = {Phys. Rev. B},
  volume = {80},
  issue = {7},
  pages = {075116},
  numpages = {8},
  year = {2009},
  month = {Aug},
  publisher = {American Physical Society},
  doi = {10.1103/PhysRevB.80.075116},
  url = {https://link.aps.org/doi/10.1103/PhysRevB.80.075116}
}

@article{LeBlanc2015,
  title = {{Solutions of the Two-Dimensional Hubbard Model: Benchmarks and Results from a Wide Range of Numerical Algorithms}},
  author = {LeBlanc, J. P. F. and Antipov, Andrey E. and Becca, Federico and Bulik, Ireneusz W. and Chan, Garnet Kin-Lic and Chung, Chia-Min and Deng, Youjin and Ferrero, Michel and Henderson, Thomas M. and Jim{\'e}nez-Hoyos, Carlos A. and Kozik, E. and Liu, Xuan-Wen and Millis, Andrew J. and Prokof'ev, N. V. and Qin, Mingpu and Scuseria, Gustavo E. and Shi, Hao and Svistunov, B. V. and Tocchio, Luca F. and Tupitsyn, I. S. and White, Steven R. and Zhang, Shiwei and Zheng, Bo-Xiao and Zhu, Zhenyue and Gull, Emanuel},
  collaboration = {Simons Collaboration on the Many-Electron Problem},
  journal = {Phys. Rev. X},
  volume = {5},
  issue = {4},
  pages = {041041},
  numpages = {28},
  year = {2015},
  month = {Dec},
  publisher = {American Physical Society},
  doi = {10.1103/PhysRevX.5.041041},
  url = {https://link.aps.org/doi/10.1103/PhysRevX.5.041041}
}

@article{Song2025L,
  title = {{Extended Metal-Insulator Crossover with Strong Antiferromagnetic Spin Correlation in Half-Filled 3D Hubbard Model}},
  author = {Song, Yu-Feng and Deng, Youjin and He, Yuan-Yao},
  journal = {Phys. Rev. Lett.},
  volume = {134},
  issue = {1},
  pages = {016503},
  numpages = {7},
  year = {2025},
  month = {Jan},
  publisher = {American Physical Society},
  doi = {10.1103/PhysRevLett.134.016503},
  url = {https://link.aps.org/doi/10.1103/PhysRevLett.134.016503}
}

@article{Song2025B,
  title = {{Magnetic, thermodynamic, and dynamical properties of the three-dimensional fermionic Hubbard model: A comprehensive Monte Carlo study}},
  author = {Song, Yu-Feng and Deng, Youjin and He, Yuan-Yao},
  journal = {Phys. Rev. B},
  volume = {111},
  issue = {3},
  pages = {035123},
  numpages = {28},
  year = {2025},
  month = {Jan},
  publisher = {American Physical Society},
  doi = {10.1103/PhysRevB.111.035123},
  url = {https://link.aps.org/doi/10.1103/PhysRevB.111.035123}
}

@article{Sun2025,
	title = {{Boosting determinant quantum Monte Carlo with submatrix updates: Unveiling the phase diagram of the 3D Hubbard model}},
	pages = {055},
	author = {Sun, Fanjie and Xu, Xiao Yan},
	journal = {SciPost Phys.},
	volume = {18},
	year = {2025},
	publisher = {SciPost},
	doi = {10.21468/SciPostPhys.18.2.055},
	url = {https://scipost.org/10.21468/SciPostPhys.18.2.055}
}

@article{Chang2010,
  author  = {Chang, Chia-Chen and Zhang, Shiwei},
  title   = {{Spin and charge order in the doped Hubbard model: Long-wavelength collective modes}},
  journal = {Physical Review Letters},
  volume  = {104},
  number  = {11},
  pages   = {116402},
  year    = {2010},
  doi     = {10.1103/PhysRevLett.104.116402},
  url     = {https://doi.org/10.1103/PhysRevLett.104.116402}
}

@article{Mingpu2016,
  title = {{Coupling quantum Monte Carlo and independent-particle calculations: Self-consistent constraint for the sign problem based on the density or the density matrix}},
  author = {Qin, Mingpu and Shi, Hao and Zhang, Shiwei},
  journal = {Phys. Rev. B},
  volume = {94},
  issue = {23},
  pages = {235119},
  numpages = {5},
  year = {2016},
  month = {Dec},
  publisher = {American Physical Society},
  doi = {10.1103/PhysRevB.94.235119},
  url = {https://link.aps.org/doi/10.1103/PhysRevB.94.235119}
}

@article{Boxiao2017,
author = {Bo-Xiao Zheng  and Chia-Min Chung  and Philippe Corboz  and Georg Ehlers  and Ming-Pu Qin  and Reinhard M. Noack  and Hao Shi  and Steven R. White  and Shiwei Zhang  and Garnet Kin-Lic Chan },
title = {{Stripe order in the underdoped region of the two-dimensional Hubbard model}},
journal = {Science},
volume = {358},
number = {6367},
pages = {1155-1160},
year = {2017},
doi = {10.1126/science.aam7127},
URL = {https://www.science.org/doi/abs/10.1126/science.aam7127}
}

@article{Huang2017,
  author  = {Huang, Edwin W. and Mendl, Christian B. and Liu, Shenxiu and Johnston, Steve and Jiang, Hong-Chen and Moritz, Brian and Devereaux, Thomas P.},
  title   = {{Numerical evidence of fluctuating stripes in the normal state of high-Tc cuprate superconductors}},
  journal = {Science},
  volume  = {358},
  number  = {6367},
  pages   = {1161--1164},
  year    = {2017},
  doi     = {10.1126/science.aak9546},
  url     = {https://doi.org/10.1126/science.aak9546}
}

@article{Huang2018,
  author  = {Huang, Edwin W. and Mendl, Christian B. and Jiang, Hong-Chen and Moritz, Brian and Devereaux, Thomas P.},
  title   = {{Stripe order from the perspective of the Hubbard model}},
  journal = {npj Quantum Materials},
  volume  = {3},
  number  = {1},
  pages   = {22},
  year    = {2018},
  doi     = {10.1038/s41535-018-0097-0},
  url     = {https://doi.org/10.1038/s41535-018-0097-0}
}

@article{Yuanyao2018,
  title = {Finite-temperature auxiliary-field quantum Monte Carlo: Self-consistent constraint and systematic approach to low temperatures},
  author = {He, Yuan-Yao and Qin, Mingpu and Shi, Hao and Lu, Zhong-Yi and Zhang, Shiwei},
  journal = {Phys. Rev. B},
  volume = {99},
  issue = {4},
  pages = {045108},
  numpages = {15},
  year = {2019},
  month = {Jan},
  publisher = {American Physical Society},
  doi = {10.1103/PhysRevB.99.045108},
  url = {https://link.aps.org/doi/10.1103/PhysRevB.99.045108}
}

@article{Wietek2021,
  title = {{Stripes, Antiferromagnetism, and the Pseudogap in the Doped Hubbard Model at Finite Temperature}},
  author = {Wietek, Alexander and He, Yuan-Yao and White, Steven R. and Georges, Antoine and Stoudenmire, E. Miles},
  journal = {Phys. Rev. X},
  volume = {11},
  issue = {3},
  pages = {031007},
  numpages = {24},
  year = {2021},
  month = {Jul},
  publisher = {American Physical Society},
  doi = {10.1103/PhysRevX.11.031007},
  url = {https://link.aps.org/doi/10.1103/PhysRevX.11.031007}
}

@article{Mai2022,
author = {Peizhi Mai  and Seher Karakuzu  and Giovanni Balduzzi  and Steven Johnston  and Thomas A. Maier },
title = {{Intertwined spin, charge, and pair correlations in the two-dimensional Hubbard model in the thermodynamic limit}},
journal = {Proc. Natl. Acad. Sci. U.S.A.},
volume = {119},
number = {7},
pages = {e2112806119},
year = {2022},
doi = {10.1073/pnas.2112806119},
URL = {https://www.pnas.org/doi/abs/10.1073/pnas.2112806119}
}

@article{Haoxu2022,
  title = {{Stripes and spin-density waves in the doped two-dimensional Hubbard model: Ground state phase diagram}},
  author = {Xu, Hao and Shi, Hao and Vitali, Ettore and Qin, Mingpu and Zhang, Shiwei},
  journal = {Phys. Rev. Res.},
  volume = {4},
  issue = {1},
  pages = {013239},
  numpages = {10},
  year = {2022},
  month = {Mar},
  publisher = {American Physical Society},
  doi = {10.1103/PhysRevResearch.4.013239},
  url = {https://link.aps.org/doi/10.1103/PhysRevResearch.4.013239}
}

@article{Simkovic2022,
  author  = {Šimkovic IV, Fedor and Rossi, Riccardo and Ferrero, Michel},
  title   = {{Two-dimensional Hubbard model at finite temperature: Weak, strong, and long correlation regimes}},
  journal = {Physical Review Research},
  volume  = {4},
  number  = {4},
  pages   = {043201},
  year    = {2022},
  doi     = {10.1103/PhysRevResearch.4.043201},
  url     = {https://doi.org/10.1103/PhysRevResearch.4.043201}
}

@article{Xiao2023,
  title = {{Temperature Dependence of Spin and Charge Orders in the Doped Two-Dimensional Hubbard Model}},
  author = {Xiao, Bo and He, Yuan-Yao and Georges, Antoine and Zhang, Shiwei},
  journal = {Phys. Rev. X},
  volume = {13},
  issue = {1},
  pages = {011007},
  numpages = {20},
  year = {2023},
  month = {Jan},
  publisher = {American Physical Society},
  doi = {10.1103/PhysRevX.13.011007},
  url = {https://link.aps.org/doi/10.1103/PhysRevX.13.011007}
}

@article{Gu2026,
  author  = {Gu, Yuntian and Li, Wenrui and Lin, Heng and Zhan, Bo and Li, Ruichen and Huang, Yifei and He, Di and Wu, Yantao and Xiang, Tao and Qin, Mingpu and Wang, Liwei and Lv, Dingshun},
  title   = {{Solving the Hubbard model with neural quantum states}},
  journal = {Nature Communications},
  volume  = {17},
  pages   = {7838},
  year    = {2026},
  doi     = {10.1038/s41467-026-74028-6},
  url     = {https://doi.org/10.1038/s41467-026-74028-6}
}

@article{Jiang2019,
  author  = {Jiang, Hong-Chen and Devereaux, Thomas P.},
  title   = {{Superconductivity in the doped Hubbard model and its interplay with next-nearest hopping t$'$}},
  journal = {Science},
  volume  = {365},
  number  = {6460},
  pages   = {1424--1428},
  year    = {2019},
  doi     = {10.1126/science.aal5304},
  url     = {https://doi.org/10.1126/science.aal5304}
}

@article{Qin2020,
  title = {{Absence of Superconductivity in the Pure Two-Dimensional Hubbard Model}},
  author = {Qin, Mingpu and Chung, Chia-Min and Shi, Hao and Vitali, Ettore and Hubig, Claudius and Schollw{\"o}ck, Ulrich and White, Steven R. and Zhang, Shiwei},
  collaboration = {Simons Collaboration on the Many-Electron Problem},
  journal = {Phys. Rev. X},
  volume = {10},
  issue = {3},
  pages = {031016},
  numpages = {18},
  year = {2020},
  month = {Jul},
  publisher = {American Physical Society},
  doi = {10.1103/PhysRevX.10.031016},
  url = {https://link.aps.org/doi/10.1103/PhysRevX.10.031016}
}

@article{Xu2024,
  author  = {Xu, Hao and Chung, Chia-Min and Qin, Mingpu and Schollw{\"o}ck, Ulrich and White, Steven R. and Zhang, Shiwei},
  title   = {{Coexistence of superconductivity with partially filled stripes in the Hubbard model}},
  journal = {Science},
  volume  = {384},
  number  = {6696},
  pages   = {eadh7691},
  year    = {2024},
  doi     = {10.1126/science.adh7691},
  url     = {https://doi.org/10.1126/science.adh7691}
}

@article{Xu2024PDW,
  author       = {Xu, Zhi and Liu, Gui-Xin and Jiang, Yi-Fan},
  title        = {{Pair density wave, infinite-length stripes, and holon Wigner crystal in single-band Hubbard model on diagonal square lattice}},
  journal      = {arXiv:},
  volume       = {2409.18833},
  year         = {2024},
  url          = {https://arxiv.org/abs/2409.18833}
}

@article{Zhang2026,
  title = {{Spinon Singlet Pairing: Origin of $d$-Wave Sign Structure in a Partially Filled Stripe}},
  author = {Wang, Jia-Long and Hu, Shi-Jie and Zhang, Xue-Feng},
  journal = {Phys. Rev. Lett.},
  volume = {137},
  issue = {8},
  pages = {086702},
  numpages = {9},
  year = {2026},
  month = {Aug},
  publisher = {American Physical Society},
  doi = {10.1103/wcqv-pcls},
  url = {https://link.aps.org/doi/10.1103/wcqv-pcls}
}

@article{Wang2025,
  author  = {Wang, Wen O. and Devereaux, Thomas P.},
  title   = {{Finite-temperature signatures of underlying superconductivity in the electron-doped Hubbard model}},
  journal = {arXiv:},
  year    = {2025},
  volume  = {2510.16616},
  url     = {https://arxiv.org/abs/2510.16616}
}

@article{Roth2025,
  author  = {Roth, Christopher and Chen, Ao and Sengupta, Anirvan and Georges, Antoine},
  title   = {{Superconductivity in the two-dimensional Hubbard model revealed by neural quantum states}},
  journal = {arXiv:},
  year    = {2025},
  volume  = {2511.07566},
  url     = {https://arxiv.org/abs/2511.07566}
}

@article{Chen2026,
  author  = {Chen, Ao and Gray, Johnnie and Du, Si-Jing and Chan, Garnet Kin-Lic},
  title   = {{Extreme competition between stripes and superconductivity in the hole-doped Hubbard model}},
  journal = {arXiv:},
  year    = {2026},
  volume  = {2610.30321},
  url     = {https://arxiv.org/abs/2610.30321}
}

@article{Li2026,
  author  = {Li, Qiaoyi and Qi, Yang and Li, Wei},
  title   = {{Fluctuating Pair Density Wave in Finite-temperature Phase Diagram of the $t$-$t^\prime$ Hubbard Model}},
  journal = {arXiv:},
  year    = {2026},
  volume  = {2604.16293},
  url     = {https://arxiv.org/abs/2604.16293}
}

@article{Wu2022,
  author  = {W{\'u}, W{\'e}i and Wang, Xiang and Tremblay, Andr{\'e}-Marie},
  title   = {{Non-Fermi liquid phase and linear-in-temperature scattering rate in overdoped two-dimensional Hubbard model}},
  journal = {Proc. Natl. Acad. Sci. U.S.A.},
  volume  = {119},
  number  = {13},
  pages   = {e2115819119},
  year    = {2022},
  doi     = {10.1073/pnas.2115819119},
  url     = {https://doi.org/10.1073/pnas.2115819119}
}

@article{Simkovic2024,
  author  = {Šimkovic IV, Fedor and Rossi, Riccardo and Georges, Antoine and Ferrero, Michel},
  title   = {{Origin and fate of the pseudogap in the doped Hubbard model}},
  journal = {Science},
  volume  = {385},
  number  = {6715},
  pages   = {eade9194},
  year    = {2024},
  doi     = {10.1126/science.ade9194},
  url     = {https://doi.org/10.1126/science.ade9194}
}

@article{Tremblay2026,
  title = {{Pseudogap, Fermi Liquid, Van Hove Singularity, and Maxima of the Compressibility and of the Knight Shift as a Function of Doping in the Two-Dimensional Hubbard Model}},
  author = {Vilk, Y. M. and Tremblay, A.-M. S.},
  journal = {Phys. Rev. X},
  volume = {16},
  issue = {3},
  pages = {031034},
  numpages = {26},
  year = {2026},
  month = {Aug},
  publisher = {American Physical Society},
  doi = {10.1103/7v3y-tbbr},
  url = {https://link.aps.org/doi/10.1103/7v3y-tbbr}
}

@article{Tanaka2026,
  title = {{Pseudogap and strange metal states in the square-lattice Hubbard model: A comprehensive study}},
  author = {Tanaka, Arata},
  journal = {Phys. Rev. B},
  volume = {114},
  issue = {4},
  pages = {045114},
  numpages = {34},
  year = {2026},
  month = {Jul},
  publisher = {American Physical Society},
  doi = {10.1103/4kld-1x5d},
  url = {https://link.aps.org/doi/10.1103/4kld-1x5d}
}

@article{Huang2019,
  author  = {Huang, Edwin W. and Sheppard, Ryan and Moritz, Brian and Devereaux, Thomas P.},
  title   = {{Strange metallicity in the doped Hubbard model}},
  journal = {Science},
  volume  = {366},
  number  = {6468},
  pages   = {987--990},
  year    = {2019},
  doi     = {10.1126/science.aau7063},
  url     = {https://doi.org/10.1126/science.aau7063}
}

@article{Ma2026,
  author        = {Ma, Xiaoyue and Zhang, Emily Z. and Devereaux, Thomas P.},
  title         = {{Robust Strange Metallicity across Attractive and Repulsive Hubbard Models}},
  journal       = {arXiv:},
  volume        = {2609.26971},
  year          = {2026},
  url           = {https://arxiv.org/abs/2609.26971}
}

@article{Tahvildar1997,
  title = {{Magnetic phase diagram of the Hubbard model in three dimensions:The second-order local approximation}},
  author = {Tahvildar-Zadeh, A. N. and Freericks, J. K. and Jarrell, M.},
  journal = {Phys. Rev. B},
  volume = {55},
  issue = {2},
  pages = {942--946},
  numpages = {0},
  year = {1997},
  month = {Jan},
  publisher = {American Physical Society},
  doi = {10.1103/PhysRevB.55.942},
  url = {https://link.aps.org/doi/10.1103/PhysRevB.55.942}
}

@article{Katanin2017,
  title = {{Interplay of Correlations and Kohn Anomalies in Three Dimensions: Quantum Criticality with a Twist}},
  author = {Sch\"afer, T. and Katanin, A. A. and Held, K. and Toschi, A.},
  journal = {Phys. Rev. Lett.},
  volume = {119},
  issue = {4},
  pages = {046402},
  numpages = {6},
  year = {2017},
  month = {Jul},
  publisher = {American Physical Society},
  doi = {10.1103/PhysRevLett.119.046402},
  url = {https://link.aps.org/doi/10.1103/PhysRevLett.119.046402}
}

@article{Rampon2025,
  title = {{Magnetic Phase Diagram of the Three-Dimensional Doped Hubbard Model}},
  author = {Rampon, Liam and {\ifmmode \check{S}\else \v{S}\fi{}}imkovic, Fedor and Ferrero, Michel},
  journal = {Phys. Rev. Lett.},
  volume = {134},
  issue = {6},
  pages = {066502},
  numpages = {9},
  year = {2025},
  month = {Feb},
  publisher = {American Physical Society},
  doi = {10.1103/PhysRevLett.134.066502},
  url = {https://link.aps.org/doi/10.1103/PhysRevLett.134.066502}
}

@article{Ping2026,
  title = {{Correlation between entanglement and the negative sign problem}},
  author = {Xu, Ping and Shen, Yang and He, Yuan-Yao and Qin, Mingpu},
  journal = {Phys. Rev. B},
  volume = {113},
  issue = {11},
  pages = {115156},
  numpages = {6},
  year = {2026},
  month = {Mar},
  publisher = {American Physical Society},
  doi = {10.1103/r4vc-f455},
  url = {https://link.aps.org/doi/10.1103/r4vc-f455}
}

@Article{Mingzhong2026,
title = {{Thermal Signatures of the Slater-Mott Crossover in the Hubbard Model: From Double Occupancy to Antiferromagnetic Correlation Length}},
journal = {Chin. Phys. Lett.},
volume = {43},
number = {11},
pages = {110702},
year = {2026},
issn = {0256-307X},
doi = {10.1088/0256-307X/43/11/110702},	
url = {http://cpl.iphy.ac.cn/en/article/doi/10.1088/0256-307X/43/11/110702},
author = {Mingzhong Lu and Yu-Feng Song and Youjin Deng and Yuan-Yao He}
}

@article{Macridin2009,
  title = {{Quantum Critical Point at Finite Doping in the 2D Hubbard Model: A Dynamical Cluster Quantum Monte Carlo Study}},
  author = {Vidhyadhiraja, N. S. and Macridin, A. and \ifmmode \mbox{\c{S}}\else \c{S}\fi{}en, C. and Jarrell, M. and Ma, Michael},
  journal = {Phys. Rev. Lett.},
  volume = {102},
  issue = {20},
  pages = {206407},
  numpages = {4},
  year = {2009},
  month = {May},
  publisher = {American Physical Society},
  doi = {10.1103/PhysRevLett.102.206407},
  url = {https://link.aps.org/doi/10.1103/PhysRevLett.102.206407}
}

@article{Khatami2009,
  title = {{Thermodynamics of the quantum critical point at finite doping in the two-dimensional Hubbard model studied via the dynamical cluster approximation}},
  author = {Mikelsons, K. and Khatami, E. and Galanakis, D. and Macridin, A. and Moreno, J. and Jarrell, M.},
  journal = {Phys. Rev. B},
  volume = {80},
  issue = {14},
  pages = {140505},
  numpages = {4},
  year = {2009},
  month = {Oct},
  publisher = {American Physical Society},
  doi = {10.1103/PhysRevB.80.140505},
  url = {https://link.aps.org/doi/10.1103/PhysRevB.80.140505}
}

@article{Khatami2011,
    author = {Galanakis, D. and Khatami, E. and Mikelsons, K. and Macridin, A. and Moreno, J. and Browne, D. A. and Jarrell, M.},
    title = {{Quantum criticality and incipient phase separation in the thermodynamic properties of the Hubbard model}},
    journal = {Philosophical Transactions of the Royal Society A: Mathematical, Physical and Engineering Sciences},
    volume = {369},
    number = {1941},
    pages = {1670-1686},
    year = {2011},
    month = {04},
    issn = {1364-503X},
    doi = {10.1098/rsta.2010.0228},
    url = {https://doi.org/10.1098/rsta.2010.0228}
}

@article{Sordi2011,
  title = {{Mott physics and first-order transition between two metals in the normal-state phase diagram of the two-dimensional Hubbard model}},
  author = {Sordi, G. and Haule, K. and Tremblay, A.-M. S.},
  journal = {Phys. Rev. B},
  volume = {84},
  issue = {7},
  pages = {075161},
  numpages = {25},
  year = {2011},
  month = {Aug},
  publisher = {American Physical Society},
  doi = {10.1103/PhysRevB.84.075161},
  url = {https://link.aps.org/doi/10.1103/PhysRevB.84.075161}
}

@article{Mazurenko2017,
   author = {Anton Mazurenko and Christie S. Chiu and Geoffrey Ji and Maxwell F. Parsons and Márton Kanász-Nagy and Richard Schmidt and Fabian Grusdt and Eugene Demler and Daniel Greif and Markus Greiner},
   doi = {10.1038/nature22362},
   journal = {Nature},  
   volume = {545},
   number = {7655},
   pages = {462-466},
   publisher = {Nature Publishing Group},
   title = {A cold-atom {F}ermi-{H}ubbard antiferromagnet},
   url = {https://www.nature.com/articles/nature22362},
   year = {2017},
}

@article{Xu2025,
  title = {A neutral-atom Hubbard quantum simulator in the cryogenic regime},
  author = {Xu, Muqing and Kendrick, Lev Haldar and Kale, Anant and Gang, Youqi and Feng, Chunhan and Zhang, Shiwei and Young, Aaron W. and Lebrat, Martin and Greiner, Markus},
	doi = {10.1038/s41586-025-09112-w},
	journal = {Nature},
	volume = {642},
	number = {8069},
	pages = {909--915},
	url = {https://doi.org/10.1038/s41586-025-09112-w},
	year = {2025}
}

@article{Kendrick2025,
  title = {Pseudogap in a Fermi-Hubbard quantum simulator},
  author = {Kendrick, Lev Haldar and Kale, Anant and Gang, Youqi and Deters, Alexander Dennisovich and Lebrat, Martin and Young, Aaron W. and Greiner, Markus},
  journal = {arXiv:},
  volume = {2509.18075},
  issue = {},
  pages = {},
  numpages = {},
  year = {2025},
  month = {Sep},
  publisher = {arXiv},
  url = {https://arxiv.org/abs/2509.18075}
}

@article{Bourgund2025,
  title = {Formation of individual stripes in a mixed-dimensional cold-atom Fermi-Hubbard system},
  author = {Bourgund, Dominik and Chalopin, Thomas and Bojović, Petar and Schlömer, Henning and Wang, Si and Franz, Titus and Hirthe, Sarah and Bohrdt, Annabelle and Grusdt, Fabian and Bloch, Immanuel and Hilker, Timon A.},
	doi = {10.1038/s41586-024-08270-7},
	journal = {Nature},
	volume = {637},
	number = {8044},
	pages = {57--62},
	url = {https://doi.org/10.1038/s41586-024-08270-7},
	year = {2025}
}

@article{Shao2024,
  title = {Antiferromagnetic phase transition in a 3D fermionic Hubbard model},
  author = {Shao, Hou-Ji and Wang, Yu-Xuan and Zhu, De-Zhi and Zhu, Yan-Song and Sun, Hao-Nan and Chen, Si-Yuan and Zhang, Chi and Fan, Zhi-Jie and Deng, Youjin and Yao, Xing-Can and Chen, Yu-Ao and Pan, Jian-Wei},
	doi = {10.1038/s41586-024-07689-2},
	journal = {Nature},
	volume = {632},
	number = {8024},
	pages = {267--272},
	url = {https://doi.org/10.1038/s41586-024-07689-2},
	year = {2024}
}

@article{YuXuan2025,
  title = {Homogeneous Fermionic Hubbard Gases in a Flattop Optical Lattice},
  author = {Wang, Yu-Xuan and Shao, Hou-Ji and Zhu, Yan-Song and Zhu, De-Zhi and Sun, Hao-Nan and Chen, Si-Yuan and Yao, Xing-Can and Chen, Yu-Ao and Pan, Jian-Wei},
  journal = {Phys. Rev. Lett.},
  volume = {134},
  issue = {4},
  pages = {043403},
  numpages = {6},
  year = {2025},
  month = {Jan},
  publisher = {American Physical Society},
  doi = {10.1103/PhysRevLett.134.043403},
  url = {https://link.aps.org/doi/10.1103/PhysRevLett.134.043403}
}

@article{Thomas2026,
author = {Thomas Chalopin  and Petar Bojović  and Si Wang  and Titus Franz  and Aritra Sinha  and Zhenjiu Wang  and Dominik Bourgund  and Johannes Obermeyer  and Fabian Grusdt  and Annabelle Bohrdt  and Lode Pollet  and Alexander Wietek  and Antoine Georges  and Timon Hilker  and Immanuel Bloch },
title = {Observation of emergent scaling of spin-charge correlations at the onset of the pseudogap},
journal = {Proc. Natl. Acad. Sci. U.S.A},
volume = {123},
number = {4},
pages = {e2525539123},
year = {2026},
doi = {10.1073/pnas.2525539123},
URL = {https://www.pnas.org/doi/abs/10.1073/pnas.2525539123}
}

@article{Zhu2026,
  author        = {Zhu, De-Zhi and Zhu, Yan-Song and Song, Yu-Feng and Wang, Yu-Xuan and Sun, Hao-Nan and Chen, Si-Yuan and Zhang, Chi and Zhang, Dan-Jun and Wu, Bo-Xuan and Fan, Zhi-Jie and He, Yuan-Yao and Chen, Qijin and Deng, Youjin and Yao, Xing-Can and Chen, Yu-Ao and Pan, Jian-Wei},
  title         = {Observation of lattice superfluidity in the 3D attractive fermionic Hubbard model},
  journal = {arXiv:},
  volume        = {2612.13419},
  year          = {2026},
  url           = {https://arxiv.org/abs/2612.13419}
}

@article{Pruschke2003,
  doi = {10.1088/0953-8984/15/46/006},
  url = {https://doi.org/10.1088/0953-8984/15/46/006},
  year = {2003},
  month = {nov},
  publisher = {},
  volume = {15},
  number = {46},
  pages = {7867},
  author = {Th Pruschke and R Zitzler},
  title = {{From Slater to Mott-Heisenberg physics: the antiferromagnetic phase of the Hubbard
  model}},
  journal = {J. Phys.: Condens. Matter},
}

@article{Borejsza2003,
  doi = {10.1209/epl/i2003-00584-7},
  url = {https://doi.org/10.1209/epl/i2003-00584-7},
  year = {2003},
  month = {sep},
  publisher = {},
  volume = {63},
  number = {5},
  pages = {722},
  author = {K. Borejsza and N. Dupuis},
  title = {{Antiferromagnetism and single-particle properties  in the two-dimensional half-filled Hubbard model:  Slater vs.
  Mott-Heisenberg}},
  journal = {Europhys. Lett.},
}

@article{Wang2019,
  title = {{Slater and Mott insulating states in the SU(6) Hubbard model}},
  author = {Wang, Da and Wang, Lei and Wu, Congjun},
  journal = {Phys. Rev. B},
  volume = {100},
  issue = {11},
  pages = {115155},
  numpages = {6},
  year = {2019},
  month = {Sep},
  publisher = {American Physical Society},
  doi = {10.1103/PhysRevB.100.115155},
  url = {https://link.aps.org/doi/10.1103/PhysRevB.100.115155}
}

@article{Kim2020,
  title = {{Spin and Charge Correlations across the Metal-to-Insulator Crossover in the Half-Filled 2D Hubbard Model}},
  author = {Kim, Aaram J. and Simkovic, Fedor and Kozik, Evgeny},
  journal = {Phys. Rev. Lett.},
  volume = {124},
  issue = {11},
  pages = {117602},
  numpages = {6},
  year = {2020},
  month = {Mar},
  publisher = {American Physical Society},
  doi = {10.1103/PhysRevLett.124.117602},
  url = {https://link.aps.org/doi/10.1103/PhysRevLett.124.117602}
}

@article{Mermin1966,
  author = {Mermin, N. D. and Wagner, H.},
  title = {{Absence of Ferromagnetism or Antiferromagnetism in One- or Two-Dimensional Isotropic {H}eisenberg Models}},
  journal = {Phys. Rev. Lett.},
  volume = {17},
  pages = {1133--1136},
  year = {1966},
  doi = {10.1103/PhysRevLett.17.1133}
}

@article{Staudt2000,
	Author = {Staudt, R and Dzierzawa, M and Muramatsu, A},
	Title = {{Phase diagram of the three-dimensional Hubbard model at half filling}},
	Journal = {The European Physical Journal B},
	Year = {2000},
	Volume = {17},
	Number = {3},
	Pages = {411-415},
	Month = {OCT},
	DOI = {10.1007/s100510070120},
	ISSN = {1434-6028},
	Unique-ID = {WOS:000090109700006},
}

@article{Lu2026,
  title = {{Quantum Monte Carlo study of the metal-insulator crossover in the square-lattice Hubbard model}},
  author = {Lu, Mingzhong and Song, Yu-Feng and Deng, Youjin and He, Yuan-Yao},
  journal = {Phys. Rev. B},
  volume = {113},
  issue = {19},
  pages = {195154},
  numpages = {20},
  year = {2026},
  month = {May},
  publisher = {American Physical Society},
  doi = {10.1103/y7fg-lhsm},
  url = {https://link.aps.org/doi/10.1103/y7fg-lhsm}
}

@article{Lenihan2022,
  title = {{Evaluating Second-Order Phase Transitions with Diagrammatic Monte Carlo: N\'eel Transition in the Doped Three-Dimensional Hubbard Model}},
  author = {Lenihan, Connor and Kim, Aaram J. and \ifmmode \check{S}\else \v{S}\fi{}imkovic, Fedor and Kozik, Evgeny},
  journal = {Phys. Rev. Lett.},
  volume = {129},
  issue = {10},
  pages = {107202},
  numpages = {6},
  year = {2022},
  month = {Aug},
  publisher = {American Physical Society},
  doi = {10.1103/PhysRevLett.129.107202},
  url = {https://link.aps.org/doi/10.1103/PhysRevLett.129.107202}
}

@article{Wu2005,
  author = {Wu, Congjun and Zhang, Shou-Cheng},
  title = {Sufficient Condition for Absence of the Sign Problem in the Fermionic Quantum Monte Carlo Algorithm},
  journal = {Phys. Rev. B},
  volume = {71},
  pages = {155115},
  year = {2005},
  doi = {10.1103/PhysRevB.71.155115}
}

@article{Loh1990,
  title = {{Sign problem in the numerical simulation of many-electron systems}},
  author = {Loh, E. Y. and Gubernatis, J. E. and Scalettar, R. T. and White, S. R. and Scalapino, D. J. and Sugar, R. L.},
  journal = {Phys. Rev. B},
  volume = {41},
  issue = {13},
  pages = {9301--9307},
  numpages = {0},
  year = {1990},
  month = {May},
  publisher = {American Physical Society},
  doi = {10.1103/PhysRevB.41.9301},
  url = {https://link.aps.org/doi/10.1103/PhysRevB.41.9301}
}

@article{Batrouni1990,
  author  = {Batrouni, Ghassan George and Scalettar, Richard T.},
  title   = {{Anomalous decouplings and the fermion sign problem}},
  journal = {Phys. Rev. B},
  volume  = {42},
  number  = {4},
  pages   = {2282},
  year    = {1990},
  doi     = {10.1103/PhysRevB.42.2282},
  url     = {https://doi.org/10.1103/PhysRevB.42.2282}
}

@article{Batrouni1993,
  author  = {Batrouni, Ghassan George and de Forcrand, Philippe},
  title   = {{Fermion sign problem: Decoupling transformation and simulation algorithm}},
  journal = {Phys. Rev. B},
  volume  = {48},
  number  = {1},
  pages   = {589},
  year    = {1993},
  doi     = {10.1103/PhysRevB.48.589},
  url     = {https://doi.org/10.1103/PhysRevB.48.589}
}

@article{Troyer2005,
  title = {{Computational Complexity and Fundamental Limitations to Fermionic Quantum {M}onte {C}arlo Simulations}},
  author = {Troyer, Matthias and Wiese, Uwe-Jens},
  journal = {Phys. Rev. Lett.},
  volume = {94},
  issue = {17},
  pages = {170201},
  numpages = {4},
  year = {2005},
  month = {May},
  publisher = {American Physical Society},
  doi = {10.1103/PhysRevLett.94.170201},
  url = {https://link.aps.org/doi/10.1103/PhysRevLett.94.170201}
}

@article{Hirsch1983,
  title = {{Discrete {Hubbard-Stratonovich} transformation for fermion lattice models}},
  author = {Hirsch, J. E.},
  journal = {Phys. Rev. B},
  volume = {28},
  issue = {7},
  pages = {4059--4061},
  numpages = {0},
  year = {1983},
  month = {Oct},
  publisher = {American Physical Society},
  doi = {10.1103/PhysRevB.28.4059},
  url = {https://link.aps.org/doi/10.1103/PhysRevB.28.4059}
}

@article{Assaad1998,
  title = {{SU(2)}-spin invariant auxiliary field quantum {Monte Carlo} algorithm for {Hubbard} models},
  author = {Assaad, F. F.},
  journal = {arXiv:},
  volume = {cond-mat/9806307},
  issue = {},
  pages = {},
  numpages = {},
  year = {1998},
  month = {June},
  publisher = {arXiv},
  url = {https://arxiv.org/abs/cond-mat/9806307}
}

@article{Shihao2013,
  title = {{Symmetry in auxiliary-field quantum {Monte Carlo} calculations}},
  author = {Shi, Hao and Zhang, Shiwei},
  journal = {Phys. Rev. B},
  volume = {88},
  issue = {12},
  pages = {125132},
  numpages = {12},
  year = {2013},
  month = {Sep},
  publisher = {American Physical Society},
  doi = {10.1103/PhysRevB.88.125132},
  url = {https://link.aps.org/doi/10.1103/PhysRevB.88.125132}
}

@article{WangDa2014,
  title = {{Competing orders in the {2D} half-filled {$\mathrm{SU}(2N)$} {Hubbard} model through the pinning-field quantum {Monte Carlo} simulations}},
  author = {Wang, Da and Li, Yi and Cai, Zi and Zhou, Zhichao and Wang, Yu and Wu, Congjun},
  journal = {Phys. Rev. Lett.},
  volume = {112},
  issue = {15},
  pages = {156403},
  numpages = {5},
  year = {2014},
  month = {Apr},
  publisher = {American Physical Society},
  doi = {10.1103/PhysRevLett.112.156403},
  url = {https://link.aps.org/doi/10.1103/PhysRevLett.112.156403}
}

@article{Xie2025,
  title = {{Ising phase transitions and thermodynamics of correlated fermions in a two-dimensional spin-dependent lattice potential}},
  author = {Xie, Zhuotao and Song, Yu-Feng and He, Yuan-Yao},
  journal = {Phys. Rev. B},
  volume = {111},
  issue = {12},
  pages = {125105},
  numpages = {23},
  year = {2025},
  month = {Mar},
  publisher = {American Physical Society},
  doi = {10.1103/PhysRevB.111.125105},
  url = {https://link.aps.org/doi/10.1103/PhysRevB.111.125105}
}

@article{Blankenbecler1981,
  title = {{Monte {C}arlo calculations of coupled boson-fermion systems. I}},
  author = {Blankenbecler, R. and Scalapino, D. J. and Sugar, R. L.},
  journal = {Phys. Rev. D},
  volume = {24},
  issue = {8},
  pages = {2278--2286},
  year = {1981},
  month = {Oct},
  publisher = {American Physical Society},
  doi = {10.1103/PhysRevD.24.2278},
  url = {https://link.aps.org/doi/10.1103/PhysRevD.24.2278}
}

@article{White1989,
  title = {{Numerical study of the two-dimensional {H}ubbard model}},
  author = {White, S. R. and Scalapino, D. J. and Sugar, R. L. and Loh, E. Y. and Gubernatis, J. E. and Scalettar, R. T.},
  journal = {Phys. Rev. B},
  volume = {40},
  issue = {1},
  pages = {506--516},
  year = {1989},
  month = {Jul},
  publisher = {American Physical Society},
  doi = {10.1103/PhysRevB.40.506},
  url = {https://link.aps.org/doi/10.1103/PhysRevB.40.506}
}

@article{Scalettar1991,
  title = {{Ergodicity at large couplings with the determinant {M}onte {C}arlo algorithm}},
  author = {Scalettar, Richard T. and Noack, Reinhard M. and Singh, Rajiv R. P.},
  journal = {Phys. Rev. B},
  volume = {44},
  issue = {19},
  pages = {10502--10507},
  year = {1991},
  month = {Nov},
  publisher = {American Physical Society},
  doi = {10.1103/PhysRevB.44.10502},
  url = {https://link.aps.org/doi/10.1103/PhysRevB.44.10502}
}

@article{McDaniel2017,
  title = {{Delayed {S}later determinant update algorithms for high efficiency quantum {M}onte {C}arlo}},
  author = {McDaniel, Tyler and D'Azevedo, Eduardo F. and Li, Ying Wai and Wong, Kwai and Kent, Paul R. C.},
  journal = {J. Chem. Phys.},
  volume = {147},
  issue = {17},
  pages = {174107},
  year = {2017},
  month = {Nov},
  publisher = {AIP Publishing},
  doi = {10.1063/1.4998616},
  url = {https://doi.org/10.1063/1.4998616}
}

@article{He2019B,
  title = {{Finite-temperature auxiliary-field quantum {M}onte {C}arlo: Self-consistent constraint and systematic approach to low temperatures}},
  author = {He, Yuan-Yao and Qin, Mingpu and Shi, Hao and Lu, Zhong-Yi and Zhang, Shiwei},
  journal = {Phys. Rev. B},
  volume = {99},
  issue = {4},
  pages = {045108},
  year = {2019},
  month = {Jan},
  publisher = {American Physical Society},
  doi = {10.1103/PhysRevB.99.045108},
  url = {https://link.aps.org/doi/10.1103/PhysRevB.99.045108}
}

@article{He2019L,
  title = {{Reaching the Continuum Limit in Finite-Temperature {\textit{ab Initio}} Field-Theory Computations in Many-Fermion Systems}},
  author = {He, Yuan-Yao and Shi, Hao and Zhang, Shiwei},
  journal = {Phys. Rev. Lett.},
  volume = {123},
  issue = {13},
  pages = {136402},
  year = {2019},
  month = {Sep},
  publisher = {American Physical Society},
  doi = {10.1103/PhysRevLett.123.136402},
  url = {https://link.aps.org/doi/10.1103/PhysRevLett.123.136402}
}

@incollection{Assaad2008,
  title = {{World-line and Determinantal Quantum {M}onte {C}arlo Methods for Spins, Phonons and Electrons}},
  author = {Assaad, F. F. and Evertz, H. G.},
  booktitle = {Computational Many-Particle Physics},
  editor = {Fehske, H. and Schneider, R. and Wei{\ss}e, A.},
  series = {Lecture Notes in Physics},
  volume = {739},
  pages = {277--356},
  publisher = {Springer Berlin Heidelberg},
  year = {2008},
  doi = {10.1007/978-3-540-74686-7_10},
  url = {https://doi.org/10.1007/978-3-540-74686-7_10}
}

@article{Sun2024,
  title = {{Delay update in determinant quantum {M}onte {C}arlo}},
  author = {Sun, Fanjie and Xu, Xiao Yan},
  journal = {Phys. Rev. B},
  volume = {109},
  issue = {23},
  pages = {235140},
  year = {2024},
  month = {Jun},
  publisher = {American Physical Society},
  doi = {10.1103/PhysRevB.109.235140},
  url = {https://link.aps.org/doi/10.1103/PhysRevB.109.235140}
}

@article{Chang2015,
  author = {Chia-Chen Chang and Sergiy Gogolenko and Jeffrey Perez and Zhaojun Bai and Richard T. Scalettar},
  title = {{Recent advances in determinant quantum {M}onte {C}arlo}},
  journal = {Philosophical Magazine},
  volume = {95},
  number = {12},
  pages = {1260-1281},
  year = {2015},
  publisher = {Taylor \& Francis},
  doi = {10.1080/14786435.2013.845314},
  url = {https://doi.org/10.1080/14786435.2013.845314}
}

@article{Du2025,
  title = {{Accelerating ground-state auxiliary-field quantum Monte Carlo simulations by delayed update and block force-bias update}},
  author = {Du, Hao and He, Yuan-Yao},
  journal = {Phys. Rev. B},
  volume = {112},
  issue = {23},
  pages = {235120},
  numpages = {24},
  year = {2025},
  month = {Dec},
  publisher = {American Physical Society},
  doi = {10.1103/mnp6-mzfj},
  url = {https://link.aps.org/doi/10.1103/mnp6-mzfj}
}

@article{Iglovikov2015,
  title = {{Geometry dependence of the sign problem in quantum {M}onte {C}arlo simulations}},
  author = {Iglovikov, V. I. and Khatami, E. and Scalettar, R. T.},
  journal = {Phys. Rev. B},
  volume = {92},
  issue = {4},
  pages = {045110},
  numpages = {13},
  year = {2015},
  month = {Jul},
  publisher = {American Physical Society},
  doi = {10.1103/PhysRevB.92.045110},
  url = {https://link.aps.org/doi/10.1103/PhysRevB.92.045110}
}

@article{Houmin2026,
  title={{Finite-temperature quantum Monte Carlo study of Dirac quantum criticality: Algorithmic advances and comprehensive analysis}}, 
  author={Du Hou-Min and Sun, Qian and He, Yuan-Yao},
  journal = {arXiv:},
  volume = {2609.14668},
  issue = {},
  pages = {},
  numpages = {},
  year = {2026},
  month = {Sep},
  publisher = {arXiv},
  url={https://arxiv.org/abs/2609.14668v1},
}

@article{Shiwei1995,
  title = {{Constrained Path Quantum Monte Carlo Method for Fermion Ground States}},
  author = {Zhang, Shiwei and Carlson, J. and Gubernatis, J. E.},
  journal = {Phys. Rev. Lett.},
  volume = {74},
  issue = {18},
  pages = {3652--3655},
  numpages = {0},
  year = {1995},
  month = {May},
  publisher = {American Physical Society},
  doi = {10.1103/PhysRevLett.74.3652},
  url = {https://link.aps.org/doi/10.1103/PhysRevLett.74.3652}
}

@article{Shiwei1997,
  title = {{Constrained path Monte Carlo method for fermion ground states}},
  author = {Zhang, Shiwei and Carlson, J. and Gubernatis, J. E.},
  journal = {Phys. Rev. B},
  volume = {55},
  issue = {12},
  pages = {7464--7477},
  numpages = {0},
  year = {1997},
  month = {Mar},
  publisher = {American Physical Society},
  doi = {10.1103/PhysRevB.55.7464},
  url = {https://link.aps.org/doi/10.1103/PhysRevB.55.7464}
}

@incollection{Shiwei2019Review,
    Title = {{Auxiliary-Field Quantum Monte Carlo at Zero- and Finite-Temperatures}},
    Booktitle = {Many-Body Methods for Real Materials},
    Author = {Shiwei Zhang},
    Editor = {Pavarini, E. and Koch, E. and Zhang, S.},
    Series = {Lecture Notes in Physics},
    Publisher = {Verlag des Forschungszentrum J\"ulich},
    Volume = {9},
    Year = {2019}
}

@article{Feng2026,
author = {Chunhan Feng  and Thomas Hartke  and Yuan-Yao He  and Botond Oreg  and Carter Turnbaugh  and Ningyuan Jia  and Martin Zwierlein  and Shiwei Zhang },
title = {{In search of exotic pairing in the Hubbard model: Many-body computation and quantum gas microscopy}},
journal = {Proc. Natl. Acad. Sci. U.S.A.},
volume = {123},
number = {25},
pages = {e2600303123},
year = {2026},
doi = {10.1073/pnas.2600303123},
URL = {https://www.pnas.org/doi/abs/10.1073/pnas.2600303123}
}

@article{Hartke2025,
  author       = {Hartke, Thomas and Oreg, Botond and Feng, Chunhan and Turnbaugh, Carter and Hertkorn, Jens and He, Yuan-Yao and Jia, Ningyuan and Khatami, Ehsan and Zhang, Shiwei and Zwierlein, Martin},
  title        = {{Competition of fermion pairing, magnetism, and charge order in the spin-doped attractive Hubbard gas}},
  journal      = {arXiv:},
  volume       = {2511.10605},
  year         = {2025},
  url          = {https://arxiv.org/abs/2511.10605}
}

@article{Joonho2021,
    author = {Lee, Joonho and Morales, Miguel A. and Malone, Fionn D.},
    title = {{A phaseless auxiliary-field quantum Monte Carlo perspective on the uniform electron gas at finite temperatures: Issues, observations, and benchmark study}},
    journal = {The Journal of Chemical Physics},
    volume = {154},
    number = {6},
    pages = {064109},
    year = {2021},
    month = {02},
    issn = {0021-9606},
    doi = {10.1063/5.0041378},
    url = {https://doi.org/10.1063/5.0041378}
}

@article{Lin2001,
  title = {{Twist-averaged boundary conditions in continuum quantum {M}onte {C}arlo algorithms}},
  author = {Lin, C. and Zong, F. H. and Ceperley, D. M.},
  journal = {Phys. Rev. E},
  volume = {64},
  issue = {1},
  pages = {016702},
  numpages = {12},
  year = {2001},
  month = {Jun},
  publisher = {American Physical Society},
  doi = {10.1103/PhysRevE.64.016702},
  url = {https://link.aps.org/doi/10.1103/PhysRevE.64.016702}
}

@article{Qin2016,
  title = {{Benchmark study of the two-dimensional {H}ubbard model with auxiliary-field quantum {M}onte {C}arlo method}},
  author = {Qin, Mingpu and Shi, Hao and Zhang, Shiwei},
  journal = {Phys. Rev. B},
  volume = {94},
  issue = {8},
  pages = {085103},
  numpages = {12},
  year = {2016},
  month = {Aug},
  publisher = {American Physical Society},
  doi = {10.1103/PhysRevB.94.085103},
  url = {https://link.aps.org/doi/10.1103/PhysRevB.94.085103}
}

@article{Song2026,
  author = {Song, Yu-Feng and Deng, Youjin and He, Yuan-Yao},
  title = {Computation of Thermal Entropy for the Doped {H}ubbard Model},
  journal = {Phys. Rev. B},
  volume = {114},
  pages = {115101},
  year = {2026},
  doi = {10.1103/9bg4-mz9w}
}

@article{Song2025CPL,
doi = {10.1088/0256-307X/42/11/110710},
url = {https://doi.org/10.1088/0256-307X/42/11/110710},
year = {2025},
month = {nov},
publisher = {Chinese Physical Society and IOP Publishing Ltd},
volume = {42},
number = {11},
pages = {110710},
author = {Song, Yu-Feng and Deng, Youjin and He, Yuan-Yao},
title = {Thermal Entropy, Density Disorder, and Antiferromagnetism of Repulsive Fermions in 3D Optical Lattice},
journal = {Chinese Physics Letters}
}

@article{Sandvik2016,
  author = {Sandvik, Anders W.},
  title = {Constrained Sampling Method for Analytic Continuation},
  journal = {Phys. Rev. E},
  volume = {94},
  pages = {063308},
  year = {2016},
  doi = {10.1103/PhysRevE.94.063308}
}

@article{Shao2023,
  author = {Shao, Hui and Sandvik, Anders W.},
  title = {Progress on Stochastic Analytic Continuation of Quantum Monte Carlo Data},
  journal = {Phys. Rep.},
  volume = {1003},
  pages = {1--88},
  year = {2023},
  doi = {10.1016/j.physrep.2022.11.002}
}

@article{Xu2011,
  author = {Xu, Jie and Chang, Chia-Chen and Walter, Eric J. and Zhang, Shiwei},
  title = {Spin- and Charge-Density Waves in the {H}artree--{F}ock Ground State of the Two-Dimensional {H}ubbard Model},
  journal = {J. Phys.: Condens. Matter},
  volume = {23},
  pages = {505601},
  year = {2011},
  doi = {10.1088/0953-8984/23/50/505601}
}

@article{Zhang1999,
  title = {Finite-Temperature {M}onte {C}arlo Calculations for Systems with Fermions},
  author = {Zhang, Shiwei},
  journal = {Phys. Rev. Lett.},
  volume = {83},
  issue = {14},
  pages = {2777--2780},
  numpages = {0},
  year = {1999},
  month = {Oct},
  publisher = {American Physical Society},
  doi = {10.1103/PhysRevLett.83.2777},
  url = {https://link.aps.org/doi/10.1103/PhysRevLett.83.2777}
}

@article{He2026,
  title = {Condensate Fraction Scaling and {B}erezinskii-{K}osterlitz-{T}houless Transition of Superconductivity and Superfluidity},
  author = {He, Yuan-Yao},
  journal = {Chin. Phys. Lett.},
  volume = {43},
  number = {8},
  pages = {080703},
  year = {2026},
  publisher = {IOP Publishing},
  doi = {10.1088/0256-307X/43/8/080703},
  url = {https://doi.org/10.1088/0256-307X/43/8/080703}
}

@article{Mondaini2022,
  author = {R. Mondaini and S. Tarat and R. T. Scalettar},
  title = {{Quantum critical points and the sign problem}},
  journal = {Science},
  volume = {375},
  number = {6579},
  pages = {418-424},
  year = {2022},
  doi = {10.1126/science.abg9299},
  url = {https://www.science.org/doi/abs/10.1126/science.abg9299}
}

@misc{LuToBePublished,
  author = {Lu, Mingzhong and others},
  note = {{\it appear soon}},
  year = {2026},
}

@article{Lenihan2021,
  author = {Lenihan, Connor and Kim, Aaram J. and \v{S}imkovic IV, Fedor and Kozik, Evgeny},
  title = {{Entropy in the Non-{F}ermi-Liquid Regime of the Doped {2D} {H}ubbard Model}},
  journal = {Phys. Rev. Lett.},
  volume = {126},
  pages = {105701},
  year = {2021},
  doi = {10.1103/PhysRevLett.126.105701}
}
\end{document}